\documentclass[11pt]{article}
\pdfoutput=1

\usepackage{standalone}

\usepackage{euscript}
\usepackage{amsfonts}
\usepackage{amsbsy}
\usepackage{epsfig}
\usepackage{amsthm}
\usepackage{amscd}
\usepackage{amstext}
\usepackage{verbatim}
\usepackage{cancel}
\usepackage{capt-of}
\usepackage{empheq}

\usepackage[nosort]{cite}
\usepackage{bm}
\usepackage{authblk}
\usepackage{esint}
\usepackage[T1]{fontenc}
\usepackage{mathdots}
\usepackage[centertableaux]{ytableau}

\usepackage[utf8]{inputenc}
\usepackage{graphicx}
\usepackage{physics}
\usepackage{mathtools}
\usepackage{bbold}

\usepackage{setspace}
\usepackage{colortbl}
\usepackage{xcolor}

\usepackage{amsmath}
\makeatletter
\renewcommand*\env@matrix[1][\arraystretch]{%
  \edef\arraystretch{#1}%
  \hskip -\arraycolsep
  \let\@ifnextchar\new@ifnextchar
  \array{*\c@MaxMatrixCols c}}
\makeatother
\usepackage{amssymb}
\usepackage{mathrsfs}
\usepackage{mathtools}
\usepackage{physics}
\usepackage{booktabs}
\usepackage{bbm}
\usepackage{float}
\usepackage{yhmath}

\usepackage{pgfplots}
\pgfplotsset{compat=1.15}
\usepackage{tikz}
\usetikzlibrary{external}
\usetikzlibrary{arrows}

\usepackage{subcaption}
\usepackage{graphicx}
\usepackage{mathtools}
\usepackage[many]{tcolorbox}
\tcbset{shield externalize}
\usepackage{xcolor, colortbl}
\usepackage[a4paper]{geometry}
\usepackage{amsthm}
\theoremstyle{definition}

\newtheorem{theorem}{Theorem}[section]

\usepackage[hidelinks,linktocpage]{hyperref}
\hypersetup{
    colorlinks=true,
    linkcolor=blue,
    citecolor=blue,
    }

\usepackage{mathrsfs}

\def\ben{\begin{equation}}
\def\een{\end{equation}}
\def\half{{\textstyle{\frac{1}{2}}}}
\let\a=\alpha \let\b=\beta \let\g=\gamma \let\d=\delta

\let\s=\sigma \let\t=\tau

\def\O{\mathcal{O}}

\let\C=\Chi

\def\be{\begin{equation}}
\def\ee{\end{equation}}
\def\beq{\begin{equation}}
\def\eeq{\end{equation}}
\def\ba{\begin{array}}
\def\ea{\end{array}}

\def\dalemb#1#2{{\vbox{\hrule height .#2pt
       \hbox{\vrule width.#2pt height#1pt \kern#1pt
               \vrule width.#2pt}
       \hrule height.#2pt}}}

\newcommand{\bea}{\begin{eqnarray}}
\newcommand{\eea}{\end{eqnarray}}

\def\vep{{\varepsilon}}

\newcommand{\intoplus}{%
  \mathop{\mathpalette\intoplusAux\relax}\displaylimits
}
\newcommand{\intoplusAux}[2]{%
  \ooalign{%
    \hfil$#1\int$\hfil\cr
    \hfil$#1\oplus\vphantom{\int}$\hfil\cr
  }%
}

\makeatletter
\newcommand*\bigcdot{\mathpalette\bigcdot@{.5}}
\newcommand*\bigcdot@[2]{\mathbin{\vcenter{\hbox{\scalebox{#2}{$\m@th#1\bullet$}}}}}
\makeatother

\def\R{{{\mathbb R}}}
\def\P{{{\mathbb P}}}
\def\C{{{\Bbb C}}}

\def\Z{{{\mathbb Z}}}

\def\ocal{{\mathcal{O}}}

\title{Adelic sigma models and $L$-functions}
\author{Sean~A.~Hartnoll and Ming~Yang}
\affil{\it Department of Applied Mathematics and Theoretical Physics, \\
\it University of Cambridge, Cambridge CB3 0WA, UK
}
\date{}

\begin{document}

\maketitle

\begin{abstract}

This paper introduces adelic sigma models, in which a particle moves on an adelic homogeneous space and where the diagonal rational symmetry is gauged. We give a self-contained account of the number theory behind these models and obtain their partition functions in terms of $L$-functions. In the simplest example the symmetry of the model is the group $GL(1,{\mathbb A})$ over the adeles ${\mathbb A}$ and the gauge group is $GL(1,{\mathbb Q})$. The partition function in this case is given by moments of the Riemann zeta function. We focus on a richer model based on the quaternions. The particle now hops on the `adelic forest' of all Bruhat-Tits trees, individually familiar from the $p$-adic AdS/CFT correspondence. Gauging ties together the motion on all of these trees through a single quantum rotor. The spin $\ell/2$ of the rotor determines the weight $\ell+2$ of a family of modular forms whose $L$-functions, averaged over the family, give the partition function. At large $\ell$ such averages are captured by random matrix theory. This fact may suggest a gravitational interpretation of the model.

\end{abstract}

\newpage

\tableofcontents

\newpage

\section{Motivation and summary}

It is remarkable that functions introduced for the study of number theory, such as the Riemann zeta function, have turned out to have deep connections to physics. The most well-developed correspondence is between quantum chaos and the statistics of Riemann zeros \cite{RevModPhys.83.307, Wolf_2020}. A distinct physical interpretation of the zeta function is as a `primon gas' \cite{julia1990statistical}. Using the Euler product,
\be\label{eq:Rzeta}
\zeta(s) \equiv \sum_{n=1}^\infty \frac{1}{n^s} = \prod_{p \in \P} \frac{1}{1 - p^{-s}} = \text{Tr}_\mathcal{H} e^{-s \sum_{p \in \P} \log p \, N_p} \,.
\ee
The final step recognises the Euler product factors as Bose-Einstein distributions for oscillators with energy $\log p$.
The trace is over the Fock space $\mathcal{H}$ of independent oscillators labelled by the primes and with number operator $N_p$.

The key properties of the Riemann zeta function extend to $L$-functions, and these also admit primon gas interpretations \cite{bakas, Hartnoll:2025hly, DeClerck:2025mem}. Our original motivation for considering this generalisation is that the primon gas of $L$-functions associated to certain Maa\ss{} forms may give a `dual' description of the wavefunction of the universe close to a chaotic BKL singularity \cite{Hartnoll:2025hly, DeClerck:2025mem}. However, a simple free oscillator Hamiltonian as in (\ref{eq:Rzeta}) has thrown away the intricate mathematical structure that underpins the existence of $L$-functions. In this paper we will obtain $L$-functions as building blocks of the partition function of a different class of physical systems that we call adelic sigma models. These systems have adelic symmetry groups and thereby give a physical perspective on the well-established correspondence between modular forms and so-called automorphic representations \cite{Kudla2004}.

We will focus on adelic sigma models associated to quaternionic modular forms. These have a rich structure that will clearly motivate the adelic construction. We will assemble the moving parts in \S\ref{sec:Hurwitz}, \S\ref{sec:Dedekind} and \S\ref{bethe primon} before introducing adeles in \S\ref{sec:global}. With the adelic perspective at hand, it will be straightforward to take a step back to the very simplest adelic sigma model in \S\ref{sec:zetaR}, whose partition function is given in terms of the Riemann zeta function. In the remainder of the introduction we give a bird's-eye view of the logic that we will be following.

\begin{figure}[h!]
    \centering
    \includegraphics[width=\linewidth]{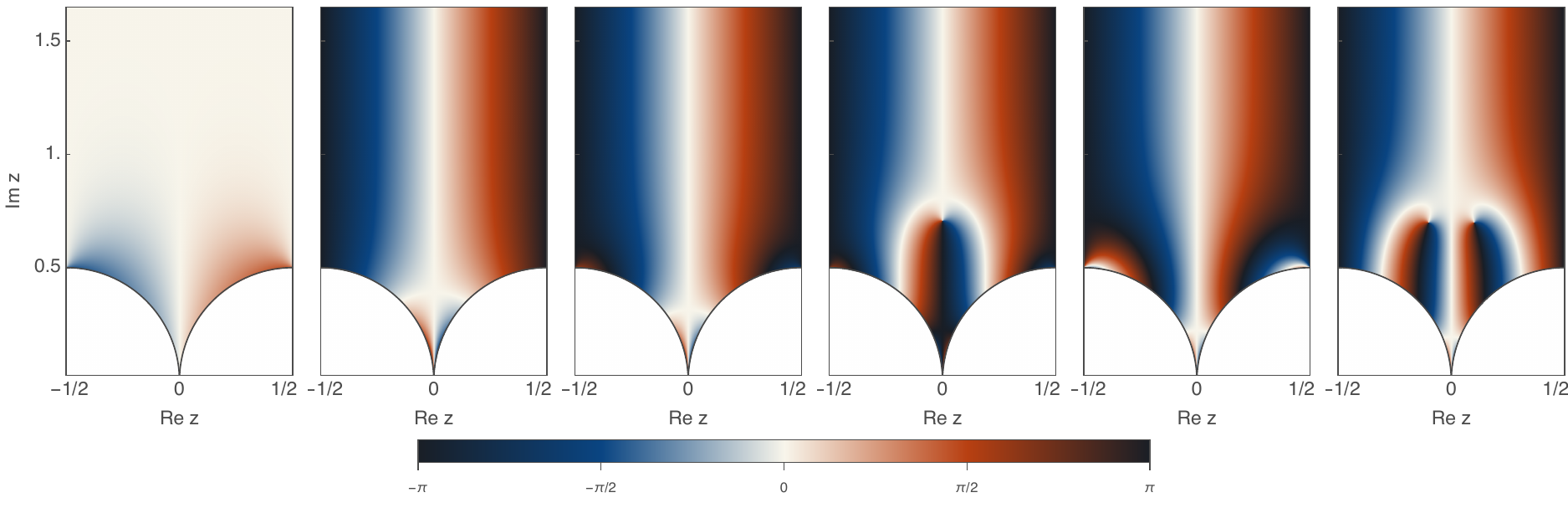}
    \caption{Phase $\arg \Theta(z)$ of modular forms, plotted in the fundamental domain of $\Gamma_0(2)$ in the upper half plane. From left to right these have weight $2,8,10,14,14,16$. The first is an Eisenstein form while the remainder are cuspidal newforms. Plotted using the \href{https://www.lmfdb.org/}{LMFDB database}.}
    \label{fig:modular}
\end{figure}

In \S\ref{sec:Dedekind} we review the construction of classical modular forms given by (harmonically weighted) quaternionic theta functions. These can equivalently be understood as the newforms of the congruence subgroup $\Gamma_0(2)$. In Fig.~\ref{fig:modular} we have plotted the 
six lowest-weight forms in this class.
The Mellin transform of these modular forms gives the $L$-functions
\be
\Theta(z) = \sum_{m=1}^\infty a_m e^{2 \pi i m z} \quad \xrightarrow{\text{Mellin}} \quad L(s) = \sum_{m=1}^\infty \frac{a_m}{m^s}  \,.
\ee
We then use Hecke theory, see \S\ref{sec:Dedekind}, to obtain an Euler product representation
\be\label{eq:Lone}
L(s) = \frac{1}{1-a_2 2^{-s}} \prod_{p >2} \frac{1}{1 - a_p p^{-s} + p^{1+\ell}p^{-2s}}  \equiv \prod_{p \in {\mathbb{P}}} L^{(p)}(s)\,.
\ee
Here $\ell+2$ is the weight of the form $\Theta(z)$. The prime $p=2$ is special (`ramified') because we are in $\Gamma_0(2)$. Eq.~(\ref{eq:Lone}) is the analogue of the Riemann zeta Euler product (\ref{eq:Rzeta}). In \cite{Hartnoll:2025hly} we factorised the denominators of (\ref{eq:Lone}) in terms of Bose-Einstein distributions and thereby interpreted the $L$-function as a charged primon gas, with a Hamiltonian similar to (\ref{eq:Rzeta}). In this paper we obtain a deeper primon understanding of (\ref{eq:Lone}).

\begin{figure}[h]
    \centering
    \includegraphics[width=\linewidth]{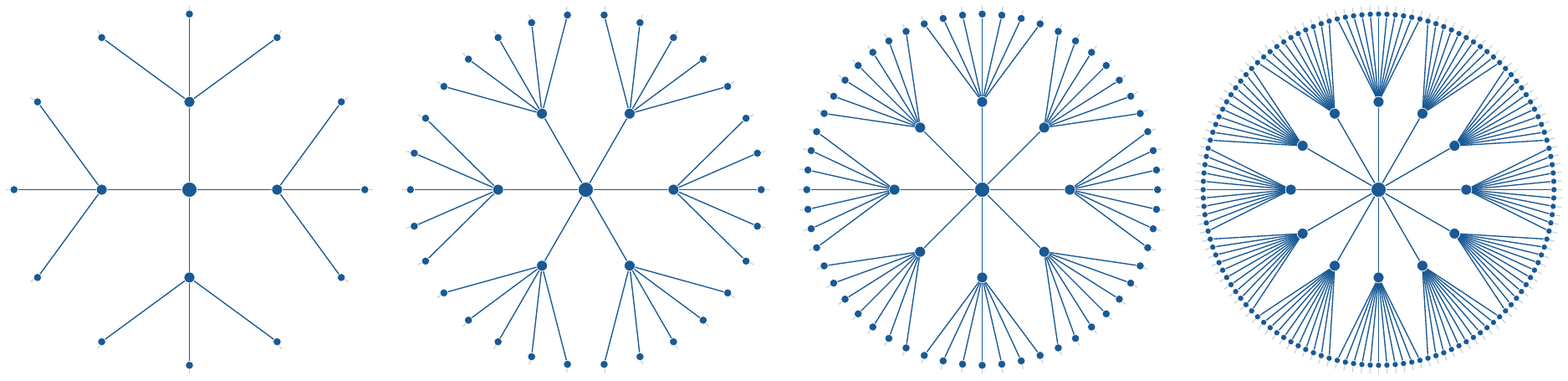}
    \caption{First few layers of a Bethe lattice (or, Bruhat-Tits tree) with $p=3,5,7,11$, respectively.}
    \label{fig:blue}
\end{figure}

A celebrated result of Deligne shows that
\be
\lambda_p \equiv \frac{a_p}{p^{\ell/2}} \in [-2 \sqrt{p},2\sqrt{p}] \,,
\ee
for each prime Fourier coefficient $a_p$. This range is precisely the energy band for a particle hopping in a $(p+1)$-connected Bethe lattice, as is well-known in physics \cite{PhysRevB.63.155110} and mathematics \cite{lubotzky1994discrete} (and reviewed in \S\ref{bethe primon}). We show examples of such Bethe lattices in Fig.~\ref{fig:blue}.
Let $T_p$ be the nearest-neighbour hopping operator on the tree. This operator commutes with all the generators of the symmetry group of the tree, which turns out to be the $p$-adic group $PGL(2,\mathbb{Q}_p)$. The eigenstates of $T_p$ with energy $\lambda_p$ therefore lie in a representation of this symmetry group known as a principal series representation. The Euler factors in (\ref{eq:Lone}) are just the Green's function of the hopping operator in the corresponding representation, parameterising the energy as $E(s) \equiv p^s + p^{1-s}$,
\be\label{eq:vevone}
\left. \frac{p^s}{E(s) - T_p}\right|_{|\lambda_p\rangle} = \frac{p^s}{p^s + p^{1-s} - \lambda_p} = L^{(p)}\left(s + \tfrac{\ell}{2}\right) \,.
\ee
An individual Euler factor can thus be reconstructed from a `Bethe lattice primon' in a particular representation of $PGL(2,\mathbb{Q}_p)$. We review in \S\ref{bethe primon} and \S\ref{sec:global}
how the $p+1$ hops that can be taken from a given node in the $p$th tree are in correspondence with the $p+1$ Hurwitz quaternion primes with norm $p$, introduced in \S\ref{sec:Hurwitz}. The prime decomposition of a given Hurwitz quaternion integer therefore
defines an action on the collection of all trees, which we call a forest.

The actual values of $\lambda_p$ are fixed by the modular invariance of $\Theta(z)$. As an illustration, Table \ref{tab:newform} shows the values of $\lambda_p$ for the cusp forms in Fig.~\ref{fig:modular} and the Bethe lattices of Fig.~\ref{fig:blue}.
\begin{table}[h]
  \centering
  \small
  \renewcommand{\arraystretch}{1.7}
  \begin{tabular}{crrrr}
    \hline
    weight & $p=3$ & $p=5$ & $p=7$ & $p=11$ \\
    \hline
    8  & $\frac{4}{9}$ & $-\frac{42}{25}$ & $\frac{1016}{343}$ & $\frac{1092}{1331}$ \\
    10 & $-\frac{52}{27}$ & $\frac{174}{125}$ & $-\frac{136}{343}$ & $-\frac{56148}{14641}$ \\
    14 & $-\frac{68}{27}$ & $\frac{798}{3125}$ & $-\frac{433432}{117649}$ & $\frac{147252}{161051}$ \\
    14  & $\frac{412}{243}$ & $-\frac{2298}{625}$ & $\frac{9176}{16807}$ & $\frac{224052}{161051}$ \\
    16  & $\frac{2084}{729}$ & $\frac{18102}{15625}$ & $\frac{8}{117649}$ & $-\frac{8717268}{1771561}$ \\
    \hline
  \end{tabular}
  \caption{Tree energy eigenvalues $\lambda_p \equiv \frac{a_p}{p^{\ell/2}}$ for the five newforms of $\Gamma_0(2)$ shown in Fig.~\ref{fig:modular}, normalised with $a_1=1$. Using values from the \href{https://www.lmfdb.org/}{LMFDB database}}
  \label{tab:newform}
\end{table}
In the Euler factor (\ref{eq:vevone}), however, the specific representation $\lambda_p$ must be chosen by hand on the lattice primon side of the correspondence. This is not yet, then, a self-contained `dual' description of the modular form. The adelic construction in \S\ref{sec:global} upgrades the primon description to dynamically and globally select the representations. This requires one further ingredient, as we now outline.

\begin{figure}[h]
    \centering
    \includegraphics[width=\linewidth]{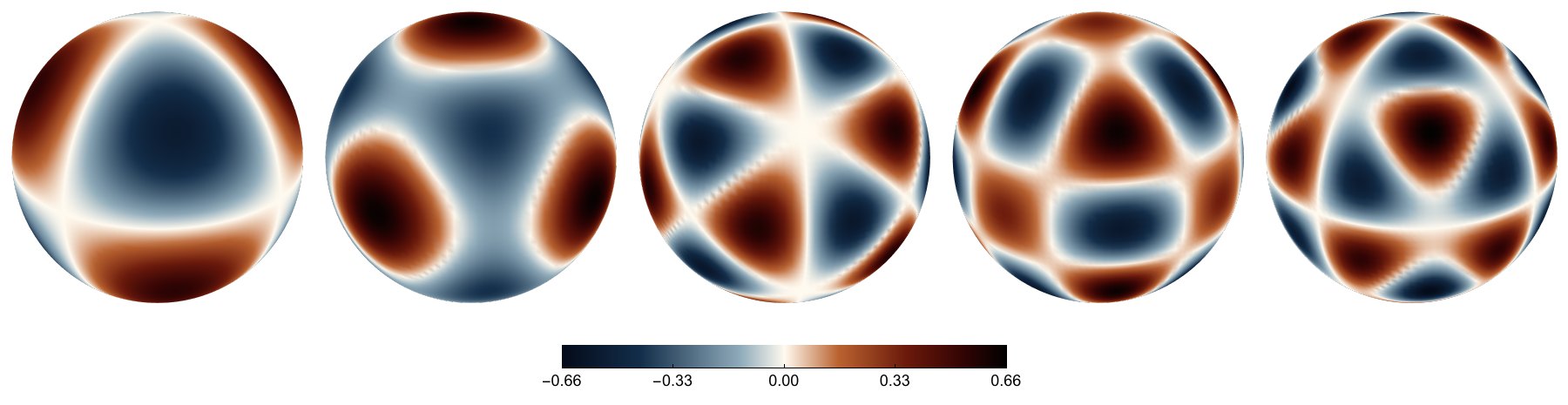}
    \caption{Normalised spherical harmonics for the five newforms of $\Gamma_0(2)$ shown in Fig.~\ref{fig:modular}. See Appendix \ref{app:modproofs} for the construction of these spherical harmonics.}
    \label{fig:harmonics}
\end{figure}

Each cuspidal form $\Theta(z)$ turns out to have, in addition to a collection of representations of $PGL(2,\mathbb{Q}_p)$, an associated spherical harmonic on $S^2$ with spin $\frac{\ell}{2} \in \Z$. 
In Fig.~\ref{fig:harmonics} we plot the spherical harmonics attached to the five lowest-weight cuspidal forms.
Unit norm quaternions act on $S^2$ as $SU(2)$ rotations. The harmonics in Fig.~\ref{fig:harmonics} are invariant under rotations by unit Hurwitz integers, which form the binary tetrahedral group. The remaining Hurwitz integers, when normalised, rotate the harmonics. Lubotzky, Phillips and Sarnak
have explained that the $PGL(2,{\mathbb Q}_p)$ energies $\lambda_p$ and the invariant harmonic for each newform are all determined as follows \cite{LPS1986, LPS1987}: attach a spin to every node in the forest of Bethe lattices and require that the configuration be invariant under the simultaneous action of Hurwitz integers as hopping on the lattices and rotations of the spin. This fact is the basis of our adelic sigma model in \S\ref{sec:global}.

The target space of the adelic sigma model is $S^2$ times the forest of all Bruhat-Tits trees (we will use `Bethe lattice' and `Bruhat-Tits tree' indistinguishably). We define the adeles ${\mathbb A}$ in \S\ref{sec:global} and recall how they simultaneously describe all of these factors. We explain that the target space is equal to the quotient of its adelic symmetry group $G({\mathbb A})$ by the stabiliser of a point. This is why we call the model a sigma model. The partition function describes the motion of a particle in the adelic target space over $M$ discrete Euclidean time steps. One may also think of the model as a statistical mechanics on a chain of $M$ sites. The final ingredient is to gauge a subgroup $G({\mathbb Q})$ --- we recall in \S\ref{sec:global} that a fundamental property of the adeles is that the rationals embed into them as a lattice. This gauging is thus very natural and implements the Lubotzky-Phillips-Sarnak identification of lattice hopping and sphere rotations. The partition function then takes the form
\be\label{eq:ZM1}
Z_M(s,\tau) \equiv \frac{1}{|G({\mathbb Q})|^M}\sum_{\{a_t\,,\,{\bf x}_t\}} e^{-S_M[\{a_t\,,\,{\bf x}_t\};s,\tau]} \,.
\ee
Here ${\bf x}_t$ is a point in the adelic target space and $a_t$ is the gauge field, with $t$ running over the $M$ time steps. The weight $e^{-S_M}$ is given by a $G({\mathbb A })$-invariant transfer matrix for each time step.

The $\tau$ argument of the partition function (\ref{eq:ZM1}) controls the relative contribution of the different spin sectors, labelled by $\ell$. Transforming to a fixed-$\ell$ ensemble we evaluate (\ref{eq:ZM1}) to obtain
\be\label{eq:main}
Z_M(s,\ell) = \sum_{i_\ell}L_{\ell i_\ell}(s + \tfrac{\ell}{2})^M \,.
\ee
The sum is over all of the quaternionic $L$-functions with weight $\ell+2$. The expression (\ref{eq:main}) is our central result --- we have built a physical system using the natural ingredients and symmetries underpinning quaternionic modular forms and shown that its partition function is given in terms of $L$-functions. Elements of this construction such as adeles, Hurwitz primes and $p$-adic symmetry groups may be unfamiliar to many physicists, while others are remarkably bread-and-butter, including nearest-neighbour hopping operators, spherical harmonics and gauge symmetries.

Viewed as an elaborate spin-chain it is natural to consider the thermodynamic large-$M$ limit of (\ref{eq:main}), and we do this in \S\ref{sec:rotor}. In that limit a single $L$-function dominates and there can be phase transitions between them. Alternatively, it is also natural to leverage the powerful large-$\ell$ statistical properties of $L$-functions, at fixed low values of $M$. We do this in \S\ref{sec:baby}. It is especially interesting to consider the theory on the critical line, $s \in 1 + i \R$. We emphasise a strong parallel with averaging in quantum gravity, including the emergence of random matrix theory and an interpretation of $M$ as the number of boundaries or, likely better, $D$-brane insertions.

In \S\ref{sec:zetaR} we return to the Riemann zeta function. We construct another adelic sigma model, of the form (\ref{eq:ZM1}) but using a simpler adelic homogeneous space with no quaternions. The partition function is now given by moments of the Riemann zeta function along an imaginary axis:
\be
z_M(s,\tau) = \frac{1}{2 \pi} \int_{\R} e^{- M \tau v^2} |\zeta(s + i v)|^{2M} dv \,.
\ee
We recall that this is an interesting mathematical quantity, especially when $s=\frac{1}{2}$. Finally in \S\ref{sec:disc} we end with a forward-looking discussion. Aiming to keep the text flowing, we introduce only a minimal number of concepts in the main text with more detailed derivations (and their associated baggage) contained in the Appendices. Many of these derivations can be found in one form or another in textbooks or can be easily reconstructed from LLMs, we hope that the Appendices are nonetheless a useful self-contained resource.

\section{The Hurwitz quaternion integers}\label{sec:Hurwitz}

In this section we define the quaternion algebra and the Hurwitz integers. These integers will be the lattice used to build the modular forms of \S\ref{sec:Dedekind}. We then recall the form of unique factorisation appropriate to the noncommutative quaternion setting. Proofs are in Appendix \ref{app:proofs}. An accessible treatment of the results covered in this section, with a very similar logic, is \cite{coan2012factorization}. This material can also be found in chapter 11 of \cite{voight2021quaternion} and 
in e.g.~\cite{ConwaySmith2003,davidoff1945elementary}.

\subsection{The quaternions}

The quaternions $\mathbb H$ are numbers of the form
\be\label{eq:quaternion Hamilton}
q \equiv a + b i + c j + d k \,,
\ee
where $a,b,c,d \in \R$ and
\be\label{eq:quaternion:ijk}
i^{2}=j^{2}=k^{2}=ijk=-1 \,.
\ee
Quaternions can be represented as complex matrices via the embedding $\Phi:\mathbb H\hookrightarrow M_{2}(\mathbb C)$, where
\be\label{eq:matrix}
\Phi(q) \equiv \left(
\begin{array}{cc}
a + i b & i d + c \\
i d - c & a - i b
\end{array}
\right) \,.
\ee
Quaternion multiplication is then just matrix multiplication: $\Phi(q_1 q_2) = \Phi(q_1) \Phi(q_2)$.

Quaternion conjugation is defined by the anti-involution
\begin{equation}\label{eq:involution}
\bar q \equiv a-bi-cj-dk.
\end{equation}
This corresponds to taking the hermitian conjugate of the matrix (\ref{eq:matrix}), $\Phi(\bar q) = \Phi(q)^\dagger$. The norm (sometimes called the `reduced' norm) is then
\be\label{eq:norm}
N(q) \equiv q\bar q=a^{2}+b^{2}+c^{2}+d^{2}\in\mathbb R_{\ge0} \,, 
\ee
i.e.~the {\it square} of the magnitude, which obeys
\be
\qquad N(qr)=N(q)N(r) \,.
\ee
In terms of the matrix (\ref{eq:matrix}), the norm $N(q)=\det \Phi(q)$.
From (\ref{eq:norm}), the quaternions $\hat q$ with unit norm form an $S^3$. Furthermore, $\Phi(\hat q)\in SU(2)$ because
\begin{equation}\label{eq:unitary}
\Phi(\hat q)^\dagger \Phi(\hat q)= {\mathbb 1}_2 \,.
\end{equation}

\subsection{The Hurwitz order and Hurwitz primes}
\label{sec:order}

The most na\"ive set of quaternion integers is the
Lipschitz order, which have $a,b,c,d \in \Z$.
However this order is not Euclidean with respect to the norm (\ref{eq:norm}), which is a key property that we will use for prime factorisation. To render the order Euclidean, see Appendix \ref{app:proofs}, one must pass to a denser lattice, called the Hurwitz order:
\begin{equation}\label{eq:HurwitzOrder}
\mathcal O \equiv
\Bigl\{
a+bi+cj+dk \;\Bigm|\;
a,b,c,d\in\mathbb Z
\ \text{ or }\ 
a,b,c,d\in\mathbb Z+\tfrac12
\Bigr\} \,.
\end{equation}
Thus $\ocal$ is the $\mathbb Z$-lattice generated by $\{1,i, j, \frac{1+i+j+k}{2}\}$, and the root lattice of the $F_4$ Lie algebra.

The units of $\mathcal O$, denoted $\mathcal O^\times$, are the $24$ Hurwitz elements of norm $1$. Explicitly, these are the 16 elements of the form $\frac{\pm 1 \pm  i \pm j \pm k}{2}$ together with the 8 elements $\{\pm 1, \pm i, \pm j, \pm k\}$. The units form the binary tetrahedral group under multiplication and will be important later.

A non-unit $q\in\mathcal O$ is called Hurwitz prime (or irreducible) if whenever $q=rs$ with $r,s\in\mathcal O$, then either $r$ or $s$ is a unit. The Hurwitz primes can be characterised as follows:
\begin{equation}\label{eq:irred}
q \text{ irreducible } \iff N(q) \text{ is a rational prime.}
\end{equation}
Recall that the `rational primes' are just the ordinary primes $\P \subset \Z$. It is immediate from (\ref{eq:irred}) that a rational prime $p$ cannot also be a Hurwitz prime, because $N(p)=p^2$ is not a rational prime. Examples of Hurwitz primes according to (\ref{eq:irred}) are then $1+i$ (with norm 2), $1+i+j$ (with norm 3) and $2+i$ (with norm 5). A proof of (\ref{eq:irred}) is given in Appendix \ref{app:proofs}. It is then also shown in the appendix that for $p \neq 2$, i.e. for odd primes, and up to left multiplication by units:

\begin{theorem} There are $p+1$ Hurwitz primes with norm $p$.\label{th:count}
\end{theorem}

Thus, for example, 4 distinct primes with norm 3 are $1 \pm i \pm j$ and 6 distinct primes with norm 5 are $\{2 \pm i,2 \pm j,2 \pm k\}$. The algorithmic construction of Hurwitz primes with a given norm is described in Appendix \ref{app:proofs}.
The only Hurwitz prime of norm 2 is, up to units, given by $1+i$. This rational prime $2 = - i (1+i)^2$, and is said to ramify rather than split in the Hurwitz integers. The isomorphism to the matrix algebra $M_2({\mathbb F}_p)$ used in the proof of Theorem \ref{th:count} does not hold in this case. Theorem \ref{th:count} also holds up to right multiplication by units.

Because quaternions are noncommutative, factorisation requires an ordering of the primes. A proof of the following statement is given in Appendix \ref{app:proofs}:

\begin{theorem} \label{thm:factor} Let $q \in \ocal$ be nonzero and non-unit. Given the rational prime factorisation of the norm, $N(q) = \prod_{i=1}^n p_i$, then there exists a factorisation of $q$ over Hurwitz primes
\be\label{eq:Hfactor}
q = q_1 q_2 \cdots q_n \,,
\ee
such that $N(q_i) = p_i$. A factorisation exists for any ordering of the Hurwitz prime norms.
\end{theorem}

Suppose that we fix an ordering. We may then ask whether the factorisation in (\ref{eq:Hfactor}) is unique. There are two separate issues. The first has to do with any rational prime factors of $q$. These can be split non-uniquely, for example 
 $5=(2 + i)(2-i) = (2 + j)(2-j)$. To deal with this we note that
the rational prime factors of $q$ commute and hence can be isolated to write
\be\label{eq:rat+prim}
q = q_\text{rat} \, q_\text{prim} \,,
\ee
where $q_\text{rat}$ is the largest positive integer such that $q \in q_\text{rat} \ocal$ and the `primitive' part $q_\text{prim}$ contains no rational prime factors. The different splittings that cause the Hurwitz prime factorisation of $q_\text{rat}$ to be non-unique are called recombinations. The primitive part $q_\text{prim}$ in (\ref{eq:rat+prim}) now has a unique factorisation up to `unit migration'. This is a mild effect in which Hurwitz units are redistributed among the prime factors, see Appendix \ref{app:proofs}.

In the remainder we will fix the ordering of rational primes to be $\{p_1,p_2,p_3, \cdots\}=\{2,3,5,\cdots\}$ and group factors by prime powers. Thus, if $N(q)=\prod_i p_i^{r_i}$ we will write
\begin{equation}\label{eq:primepower-grouping}
q=q_1 q_2 \cdots q_n \,, \qquad \text{where}
\qquad N(q_i)=p_i^{r_i} \,.
\end{equation}
The $q_i$ factors in (\ref{eq:primepower-grouping}) are thus products of Hurwitz primes with the same norm. These individual factors are not affected by recombination and hence (\ref{eq:primepower-grouping}) is unique up to unit migration.
The $q_i$ factor with norm $N(q_i) = p_i^{r_i}$ is a `word' written in an alphabet of $p_i+1$ non-commuting letters. The space of such words will be the trees of \S\ref{bethe primon}.

\section{Quaternionic modular forms and their $L$-functions}\label{sec:Dedekind}

In this section we will review modular forms that are constructed using the Hurwitz integer lattice (\ref{eq:HurwitzOrder}). They will be modular forms of the 
congruence subgroup $\Gamma_0(2)$, where
\be\label{eq:gamma2}
\Gamma_0(2) \equiv \Bigl\{ \left(\begin{array}{cc} a & b \\ c & d\end{array} \right) \in SL(2,\Z) \; \Bigm| \; c = 0 \text{ (mod 2)}\Bigr\} \,.
\ee
This is the natural modular group associated to the Hurwitz integers. The restriction on $c$ in (\ref{eq:gamma2}) is related to the fact that the dual lattice to the Hurwitz lattice contains elements with half-integer norm, as we will see below. A modular form $f(z)$ of weight $k$ is holomorphic in the upper half plane and transforms as $f((a z + b)/(c z + d)) = (c z + d)^k f(z)$. The key facts we wish to review are that these forms are so-called Hecke eigenforms and that their Hecke eigenvalues define an associated $L$-function, e.g.~\cite{zagier1992introduction, zagier2008elliptic}. In the following \S\ref{bethe primon} we will show that the individual Euler product factors of the $L$-function can be interpreted as the Green's function of a particle hopping on a Bethe lattice, also known as the Bruhat-Tits tree. We will argue below that these particles define the natural primon gas associated to quaternionic modular forms.

\subsection{Modular form and Hecke operators}
\label{sec:modularA}

The Hurwitz lattice theta function is the following holomorphic function:
\begin{equation}\label{eq:theta_zeta}
    \Theta(z) \equiv \sum_{q\in\O}e^{2\pi i z N(q)} \,,
\end{equation}
with $z$ in the complex upper half plane. We will now show that the theta function (\ref{eq:theta_zeta}) is a weight two modular form of the congruence subgroup $\Gamma_0(2)$. This is a consequence of the fact that the dual lattice to the Hurwitz integer lattice is
\begin{equation} 
\ocal^\vee = \Bigl\{
a+bi+cj+dk \;\Bigm|\;
a,b,c,d\in\mathbb Z
\ \text{ with }\ 
a + b + c + d = 0 \pmod 2
\Bigr\}  \,.
\end{equation} 
This is the root lattice of the $D_4$ algebra. We may note that the dual lattice and the original lattice are related by multiplication by the Hurwitz prime of norm 2,
\be\label{eq:root}
\ocal^\vee = \ocal \, (1+i) \,.
\ee
A Poisson re-summation of the lattice sum then gives (using $\text{vol}(\ocal)=\frac12$ in the second step)
\be
\Theta(i y) = \sum_{q\in\O}e^{- 2\pi y N(q)} = 2 \sum_{q\in\O^\vee} \frac{1}{4 y^2} e^{- \frac{\pi}{2 y} N(q)} =
\frac{1}{2 y^2} \sum_{q \in \ocal} e^{- \frac{\pi}{y} N(q)} = \frac{1}{2 y^2}
\Theta\left(\frac{i}{2 y}\right) \,. \label{eq:inv1}
\ee

The relation (\ref{eq:inv1}) can be analytically continued to arbitrary $z$, giving $\Theta(\frac{-1}{2z}) = - 2 z^2 \Theta(z)$. This is not a transformation in $\Gamma_0(2)$ but is rather the so-called Fricke involution. However, the theta function is also trivially invariant under $\Theta(z+1) = \Theta(z)$ because $N(q)$ is an integer. Performing a Fricke involution, a translation and then another Fricke involution gives $\Theta(\frac{z}{1-2z}) = (1- 2 z)^2 \Theta(z)$. This transformation together with translations generates $\Gamma_0(2)$ and shows that $\Theta(z)$ is a weight-two modular form. Indeed, the theta function can be written in terms of the more familiar Eisenstein series or Jacobi theta functions as
\be\label{eq:guise}
\begin{aligned}
\Theta(z) & = 2 E_2(2z)- E_2(z) = \theta_3(2z)^4 + \theta_2(2z)^4 \\
& = 1 +24 \left( Q + Q^2 + 4 Q^3 + Q^4 + 6 Q^5 + \cdots \right) \,.
\end{aligned}
\ee
Recall that $\theta_3(z) = \sum_{m \in \Z} e^{\pi i z m^2}$, $\theta_2(z) = \sum_{m \in \Z} e^{\pi i z (m+\frac{1}{2})^2}$ and we set $Q \equiv e^{2 \pi i z}$. Because $\Theta(z)$ is the generating function for the Hurwitz order, the coefficient of $Q^k$ in (\ref{eq:guise})
is the number of Hurwitz integers with norm $k$. The factor of 24 comes from the Hurwitz units while $4 = 3+1$ and $6 = 5+1$ are the counts of Hurwitz primes expected from theorem \ref{th:count}. The presence of a $Q^0$ term in (\ref{eq:guise}) means that this form, unlike the others that we define shortly, is not a cusp form.

In the guise (\ref{eq:guise}), the modular form $\Theta(z)$ may be familiar. It is the superpotential of ${\mathcal N} = 1$* $SU(2)$ Yang-Mills theory \cite{Ritz:2006ji}, from which it follows that the subgroup of the $SL(2,\Z)$ $S$-duality transformations mapping the Higgs vacuum to itself is $\Gamma_0(2)$. Relatedly \cite{Dorey:1999sj}, this modular form determines the singularities of the Coulomb branch of ${\mathcal N} = 2$* $SU(2)$ Yang-Mills theory \cite{Hollowood:2015oma}. The form $\Theta(z)$ also appears in the $K3$ twined elliptic genus \cite{Eguchi:2010fg}. In that context $\Gamma_0(2)$ preserves the twining boundary conditions of the torus partition function. It would be interesting to see if the adelic sigma model perspective we develop below has any bearing on these quantities.

The theta function is a Hecke eigenform. The prime Hecke operators are especially important for us, as they will provide the bridge to the Bethe lattice. For $p$ an odd rational prime define
\be\label{eq:heckeA}
T_p f(z) \equiv p f(pz) + \frac{1}{p} \sum_{b=0}^{p-1} f\left(\frac{z+b}{p} \right) \,.
\ee
This operator averages the function over $p+1$ rescalings.
We show in Appendix \ref{app:modproofs} that
\be\label{eq:tpmod}
T_p \Theta(z) = (p+1) \Theta(z)\,.
\ee
The ramified case $p=2$ is different. The relevant operator is now $U_2f(z) = \frac{1}{2} [f(\frac{z}{2}) + f(\frac{z+1}{2})]$. A calculation similar in flavour to the one in Appendix \ref{app:modproofs} shows that $U_2\Theta(z) = \Theta(z)$.

\subsection{Harmonically weighted modular forms}
\label{sec:twisted}

The modular form of the previous \S\ref{sec:modularA} can be generalised to forms with non-constant Hecke eigenvalues. This will be interesting from the perspective of the Bethe lattice shortly. The harmonic weighting of the modular form of \S\ref{sec:modularA} is possible because, as we noted in (\ref{eq:unitary}), unit quaternions form the group $SU(2)$.

Let
\be
f(x) \equiv T_{a_1 \cdots a_\ell} x^{a_1} \cdots x^{a_\ell} \,,
\ee
where $T$ is a symmetric, tracefree tensor and $x \in \R^4$. Upon restriction to $S^3$, these polynomials become the $(\ell+1)^2$ (hyper)spherical harmonics with Laplacian eigenvalue $\ell (\ell+2)$. A Hurwitz integer defines a point $q \in \R^4$ and hence we can write the harmonically weighted theta function
\be\label{eq:theta_P_def}
\Theta_f(z) \equiv \sum_{q\in\O} f(q) e^{2\pi i z N(q)} \,.
\ee
The behaviour of this function under a modular transformation follows by similar steps to (\ref{eq:inv1}),
\begin{align}
\Theta_f(iy) & = \sum_{q\in\O} f(q) e^{- 2\pi y N(q)} = 2 \sum_{q\in\O^\vee} \frac{1}{4 y^2} \left(\frac{1}{2 i y} \right)^\ell f(q) e^{- \frac{\pi}{2 y} N(q)} \\
& =
- 2 \left(\frac{1}{2 i y}\right)^{\ell+2} \sum_{q \in \ocal} f(q(1+i)) e^{- \frac{\pi}{y} N(q)} = - \left(\frac{1}{\sqrt{2} i y}\right)^{\ell+2}
\Theta_{f \circ u}\left(\frac{i}{2 y}\right) \,. \label{eq:rot}
\end{align}
The traceless property of $T$ is important for computing the Fourier transform in the second step.
In the final expression, the unit norm quaternion $u \equiv \frac{1+i}{\sqrt{2}}$ and $f\circ u(q) \equiv f(q u)$.

The transformation (\ref{eq:rot}) allows us to construct a matrix of weight $k = \ell+2$ modular forms of $\Gamma_0(2)$, by choosing the $f(x)$ to be eigenfunctions under the rotation by $u$. Note that $u^8=1$. In fact, a basis of the $(\ell+1)^2$ hyperspherical harmonics can be chosen that are all, individually, eigenfunctions under this rotation. Identify a unit quaternion $\hat q \equiv q/|q|$ with an $SU(2)$ matrix via the standard map (\ref{eq:matrix}). Under this map $u = e^{i \frac{\pi}{4} \sigma_3}$, with $\sigma_3$ the Pauli matrix. Now consider a basis given in terms of the Wigner $D$-functions
\be\label{eq:flm}
f^\ell_{m_L m_R}(q) \equiv N(q)^{\frac{\ell}{2}} D^{\ell/2}_{m_L m_R}\left(\hat q\right) \,.
\ee
Recall that the $D$-functions are the $(\ell+1)$-dimensional matrix representation of $SU(2)$, with $m_L$ and $m_R$ each taking the values $-\frac{\ell}{2},-\frac{\ell}{2}+1, \cdots, \frac{\ell}{2}$.
In particular, $D^{\ell/2}_{m_L m_R}\left(\hat q u\right) = D^{\ell/2}_{m_L m_R}\left(\hat q\right) e^{i \frac{\pi}{2} m_R}$.
Thus we have the $(\ell+1)\times(\ell+1)$ matrix of modular forms
\be\label{eq:modtwisted}
\Big[\Theta_{\ell}(i y)\Big]_{m_L m_R} \equiv \sum_{q\in\O} f_{m_L m_R}^\ell(q) e^{- 2\pi y N(q)} = - \frac{e^{i \frac{\pi}{2} m_R}}{\left(\sqrt{2} i y\right)^{\ell+2}} \left[\Theta_{\ell}\left(\frac{i}{2y}\right)\right]_{m_L m_R} \,.
\ee
In this context $e^{i \frac{\pi}{2} m_R}$ is equal to (the negative of) the so-called Fricke eigenvalue.
We may note that $u^2 = i$ is a Hurwitz unit. This means that if one repeats the transform in (\ref{eq:rot}) a second time, the sum over Hurwitz integers brings the theta series back to itself. It follows that the Fricke eigenvalue must be $\pm 1$ and hence only even $m_R$ (which requires $\ell$ even) lead to nonvanishing modular forms.

In Appendix \ref{app:modproofs} we explain that, even when $\ell$ is even, many of the entries in the matrix (\ref{eq:modtwisted}) will be zero or linearly dependent on other entries, so one obtains fewer modular forms than is naively estimated from (\ref{eq:modtwisted}). The first nontrivial form arises at weight $k = 2+\ell = 8$ and admits a very explicit expression in terms of the eta function
\be\label{eq:theta6}
\Theta^{(6)}(z) \equiv \eta(z)^8 \eta(2z)^8 = Q - 8 Q^2 + 12 Q^3 + 64 Q^4 - 210 Q^5 - 96 Q^6 + \cdots \,.
\ee
We used a convenient normalisation. Recall that $Q \equiv e^{2 \pi i z}$. The form (\ref{eq:theta6}) has appeared in BPS counting in a CHL heterotic compactification \cite{Bossard:2017wum}. Furthermore, all of the higher weight cusp forms of $\Gamma_0(2)$ are given by $\Theta^{(6)}(z)$ in (\ref{eq:theta6}) multiplied by a polynomial in $\Theta(z)$ and $E_4(z)$ \cite{choie2019periods}. Recall that $\Theta(z)$ was given in (\ref{eq:guise}) while $E_4(z)$ is the weight-four Eisenstein series. We plotted the next few modular forms in Fig.~\ref{fig:modular}. 

For weight $k=2+\ell$ forms, the $p>2$ Hecke operators are defined as
\be\label{eq:heckeB}
T_p f(z) \equiv \frac{1}{p^{\,\ell/2}} \left[ p^{1+\ell} f(pz) + \frac{1}{p} \sum_{b=0}^{p-1} f\left(\frac{z+b}{p} \right)\right] \,.
\ee
The overall $p^{-\ell/2}$ is a convenient normalisation for later. We show in Appendix \ref{app:modproofs} that certain linear combinations $\Theta_{\ell i}(z)$ of the components of the $\Theta_\ell(z)$ matrix in (\ref{eq:modtwisted}) are Hecke eigenforms
\be\label{eq:tptwist}
T_p \Theta_{\ell i}(z) = \lambda_{p\,\ell i} \, \Theta_{\ell i}(z)\,.
\ee
The label $i$ in (\ref{eq:tptwist}) tracks the possible existence of more than one form at a given $\ell$. For example, we saw in the introduction that there are two forms at $\ell = 12$ (weight 14). The `multiplicity one' theorem says that there is a unique normalised Hecke eigenform with a given set of eigenvalues $\lambda_{p\, \ell i}$. The Hecke eigenforms diagonalise the matrix of modular forms (\ref{eq:modtwisted}) in the sense that
\be\label{eq:thetav}
\Big[\Theta_{\ell}(z)\Big]_{m_L m_R} = \sum_i \Theta_{\ell i}(z) \Big[\vec v_{\ell i}\Big]_{m_L} \Big[\vec v^{\,*}_{\ell i}\Big]_{m_R}\,.
\ee
The orthonormal vectors $\vec v_{\ell i}$ are defined in Appendix \ref{app:modproofs}. Conversely, $\Theta_{\ell i}(z) \equiv \vec v^{\, \dagger}_{\ell i} \cdot \Theta_\ell(z) \cdot \vec v_{\ell i}$.

In (\ref{eq:thetav}) we see that each Hecke eigenform $\Theta_{\ell i}(z)$ is associated to a vector $\vec v_{\ell i}$ that lives in a spin-$\frac{\ell}{2}$ representation of $SU(2)$. Because $\frac{\ell}{2} \in \Z$ these can equivalently be thought of as spherical harmonics on $S^2$ --- distinct from (but related to) the hyperspherical harmonics on $S^3$ that we discussed above.
The $S^2$ spherical harmonics will be important for the adelic construction in \S\ref{sec:global}. Some examples are given in Appendix \ref{app:modproofs} while we presented some plots in Fig.~\ref{fig:harmonics}.

The Hecke eigenvalues $\lambda_{p\,\ell i}$ in (\ref{eq:tptwist})
have an explicit definition in Appendix \ref{app:modproofs} in terms of Wigner $D$-functions and Hurwitz primes. Unlike the weight-two form case in (\ref{eq:tpmod}), these eigenvalues
are a highly nontrivial set of numbers. We gave some examples in Table \ref{tab:newform}. They are, nonetheless, constrained by important general results (see e.g.~\cite{beyond}). In particular, the eigenvalues obey the Ramanujan–Petersson-Deligne bound
\be\label{eq:raman}
|\lambda_{p\, \ell i}| \leq 2 \sqrt{p} \,.
\ee
This bound applies to the cusp forms with $\ell \geq 1$, it does not apply to the $\ell = 0$ form of \S\ref{sec:modularA}.  In Appendix \ref{app:modproofs} we show that the bound (\ref{eq:raman}) implies that Hurwitz primes become equidistributed on $S^3$ as $p \to \infty$. The bound allows the parametrisation
\be\label{eq:phase}
\lambda_{p\, \ell i} \equiv 2 \sqrt{p} \cos \theta_{p\, \ell i} \,.
\ee
For a given form, the set of phases $\{\theta_{p\, \ell i}\}_{p \in {\mathbb P}}$ follow the Sato-Tate semicircle distribution, with measure $d \mu = \frac{2}{\pi} \sin^2 \theta d\theta$.
Finally, we note in Appendix \ref{app:modproofs} that $\lambda_{2 \, \ell i} = \pm 1$.

\subsection{$L$-functions and Euler products}
\label{sec:zeta}

$L$-functions are obtained as Mellin transforms of the modular forms we have just discussed. They are given as Dirichlet sums over the Hurwitz integers. Modular symmetry of the forms translates into a reflection symmetry of the $L$-functions. The invariance of the forms under Hecke operators translates into Euler product representations of the $L$-functions. The Euler product representation will lead to the Bruhat-Tits tree perspective in the following \S\ref{bethe primon}.

The harmonically weighted forms of \S\ref{sec:twisted} turn out to be the simplest here. A Mellin transform of the matrix of theta functions $\Theta_\ell(z)$ gives a matrix of so-called completed $L$-functions
\be\label{eq:mellin}
\Big[\Lambda_\ell(s)\Big]_{m_L m_R} \equiv \frac{1}{24}\int_0^\infty y^{s-1} \Big[\Theta_\ell(iy)\Big]_{m_L m_R} dy = \frac{\Gamma(s)}{(2 \pi)^s} \Big[L_\ell(s)\Big]_{m_L m_R} \,,
\ee
where the $L$-functions themselves are
\be\label{eq:zeta2}
\Big[L_\ell(s)\Big]_{m_L m_R} \equiv \frac{1}{24}\sum_{q\in\mathcal O\setminus\{0\}}\frac{D_{m_L m_R}^{\ell/2}(\hat q)}{N(q)^{s-\frac{\ell}{2}}} \,.
\ee
The factor of $\frac{1}{24}$ leads to the conventional normalisation of $L$-functions.
Conversely, the theta series can be obtained from the completed $L$-function by an inverse Mellin transform followed by analytic continuation. The Mellin transform of the modular symmetry (\ref{eq:modtwisted}) implies the reflection formulae
\be\label{eq:ref2}
\Big[\Lambda_\ell(2 + \ell - s)\Big]_{m_L m_R} = e^{i \frac{\pi}{2} (\ell-m_R)} 2^{s-1-\frac{\ell}{2}} \Big[\Lambda_\ell(s)\Big]_{m_L m_R} \,.
\ee
Recall from above that $e^{i \frac{\pi}{2} m_R} = \pm 1$.

The definition of the $L$-function (\ref{eq:zeta2}) and the reflection formula
(\ref{eq:ref2}) also hold for the weight-two modular form discussed in \S\ref{sec:modularA}, putting $\ell = m_L = m_R = 0$. There is, however, a complication with the Mellin transform in that case due to the presence of a $q=0$ term in the theta function sum (\ref{eq:theta_zeta}). This complication is familiar from the analytic continuation of the Riemann zeta function and we will not discuss it here. Indeed, the $L$-function in this case is more properly called the quaternionic zeta function $\zeta_\ocal(s)$.

The Euler product representation of the $L$-functions is now obtained as follows. Let $\Theta_{\ell i}$ be the Hecke eigenforms (\ref{eq:tptwist}). Invariance under $z \to z + 1$ enables  the Fourier expansion
\be\label{eq:fourier}
\Theta_{\ell i}(z) = 24 \sum_{m=1}^\infty a_m e^{2 \pi i m z} \,.
\ee
The factor of 24, coming from the Hurwitz units, ensures the conventional, and useful, normalisation that $a_1=1$. From (\ref{eq:tptwist}) we have that
\be\label{eq:tpharm}
T_p \Theta_{\ell i}(z) = \frac{24}{p^{\,\ell/2}} \sum_{m=1}^\infty \left(a_{mp} + p^{1+\ell} a_{m/p} \right) e^{2 \pi i m z}  = \lambda_{p\, \ell i} \Theta_{\ell i}(z) \,.
\ee
The first step here follows, using simple algebra, from the definition of the Hecke operators in (\ref{eq:heckeB}) together with the filter property of the sum over $b$ in (\ref{eq:heckeB}). See also the comment below (\ref{eq:step4}) in Appendix \ref{app:modproofs}. By definition $a_{m/p}$ vanishes if $p$ does not divide $m$. Considering the $m=1$ harmonic in (\ref{eq:tpharm}) gives $a_{p} = p^{\,\ell/2} \lambda_{p\, \ell i} a_1$. Recalling the normalisation that $a_1 = 1$, we obtain
\be\label{eq:lambdap}
\lambda_{p\, \ell i} = \frac{a_p}{p^{\,\ell/2}} \,.
\ee
This equation says that the Hecke eigenvalues are just the prime Fourier coefficients. Plugging (\ref{eq:lambdap}) back into (\ref{eq:tpharm})
gives $a_{mp} + p^{1+\ell} a_{m/p} = a_p a_m$.
The information in this last equation can be usefully split up into two Hecke relations
\begin{align}
a_{mn} & = a_m a_n \qquad \qquad \text{for $m$ and $n$ coprime} \,, \label{eq:h1} \\
a_{p^{k+1}} & = a_p a_{p^k} - p^{1+ \ell} a_{p^{k-1}} \,. \label{eq:h2}
\end{align}
Using these formulae, all of the Fourier coefficients can be reconstructed from the $a_p$. For example, $a_2 a_3 = (-8)\times 12 = - 96 = a_6$ in (\ref{eq:theta6}).

The expression (\ref{eq:h2}) is for odd $p$. The simpler form of the `Hecke' operator for the ramified $p=2$ prime, discussed at the end of \S\ref{sec:modularA}, implies that in this case
\be\label{eq:Hecke-at-2}
a_{2^k} = a_2^k \,.
\ee
For example, $a_2^2 = (-8)^2= 64 = a_4$ in (\ref{eq:theta6}).
This last example also illustrates the general fact that $a_2 = \pm 2^{\ell/2}$, with $\ell/2 = 3$ here.

Taking the Mellin transform of the Fourier expansion (\ref{eq:fourier}) implies that the $L$-function corresponding to $\Theta_{\ell i}(z)$ can be written as
\be\label{eq:euler}
L_{\ell i}(s) = \sum_{m=1}^\infty \frac{a_m}{m^s} =  \prod_{p \in \P} \left( \sum_{k=0}^\infty \frac{a_{p^k}}{p^{ks}}\right) =  \frac{1}{1-a_2 2^{-s}} \prod_{p >2} \frac{1}{1 - a_p p^{-s} + p^{1+\ell}p^{-2s}} \,.
\ee
Here $\P$ is the set of rational primes. The first step follows from prime factorising $m$ and using (\ref{eq:h1}), and the second from summing the series using the recursion relation (\ref{eq:h2}).
The Euler product formula (\ref{eq:euler}) will be the basic object of interest in the following \S\ref{bethe primon}.

For the weight-two theta function $\Theta(z)$ we have seen in \S\ref{sec:modularA} that $a_p = p+1$ for odd primes, and $a_2=1$. Therefore, from (\ref{eq:euler}), the quaternionic zeta function
\be\label{eq:zetaH-euler}
\zeta_\ocal(s) = \frac{1}{1- 2^{-s}} \prod_{p > 2} \frac{1}{1 - p^{-s}} \frac{1}{1- p^{1-s}} = \zeta(s) \zeta(s-1) (1-2^{1-s}) \,.
\ee
Here we used the standard Euler product for the Riemann zeta function $\zeta(s)$. It should be emphasised that (\ref{eq:zetaH-euler}) has been obtained purely from the fact that $\Theta(z)$ is a Hecke eigenform. That fact in turn depended only on basic properties of Hurwitz primes. The quaternionic zeta function in (\ref{eq:zetaH-euler}) is composite --- reducible to simpler zeta functions. This is not the case for the more general $L$-functions in (\ref{eq:euler}). As we noted in the discussion around (\ref{eq:raman}), the Hecke eigenvalues $\lambda_{p\, \ell i}$, and hence the $a_p$, are very rich in that general case. 

\section{Hopping dynamics on the Bruhat-Tits tree}\label{bethe primon}

\subsection{Hecke hopping operators and Green's function}
\label{sec:hopping}

Over the following few sections we will obtain the individual Euler product factors in (\ref{eq:euler}) as the Green's function of a particle on a Bruhat-Tits tree (or, Bethe lattice). To that end, consider a fixed odd rational prime $p$. The case $p=2$ is treated in \S\ref{sec:ramified} below, while a global discussion will come in \S\ref{sec:global}.

The Bethe lattice is an infinite tree with $p+1$ links connecting at every vertex, see Fig.~\ref{fig:blue}. The tree structure is relevant to the Euler factors because of the Hurwitz prime decomposition (\ref{eq:primepower-grouping}), as we briefly describe \cite{davidoff1945elementary}. From Theorem \ref{th:count}, there are $p+1$ Hurwitz primes for a given rational prime (up to multiplication by units). These $p+1$ quaternion primes do not commute. The possible contributions with $N(q) = p^r$ in the factorisation (\ref{eq:primepower-grouping}) might therefore seem to be given by the $(p+1)^r$ possible words of length $r$ written with an alphabet of $p+1$ distinct letters. However, there is a constraint in this alphabet. If a Hurwitz prime is followed by its conjugate, they combine to give the rational prime $p$ (up to a migrating unit). The rational primes commute and can be factored out as in (\ref{eq:rat+prim}). There are thus only $(p+1)p^{r-1}$ possible words for the primitive factor in (\ref{eq:rat+prim}): the first Hurwitz prime is chosen freely from the $p+1$ possibilities, but the remaining letters can only be chosen from the $p$ primes that are not the conjugate of the preceding letter. The  $(p+1)p^{r-1}$ allowed primitive words of length $r>0$ can be identified with the number of nodes at distance $r$ from some origin in a $(p+1)$-regular tree. Adding an allowed letter moves us away from the origin. We will formulate a precise connection between Hurwitz primes and tree hopping in \S\ref{sec:forest}, see especially Fig.~\ref{fig:treehops}, but we need to introduce some technology first.

Let $|\a\rangle$ be the normalised state when the particle is on site $\a$ of the Bethe lattice. We define the Hecke operator
\be\label{eq:tp}
T_p \equiv \sum_{\langle\a,\b\rangle} |\a\rangle\langle \b| \,.
\ee
The sum is over all ordered pairs of neighbouring sites, so that $T_p$ is just a conventional lattice hopping operator or, equivalently, the adjacency matrix of the graph. We will see shortly that these are intimately connected to the number-theoretic Hecke operators we encountered in \S\ref{sec:Dedekind}.

The Green's function --- or resolvent --- $G_p(s)$ for the Hecke operator (\ref{eq:tp}) is defined to obey 
\be\label{eq:Gdef}
[E_p(s) - T_p] G_p(s) = p^s \mathbb{1} \,.
\ee
The factor of $p^s$ here is for convenience and we will parametrise the energy as
\be\label{eq:Eps}
E_p(s) \equiv p^s + p^{1-s} \,.
\ee
We will see below that the parameter 
$s$ defines a spectral unfolding, as it labels representations of the $PGL(2,{\mathbb Q}_p)$ symmetry group of the tree. From (\ref{eq:Gdef}) we may write
\be\label{eq:gs2}
G_p(s) = \frac{p^s}{E_p(s) - T_p} \,. 
\ee

To connect back to the $L$-function Euler products of \S\ref{sec:zeta} we will consider the Green's function in certain plane wave states. To be able to define these states precisely, we will first need to review some representation theory of $PGL(2,{\mathbb Q}_p)$. This will be done starting with \S\ref{sec:BT} below. However, the zeta function (\ref{eq:zetaH-euler}) for the weight-two modular form (\ref{eq:theta_zeta}) is especially simple and we can discuss that case now. Consider the (non-normalisable) uniform state on the tree
\be\label{eq:uni}
|\Omega\rangle \equiv \sum_\a |\a\rangle \,.
\ee
This state defines a trivial representation of $PGL(2,{\mathbb Q}_p)$, as it is invariant under the generators of this group (defined in \S\ref{sec:pgl}). Each site has $p+1$ neighbours and hence $|\Omega\rangle$ is an eigenstate,
\be\label{eq:uni1}
T_p |\Omega\rangle = (p+1)|\Omega\rangle \,.
\ee
The Green's function (\ref{eq:gs2}) acting on this state therefore gives
\be\label{eq:Gvev}
G_p(s) | \Omega \rangle = \frac{1}{1 - p^{-s}} \frac{1}{1 - p^{1-s}} \Big| \Omega \Big\rangle \equiv G_p^\Omega(s) | \Omega \rangle  \,. 
\ee

In (\ref{eq:Gvev}) the Euler product factor (\ref{eq:zetaH-euler}) of the classical zeta function has been obtained as a resolvent for hopping operators on the Bethe lattice, acting on a uniform state of the lattice. That is, if we write the zeta function as $\zeta_\ocal(s) \equiv \prod_p \zeta^{(p)}_\ocal(s)$ then we have shown that
\be
\zeta^{(p)}_\ocal(s) = G_p^\Omega(s) \,,
\ee
where for the moment we are focusing on $p > 2$.

\subsection{Relation to $p$-adic AdS/CFT}

The Green's function (\ref{eq:gs2}) can be written in a position basis as
\be\label{eq:Gd}
\langle \a | G_p(s) | \beta \rangle = \frac{p^{-s \, d(\a,\b)}}{1 - p^{-2 s}} \,.
\ee
Here $d(\a,\b)$ is the tree distance between the nodes $\a$ and $\beta$. A short derivation of this formula is given in Appendix \ref{app:BT}, following \cite{Yves}. The Green's function (\ref{eq:Gd}) is the bulk Green's function appearing in the `$p$-adic AdS/CFT' correspondence \cite{Gubser:2016guj, Gubser:2017pyx}, up to the normalisation factor of $p^s$.

Two comments allow us to connect fully to the discussion in the $p$-adic AdS/CFT papers: (i) we will relate $s$ to a $p$-adic scaling dimension in later sections and (ii) the Hecke operator is closely related to the discrete Laplacian on the tree:
\be
\Delta_p \equiv \sum_{\langle\a,\b\rangle} \left(|\a\rangle\langle \a| - |\a\rangle\langle \b|\right) = (p+1) {\mathbb{1}} - T_p \,.
\ee
Here we used the fact that each site has $p+1$ neighbours.
The exponential decay with distance in (\ref{eq:Gd}) is therefore analogous to the usual Archimedean Green's function for a massive particle. Written in terms of the Laplacian, and explicitly introducing continuous evolution under the `diffusion time' $\tau$, the Green's function is
\be
G_p(s) = p^s \int_0^\infty d\t\, e^{-m^2_p(s) \t} e^{-\Delta_p \t} \,.
\ee
Here we set $m^2_p(s) \equiv E(s) - E(0)$ to match with \cite{Gubser:2016guj, Gubser:2017pyx}.
The integral is defined for real $s>\frac{1}{2}$ and then extended analytically.

\subsection{The nodes of the tree are $p$-adic balls}
\label{sec:BT}

In this section and the next we explain how the $(p+1)$-regular Bethe lattice arises as the quotient space $PGL(2,{\mathbb Q}_p)/PGL(2,\Z_p)$, where ${\mathbb Q}_p$ are the $p$-adic numbers and $\Z_p$ are the $p$-adic integers. This description will allow us to understand the symmetries of the Bethe lattice, which in this context is known as the Bruhat-Tits tree \cite{Brekke:1993gf}. Recall that a nonzero $x \in {\mathbb Q}_p$ is represented as
\be\label{eq:padic}
x = a_k p^k + a_{k+1} p^{k+1} + a_{k+2} p^{k+2} + \cdots \,,
\ee
for some integer $k$, that can be negative, such that $a_k \neq 0$ and where $a_j \in \{0, \cdots,p-1 \}$. The $p$-adic norm of (\ref{eq:padic}) is
\be\label{eq:pnorm}
|x|_p \equiv \frac{1}{p^k} \,.
\ee
Thus one thinks of $p$ as small under this norm, allowing the series (\ref{eq:padic}) to converge. Any rational number can be written as (\ref{eq:padic}) and ${\mathbb Q}_p$ is the completion of the rationals under the norm (\ref{eq:pnorm}). For example, with $p=3$,
\be\label{eq:half}
2 + 3 + 3^2 + 3^3 + \cdots = 2 + \frac{3}{1-3} = \frac{1}{2} \,.
\ee

The $p$-adic numbers arise as the boundary of the Bruhat-Tits tree. We are going to give a description of this tree that is analogous to the upper-half plane model of the Archimedean hyperbolic space $\mathbb{H}_2$, which has boundary $\R$. In this description we will build the space itself using
only the Borel subgroup of upper triangular matrices $B(\mathbb{Q}_p) \subset PGL(2,\mathbb{Q}_p)$. The element $\left(
\begin{smallmatrix}
a & b \\
c & d
\end{smallmatrix}
\right) \in PGL(2,\mathbb{Q}_p)$ can be realised as the M\"obius transformation $x \mapsto \frac{a x + b}{c x + d}$, and hence the Borel subgroup excludes the inversions $x \mapsto -1/x$. Using only $B(\mathbb{Q}_p)$ transformations will allow each node of the tree to be associated to a $p$-adic ball which, we will see, makes the $\mathbb{Q}_p$ boundary of the tree very transparent. This construction was employed in \cite{Gubser:2016guj}. See also \cite{parker2008hyperbolic}.
The disadvantage is that we will need to work slightly harder in the following \S\ref{sec:pgl} to demonstrate the full $PGL(2,\mathbb{Q}_p)$ symmetry of the tree.

\begin{figure}[h]
    \centering
    \includegraphics[width=0.6\linewidth]{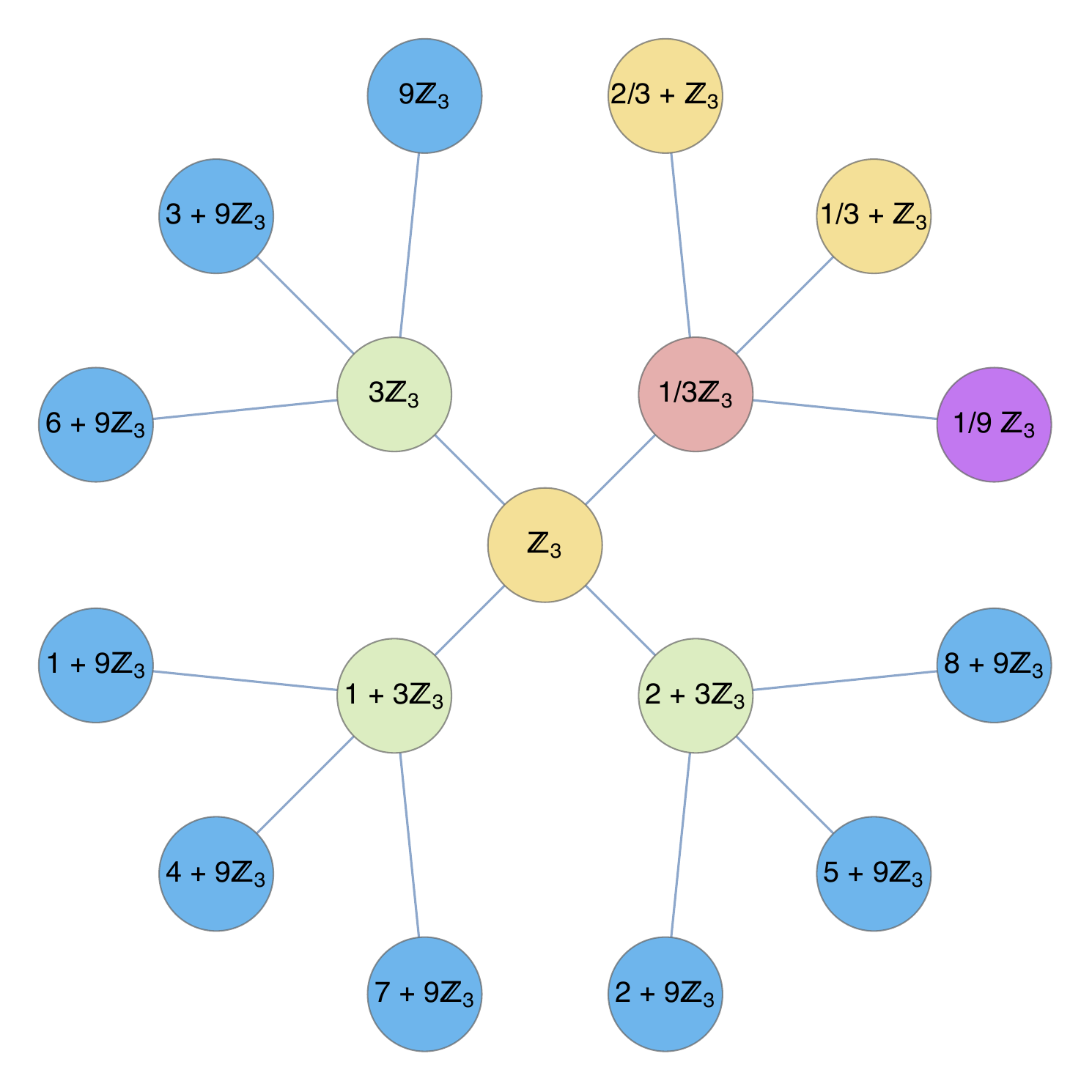}
    \caption{The first three layers of the $p=3$ Bruhat-Tits tree constructed by acting on $3$-adic balls with $B({\mathbb Q}_3)$ transformations. The nodes are shaded according to their $3$-adic resolution.}
    \label{fig:BT}
\end{figure}

We may first note that $B(\mathbb{Q}_p)$ maps $p$-adic balls to balls. The simplest ball is given by the $p$-adic integers $\Z_p$. These are numbers of the form (\ref{eq:padic}) with $k \geq 0$. They form a ball because
\be
x \in \Z_p \;\; \Leftrightarrow \;\; |x|_p \leq 1 \,.
\ee
We place this ball at the, arbitrarily chosen, centre of the tree. We now connect the ball to $p+1$ further balls via:
\be\label{eq:map}
\Z_p \mapsto
\left\{
\begin{array}{cl}
m + p \Z_p & \text{where} \;\; m \in \{0, 1, \cdots , p-1\} \\
\frac{1}{p} \Z_p
\end{array} \,. \right.
\ee
These steps correspond to the $B({\mathbb Q}_p)$ transformations $x \mapsto m + px$ and $x \mapsto x/p$. The multiplicative part of the transformation changes the radius of the ball while the offset shifts its centre. We may then build up the tree layer by layer by iterating the map (\ref{eq:map}). For all steps beyond the first, one of the transformations in (\ref{eq:map}) moves us back inwards towards a previously existing ball. For example, for the second iteration one of the maps takes the form: $m + p \Z_p \mapsto m + p (\frac{1}{p} \Z_p) = m + \Z_p = \Z_p$. Note that in the composition, the new group element is added on the right (analogously to the Cayley graph of a group, although the tree is a homogeneous space not a group). Fig.~\ref{fig:BT} illustrates this construction for $p=3$.
In \S\ref{sec:forest} below we will see that there is a one-to-one correspondence between the $p+1$ nearest neighbour hops (\ref{eq:map}) and the $p+1$ Hurwitz primes of norm $p$. See Fig.~\ref{fig:treehops} below.

\begin{figure}[h]
    \centering
    \includegraphics[width=\linewidth]{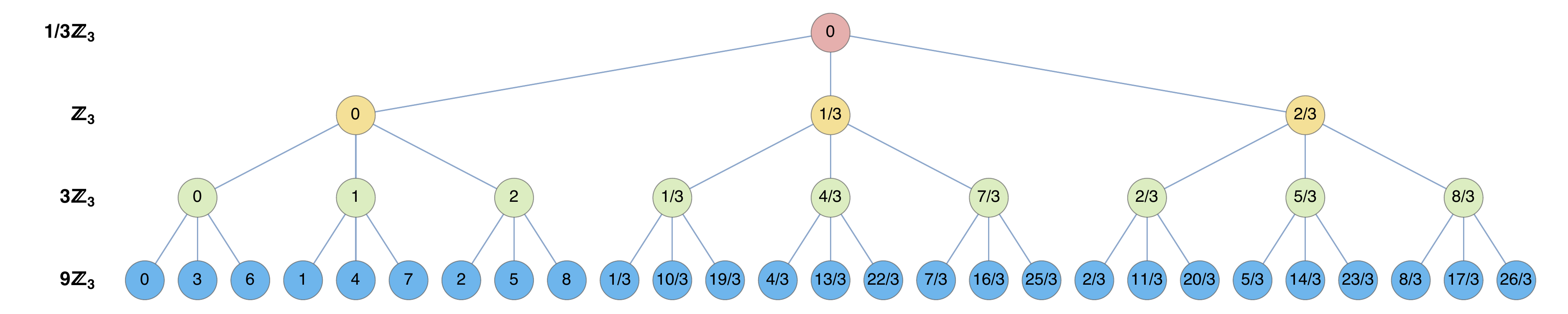}
    \caption{The $p=3$ Bruhat-Tits tree built from $3$-adic balls $z + 3^k \Z_3$. The balls are now labelled by their offset $z$ and grouped in layers of a fixed resolution $k$. Shading is as in Fig.~\ref{fig:BT}. As $k \to \infty$ the lower boundary becomes ${\mathbb Q}_3$ while the point at infinity is at the top where $k \to -\infty$.}
    \label{fig:BT2}
\end{figure}

Every vertex in the tree is labelled by a ball of the form
\be\label{eq:balls}
z + p^k \Z_p \qquad \text{with} \qquad z \in {\mathbb Q}_p/(p^k \Z_p) \,.
\ee
This ball has radius $p^{-k}$. We may think of the ball as corresponding to the $p$-adic number $z$ up to a resolution of $p^k$. The larger $k$, the smaller the ball and the better the resolution. All but one of the transformations in (\ref{eq:map}) increase the resolution. The increase in resolution with increasing layers is `lopsided' in Fig.~\ref{fig:BT}, due to the presence of the $x \mapsto x/p$ transformations. We have redrawn the tree in a more suggestive way in Fig.~\ref{fig:BT2}, that brings out the analogy to the upper-half plane model of $\mathbb{H}_2$.
Fig.~\ref{fig:BT2} shows clearly that in the limit of infinite layers one obtains every $z \in {\mathbb Q}_p$ uniquely at the boundary, to infinite resolution, together with the point at infinity corresponding to an infinite sequence of the $x \mapsto x/p$ transformations. Including this point at infinity, the boundary of the tree can therefore be identified with the projective space ${\mathbb P}({\mathbb Q_p})$.

The stabiliser of the ball at the origin is $B(\Z_p) \subset B(\mathbb{Q}_p)$. These are transformations of the form $x \mapsto m + u x$ with $m \in \Z_p$ and $|u|_p = 1$, so that both $u$ and $1/u$ are in $\Z_p$. The 
Bruhat-Tits tree is therefore the homogeneous space
$B(\mathbb{Q}_p)/B(\mathbb{\Z}_p)$, with vertices uniquely reached from the origin by a non-backtracking sequence of transformations of the form (\ref{eq:map}). Building on this construction, we now proceed to understand the larger $PGL(2,{\mathbb Q}_p)$ symmetry group of the tree.

\subsection{Principal series representations of $PGL(2,{\mathbb Q}_p)$}\label{sec:pgl}

The objective of this section is to characterise the symmetries of hopping dynamics on the Bethe lattice. As usual, a suitable representation of this symmetry gives a family of scattering states that is closed under the action of the symmetry.

The following three $p$-adic M\"obius transformations generate $PGL(2,{\mathbb Q}_p)$:
\be\label{eq:three}
T_y: x \mapsto x + y \,, \qquad D_\a: x \mapsto \a x \,, \qquad S: x \mapsto - \frac{1}{x} \,.
\ee
Here $y$ and $\a \neq 0$ are $p$-adic numbers.
Indeed, a general $g: x \mapsto \frac{ax+b}{cx+d}$ can be decomposed as $g=T_{a/c}\,D_{(ad-bc)/c^2}\,S\,T_{d/c}$, in the nontrivial case where $c \neq 0$. We now describe how these generators act on the tree states.

Following (\ref{eq:balls}), the tree states can be labelled as $|z + p^k \Z_p \rangle$, where the label indicates the node of the tree. A small amount of additional work is required to understand how the action (\ref{eq:three}), especially the $S$ generator, is induced on these states. We have relegated these steps to Appendix \ref{app:BT}. The upshot is the actions
\be
\begin{aligned}
T_y |z + p^k \Z_p \rangle & = |z + y + p^k \Z_p \rangle \,, \\
D_\a |z + p^k \Z_p \rangle & = |\a z + p^{k+n} \Z_p \rangle \,, \qquad\qquad\, (\text{where $|\a|_p=p^{-n}$}) \\
S |z + p^k \Z_p \rangle & = |-1/z + p^{k-2m} \Z_p \rangle \,, \qquad (\text{where $|z|_p=p^{-m}$}) \\
S |p^k \Z_p \rangle  & = |p^{-k} \Z_p \rangle \,. 
\end{aligned}\label{eq:actions}
\ee
In the third line $z \neq 0$, with the action at vanishing $z$ given by the fourth line.

The transformations (\ref{eq:actions}) preserve adjacency in the Bruhat-Tits tree: any two nodes connected by an edge are mapped onto nodes that are again connected. We show this in Appendix \ref{app:BT}. It follows that these transformations commute with the Hecke operator, which hops a state to all adjacent sites. The Hecke operator (\ref{eq:tp}) is now written as
\be\label{eq:tp2}
T_p |z + p^k \Z_p \rangle = |z + p^{k-1} \Z_p \rangle + \sum_{m=0}^{p-1} |z + m p^k + p^{k+1} \Z_p \rangle \,,
\ee
from which it can be explicitly verified that
\be
g T_p = T_p g \,, \quad \text{for} \quad g \in \{T_y,D_\a,S\} \,.
\ee
This establishes that $PGL(2,{\mathbb Q}_p)$ is a symmetry of the Hecke dynamics on the Bethe lattice. In Appendix \ref{app:BT} we explain why the full tree is then $PGL(2,{\mathbb Q}_p)/PGL(2,{\mathbb Z}_p)$.

Because $T_p$ commutes with the generators of $PGL(2,{\mathbb Q}_p)$ it must be constant on an irreducible representation. Consider the plane wave (or `generalised scattering') state
\be\label{eq:plane}
|\psi(\s)\rangle \equiv \sum_k \sum_{z \in {\mathbb Q}_p/(p^k \Z_p)} p^{- k \s} |z + p^k \Z_p\rangle \,.
\ee
With the Hecke operator defined as in (\ref{eq:tp2}), it is straightforward to see that
\be\label{eq:tpval}
T_p |\psi(\s)\rangle = \left(p^{\s} + p^{1-\s}\right) |\psi(\s)\rangle \equiv \lambda_p(\s) |\psi(\s)\rangle \,.
\ee
The first term comes from the $p$ transformations contained in the sum in (\ref{eq:tp2}) while the second term comes from the $1/p$ rescaling transformation. In (\ref{eq:tpval}) we have obtained the Hecke eigenvalue $\lambda_p(\s)$ in the form of $E_p(\s)$ in (\ref{eq:Eps}).
The eigenstate (\ref{eq:plane}) belongs to an (unramified) principal series representation \cite{lubotzky1994discrete} if
\be\label{eq:nicef}
\s = \half + i t \,, \qquad t \in \R \,.
\ee
It is clear from (\ref{eq:tpval}) that $t$ is defined modulo $\frac{2 \pi}{\log p}$ and that $\pm t$ give equivalent representations.
In Appendix \ref{app:BT} we explain that (\ref{eq:nicef}) is the condition for the plane wave state to be `delta function normalisable' and we also describe the representation containing (\ref{eq:plane}) in a bit more detail.

Using the allowed values (\ref{eq:nicef}) of $\s$ in the eigenvalue (\ref{eq:tpval}) leads to the well-known bound on the `energy' of tree scattering states \cite{davidoff1945elementary}
\be\label{eq:tpbound}
|\lambda_p| \leq 2 \sqrt{p} \,.
\ee
The reader will have noticed that (\ref{eq:tpbound}) is the same as the Ramanujan-Petersson-Deligne bound (\ref{eq:raman}). In the following \S\ref{sec:autoZ} we will recall how modular forms explicitly define associated principal series representations of $PGL(2,{\mathbb Q}_p)$.

\subsection{The Euler factors are Bethe lattice Green's functions}
\label{sec:autoZ}

Write the harmonically weighted $L$-function in (\ref{eq:euler}) as $L_{\ell i}(s) = \prod_p L_{\ell i}^{(p)}(s)$.
The individual Euler product factors can be written as
\be
L_{\ell i}^{(p)}(s) = \frac{1}{1 - 2 \, p^{1/2-(s-\ell/2)} \cos \theta_{p\, \ell i}   + p^{1-2(s-\ell/2)}} \,,\label{eq:AA}
\ee
where we used (\ref{eq:lambdap}) and (\ref{eq:phase}) to express the factor in terms of the phases $\theta_{p\, \ell i}$.
Now consider the Bethe lattice Green's function (\ref{eq:gs2}) acting on the principal series representation with $\s = \frac{1}{2} + i t$:
\be
G_p(s) |\psi(\half + i t)\rangle = \frac{1}{1 - 2 \, p^{1/2-s} \cos (t \log p)  + p^{1-2s}}
|\psi(\half + i t)\rangle  \equiv G^{t}_p(s) |\psi(\half + i t)\rangle\,.\label{eq:BB}
\ee
Here we used the expression for the Hecke eigenvalue in (\ref{eq:tpval}). Comparing (\ref{eq:AA}) and (\ref{eq:BB})
we see that the Euler factor is just the Green's function in a particular representation
\be\label{eq:match}
L_{\ell i}^{(p)}(s) = G^{t_{p\, \ell i}}_p\big(s - \tfrac{\ell}{2}\big) \,, \qquad t_{p\, \ell i} \equiv  \frac{\theta_{p\, \ell i}}{\log p} \,.
\ee

We learn from (\ref{eq:match}) that the quaternionic theta function, or $\Gamma_0(2)$ newform, $\Theta_{\ell i}(z)$ is closely tied to a representation of $PGL(2,{\mathbb Q}_p)$, for every odd $p$. In fact, we can directly construct tree states transforming in this representation from the modular form. Pick a point $z_o$ in the upper half plane and write down the Bruhat-Tits tree state
\be\label{eq:psitheta}
|\psi^{\ell}_{iz_o}\rangle \equiv \sum_k \sum_{z \in {\mathbb Q}_p/(p^k \Z_p)} p^{-k (\ell/2+1)} \Theta_{\ell i}\left(\frac{z_o+\hat z_k}{p^k} \right) |z + p^k \Z_p\rangle \,.
\ee
A fiddly point here is that $z$ is a $p$-adic number and so can't be used directly in the argument of $\Theta_{\ell i}$, which requires a complex number. 
Recall from (\ref{eq:padic}) that $z = \sum_{j=j_o}^\infty a_j p^j$. In ${\mathbb Q}_p/(p^k \Z_p)$ we can take the representative $\hat z_k \equiv \sum_{j=j_o}^{k-1} a_j p^j \in \mathbb{Q}$, which can then be used in the argument of $\Theta_{\ell i}$. We show in Appendix \ref{app:BT} that
\be
T_p |\psi^{\ell}_{iz_o}\rangle = \lambda_{p\, \ell i} |\psi^{\ell}_{iz_o}\rangle \,. \label{eq:estate}
\ee
Eq.~(\ref{eq:estate}) shows that $|\psi^{\ell}_{iz_o}\rangle$ is a scattering state in the same principal series representation whose Green's function matches the Euler product factor of the newform, via (\ref{eq:match}). Different choices of $z_o$ give different states in the same representation.

To reconstruct the full modular form from the Bethe lattice Green's functions it is necessary to stitch together the representations at different $p$. This requires a global, adelic, perspective to which we turn in \S\ref{sec:global}. Before doing this let us briefly remark on the $p=2$ Euler factor.

\subsection{The ramified prime}
\label{sec:ramified}

The ramified prime $1+i$ squares to the rational prime 2 times a unit, $(1+i)^2 = 2 i$. This fact means that
the primitive part of the prime decomposition (\ref{eq:rat+prim}) contains, up to units, only the two words $(1+i)^0$ and $(1+i)^1$. There is no tree in this case, only a graph with two nodes, $|0\rangle$ and $|1\rangle$. The hopping operator,
\be
U_2 \equiv |0\rangle\langle 1| + |1\rangle\langle 0| \,,
\ee
obeys $U_2^2 = 1$ and therefore has eigenvalues $\lambda_{2 \, \ell i} = \pm 1$. This matches the $p=2$ Hecke eigenvalues of the harmonically weighted forms, noted in \S\ref{sec:twisted}. The Green's function analogous to (\ref{eq:Gd}) gives $G_2^\pm(s)=\frac{1\pm2^{-s}}{1-2^{-2s}}=(1\mp2^{-s})^{-1}$, so that $L_{\ell i}^{(2)}(s) = G_2^{\lambda_{2\,\ell i}}(s-\ell/2)$ as in \eqref{eq:match}.

\section{Gauged dynamics on the adelic forest}
\label{sec:global}

In this section we will construct a physical `primon' system that reproduces the global $L$-function, dynamically selecting the representations of $PGL(2,\mathbb{Q}_p)$ that ensure the reflection formula (\ref{eq:ref2}). An interesting precedent for our construction are the works \cite{bost1995hecke, Connes:2004es}, which also relate primon gases to the action of an adelic group on a restricted product of Bruhat–Tits trees.

\subsection{Arithmetic gauge invariance in the forest}
\label{sec:forest}

We want to treat all $p$ at once and therefore we consider a direct product of all Bruhat-Tits trees. We call this a forest. We further append to the forest a single copy of $S^2$. That is, there will be a rotor shared by the particles hopping on each tree. The configuration space is
\be\label{eq:forest}
X \equiv S^2 \times \frac{\Z}{2\Z} \times \prod_{p > 2} \frac{PGL(2,\mathbb Q_p)}{PGL(2,\Z_p)} \,.
\ee
Here $\Z/(2\Z)$ is the two-site graph for the ramified prime, described in \S\ref{sec:ramified}. This is distinct from the 2-adic ball $\Z_2$. Wavefunctions on the space $X$ have the form
\begin{equation}\label{eq:states}
    |\Psi\rangle
    =  \sum_{\{B_p\}} \sum_{m=-\ell/2}^{\ell/2}
      \psi_{\ell m}(\{B_p\}) \big|\{B_p\}, \tfrac{\ell}{2},m\big\rangle.
\end{equation}
Here $\{B_p\} = \{B_2,B_3, B_5, \cdots\}$ label vertices of the corresponding graphs. For $p>2$ these are the $p$-adic balls $z + p^k \Z_p$ in (\ref{eq:balls}). For $p=2$ we have $B_2 \in \{0,1\}$. In (\ref{eq:states}) we are restricting to states with angular momentum $\ell/2$. We can think of this as a fixed angular momentum sector of the full Hilbert space on $S^2$, under dynamics that preserves angular momentum.

We will tie the different primes together by imposing a gauge constraint on the states (\ref{eq:states}). This will be equation (\ref{eq:inv}) below. The gauging uses the fact that the Hurwitz integers, qua quaternions, act on both the tree and the rotor degree of freedom, as we now review \cite{LPS1986,LPS1987}.  The rotor action is straightforward. Any quaternion $q$ induces an action on the rotor via
\be\label{eq:a1}
\big|\tfrac{\ell}{2},m\big\rangle \mapsto D^{\ell/2}(\hat q) \big|\tfrac{\ell}{2},m\big\rangle \,.
\ee
The Wigner $D$-function here is as in (\ref{eq:flm}), giving the $(\ell+1)$-dimensional representation of $SU(2)$.

The action of a Hurwitz integer on the trees requires a little more work. Consider first $p>2$. This amounts to formalising the correspondence between Hurwitz primes and hopping, outlined in \S\ref{sec:hopping} above. Namely, that the $p+1$ possible hops away from a vertex on the $p$-adic Bethe lattice are in correspondence with the $p+1$ Hurwitz primes of norm $p$. The action of a Hurwitz integer on the forest is then a sequence of hops on each tree determined (as we describe below) by the Hurwitz prime decomposition of the integer. The key step is to map the Hurwitz integers to $PGL(2,\mathbb{Q}_p)$ transformations that, we have seen in \S\ref{sec:pgl}, act on the Bethe lattice. Given $q= a + b i + c j + d k \in \ocal$, let
\be\label{eq:qmap}
\iota_p(q) \equiv a \begin{pmatrix}1&0\\0&1\end{pmatrix} + b 
\begin{pmatrix}0&1\\-1&0\end{pmatrix}
+ c
\begin{pmatrix}r_p&t_p\\t_p&-r_p\end{pmatrix}
+ d
\begin{pmatrix}t_p&-r_p\\-r_p&-t_p\end{pmatrix} \,,
\ee
where $r_p, t_p \in {\mathbb{Z}}_p$ are any solution to
\be\label{eq:wild}
r_p^2 + t_p^2 = - 1 \,.
\ee
The map (\ref{eq:qmap}) is closely related to a map discussed in Appendix \ref{app:proofs}, but here we are mapping directly to $PGL(2,\mathbb{Q}_p)$. The following remarks are important. Firstly, that $\{a,b,c,d\}$ are integers or half-integers and can therefore directly be considered elements of $\Z_p$. Crucially for this fact, $\frac{1}{2} \in \Z_p$ for $p\neq2$. Secondly, a solution to (\ref{eq:wild}) always exists in $\Z_p$. We will not prove this here. An explicit worked example of (\ref{eq:qmap}) is given in Appendix \ref{app:gauged}. Thirdly, $\iota_p(q_1 q_2) = \iota_p(q_1) \iota_p(q_2)$ so that the quaternion algebra is preserved. Finally, $\det \iota_p(q) = N(q)$.

Below (\ref{eq:three}) we decomposed a general $PGL(2,\mathbb{Q}_p)$ transformation in terms of the generators $T_y, D_\alpha$ and $S$. We then gave the action of these generators on the vertices of the tree in (\ref{eq:actions}). It follows that (\ref{eq:qmap}) gives an action on every Bruhat-Tits tree for every Hurwitz integer:
\be\label{eq:a2}
\iota(q) : \; \; \big|\{B_p\}\big\rangle \mapsto \big|\{\iota_p(q) B_p\}\big\rangle \,.
\ee

\begin{figure}[h]
    \centering
    \includegraphics[width=0.6\linewidth]{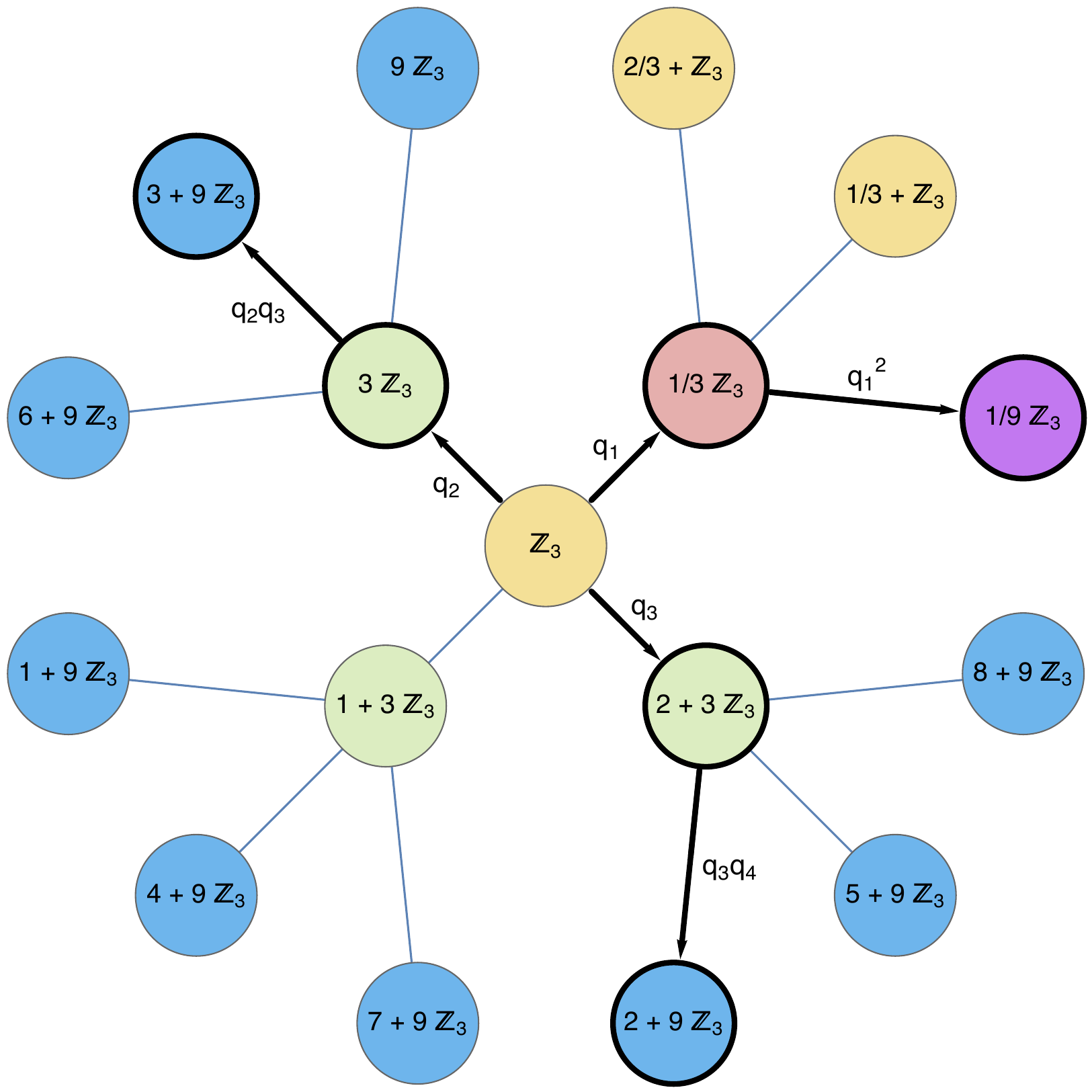}
    \caption{Three illustrative two-hop trajectories on the $p=3$ Bruhat-Tits tree of Fig.~\ref{fig:BT}. The trajectories are as in (\ref{eq:path}). The norm-3 primes are taken to be $q_1 = 1 + i + j, q_2 = 1+i-j, q_3 = 1+i+k, q_4 = i+j+k$. See Appendix \ref{app:gauged} for the working that leads to these hops.}
    \label{fig:treehops}
\end{figure}

In Appendix \ref{app:gauged} we verify that, as promised, under the map (\ref{eq:a2}) the Hurwitz primes with norm $p$ describe nearest-neighbour hopping from the $\Z_p$ vertex, an arbitrarily chosen origin of the $p$-adic tree. This amounts to showing that
for $q$ a Hurwitz prime of norm $p$,
\be\label{eq:matrices}
\iota_p(q) = \begin{pmatrix}1&0\\0& p\end{pmatrix} K \qquad \text{or} \qquad \iota_p(q) =  \begin{pmatrix}p&m\\0& 1\end{pmatrix} K \,,
\ee
where $K \in PGL(2,\Z_p)$ leaves the origin $|\Z_p\rangle$ fixed and the first matrices in (\ref{eq:matrices}) are precisely the hopping actions in (\ref{eq:map}). Furthermore, in Appendix \ref{app:gauged} we also show that for $p' \neq p$ the matrix $\iota_{p'}(q) \in PGL(2,\Z_{p'})$. Thus, the prime $q$ (of norm $p$) leaves fixed the origins $|\Z_{p'}\rangle$ of all the other Bruhat-Tits trees. A general Hurwitz integer $q$ therefore acts on a particular $p$-adic tree as follows. From \S\ref{sec:order} there is a unique factorisation of $q$ for any ordering of the prime norms (up to unit migration). Choose the factorisation with the norm $p$ primes all at the front: $q = q_p q_\text{other}$, with $N(q_p) = p^r$. Then $q_\text{other}$ leaves $|\Z_p\rangle$ invariant and the path from the origin $|\Z_p\rangle$ in that tree is given by $q_p$. Write $q_p = q_1 q_2 \cdots q_r$, where $N(q_i)=p$. This decomposition gives a series of hops exactly as we described below (\ref{eq:map}). Namely, the path is
\be\label{eq:path}
|\Z_p\rangle\;\to\; \iota_p(q_1) |\Z_p\rangle \;\to\; \iota_p(q_1) \iota_p(q_2) |\Z_p\rangle \;\to\; \cdots \;\to\; \iota_p(q_p) |\Z_p\rangle \,.
\ee
As we also discussed below (\ref{eq:map}), at each step a new prime is multiplied in on the right. To understand this, note that $\iota_p(q_2) |\Z_p\rangle$ is adjacent to $|\Z_p\rangle$. Because $\iota_p(q_1)$ is a tree automorphism, we also have that $\iota_p(q_1) \iota_p(q_2) |\Z_p\rangle$ is adjacent to $\iota_p(q_1) |\Z_p\rangle$. This process is illustrated in Fig.~\ref{fig:treehops}.

To incorporate the ramified prime into the quaternion action (\ref{eq:a2}) we can define
\be\label{eq:map2}
\iota_2(q) \equiv 
\begin{cases}
\left(\begin{smallmatrix} 1&0\\0&1\end{smallmatrix} \right),&v_2(N(q))\text{ even},\\
\left(\begin{smallmatrix} 0&1\\1&0\end{smallmatrix}\right),&v_2(N(q))\text{ odd}.
\end{cases}
\ee
Here the matrices act on the basis $\{|0\rangle,|1\rangle\}$. The valuation $v_2$ counts the powers of $2$. Thus if $q$ has an odd number of $1+i$ factors the basis elements are swapped, i.e.~there is a hop, and otherwise nothing happens. In Appendix \ref{app:gauged} we also note that factors of $1+i$ do not induce hops away from the $\Z_p$ origins of the $p>2$ trees.

We now impose a gauge constraint on the forest states (\ref{eq:states}). We require physical states to be invariant under the diagonal action of (\ref{eq:a1}) and (\ref{eq:a2}), considered in \cite{LPS1987}. Thus for every Hurwitz integer $q$ we impose
\be\label{eq:inv}
\iota (q) \otimes D^{\ell/2}(\hat q) |\Psi\rangle = |\Psi\rangle \,.
\ee
That is, the state must be left invariant by an action of $q$ on all the $p$-adic trees accompanied by a corresponding rotation of the angular degrees of freedom.
The action generated by the conjugate $\bar q$ is the inverse of (\ref{eq:inv}). This is because only the primitive part of $q$ in (\ref{eq:rat+prim}) acts on the tree, once $\iota_p(q)$ is understood as an element of the projective group $PGL(2,{\mathbb Q}_p)$. Thus, for example, $\iota(q \bar q) = \iota(N(q)) = \iota(1)$. To capture the fact that the action (\ref{eq:inv}) does not care about this factor of $N(q)$, we can describe (\ref{eq:inv}) as gauging the group
\be\label{eq:GQ}
G({\mathbb Q}) \equiv PGL(1,{\mathbb H}_{\mathbb Q}) \,, \qquad {\mathbb H}_{\mathbb Q} \equiv \Bigl\{
a+bi+cj+d\tfrac{1+i+j+k}{2} \;\Bigm|\;
a,b,c,d\in\mathbb Q \Bigr\} \,.
\ee
Here ${\mathbb H}_{\mathbb Q}$ is the rational quaternion algebra and $G({\mathbb Q})$ is its projective multiplicative group. The reason to pass to the rationals ${\mathbb Q}$ here is precisely to enable $\bar q$ to be the inverse element. For example, the quaternion inverse of the Hurwitz integer $q = 1 + i + j$ is $q^{-1} = \bar q/3$, not a Hurwitz integer. In contrast, projectivising over ${\mathbb Q}$ means that in $G({\mathbb Q})$ we have $[q^{-1}] = [\bar q/3] = [\bar q]$, as desired. Furthermore, the elements of $G({\mathbb Q})$ are in correspondence with the primitive Hurwitz integers up to an overall sign. The action (\ref{eq:inv}) is insensitive to this sign, so we can take the gauge group to be $G({\mathbb Q})$. The role of the group in (\ref{eq:GQ}) will get deeper shortly.

A consequence of the correspondence between Hurwitz primes and nearest-neighbour hopping is, as we already
explained in \S\ref{sec:hopping}, that the sites of the $p$-adic Bethe lattice are in correspondence with the primitive Hurwitz integers of norm $p^r$, with $r>0$.
Let us write the fiducial origin of the entire forest as
\be
|{\bf{o}}\rangle \equiv |\{0, \Z_p\}\rangle \,.
\ee
Any vertex in the forest that can be reached from $|{\bf{o}}\rangle$ by finitely many hops, across all trees, can be written as $|\{B_p\}\rangle = \iota(q)|{\bf{o}}\rangle$ for some primitive Hurwitz integer $q$. Using the invariance (\ref{eq:inv}), the wavefunction at this vertex is then obtained by a rotation of the wavefunction at the origin
\be\label{eq:psip}
\psi_{\ell m}(\{B_p\}) = \sum_{m'} D^{\ell/2}_{m \, m'}(\hat q) \, \psi_{\ell m'}({\bf{o}}) \,.
\ee
Using (\ref{eq:psip}) and the fact that the Wigner $D$-matrices are unitary we obtain the inner product between two physical states as the inner product of the rotor wavefunction at the origin,
\be\label{eq:inner}
\langle \Psi^{(1)} | \Psi^{(2)} \rangle = \sum_m \psi^{(1)*}_{\ell m}({\bf{o}}) \psi^{(2)}_{\ell m}({\bf{o}}) \,.
\ee

In (\ref{eq:inner}), as usual in gauge theories, the inner product includes a division by the volume of the gauge group, which is the (infinite) volume of the forest in this case. To be more precise, instead of the full forest in (\ref{eq:forest}) we will take the configuration space to be only that part of the forest that can be accessed from the origin with finitely many hops. This reduced forest configuration space is written as
\be\label{eq:Xp}
X' \equiv S^2 \times \frac{\Z}{2\Z} \times \prod_{p > 2}' \frac{PGL(2,\mathbb Q_p)}{PGL(2,\Z_p)} \,.
\ee
The prime on the product means that only finitely many of the vertices are distinct from the origin of the respective trees. We saw that these are the sites in the forest that can be reached from the fiducial origin $|{\bf{o}}\rangle$ by acting with a primitive Hurwitz integer.

The choice of primitive $q$ to reach some site $|\{B_p\}\rangle$ is only unique up to right multiplication by units, which leave $|{\bf{o}}\rangle$ invariant. The gauge condition (\ref{eq:inv}) requires that for all units $u$
\be\label{eq:uinv}
\sum_{m'} D^{\ell/2}_{m \, m'}(u) \, \psi_{\ell m'}({\bf{o}}) = \psi_{\ell m}({\bf{o}}) \,,
\ee
and hence this ambiguity does not affect the physical states. However, it does mean that the full lattice  configuration space is the quotient of $G({\mathbb Q})$ by the group of units. These are precisely the invertible Hurwitz integers which, we noted in \S\ref{sec:order}, form the binary tetrahedral group. Here, it is more suggestive to consider the group
\be\label{eq:GZ}
G({\mathbb Z}) \equiv PGL(1,{\mathbb H}_{\mathbb Z}) \,, \qquad {\mathbb H}_{\mathbb Z} \equiv \Bigl\{
a+bi+cj+d\tfrac{1+i+j+k}{2} \;\Bigm|\;
a,b,c,d\in\mathbb Z \Bigr\} \,.
\ee
It should be clear that ${\mathbb H}_{\mathbb Z} = \ocal$, the Hurwitz integers, and hence $G({\mathbb Z}) = \mathcal O^\times/\{\pm 1\} = A_4$. The sign ambiguity here is the same as we encountered previously for $G({\mathbb Q})$. It follows that the reduced forest (\ref{eq:Xp}) can be written elegantly
\be\label{eq:Xpp}
X' = S^2 \times \frac{G({\mathbb Q})}{G({\mathbb Z})} \,.
\ee
We will explain in the following section that the expression (\ref{eq:Xpp}) for $X'$ is one step away from an elegant adelic formulation. For this reason we refer to $X'$, in its entirety, as the adelic forest. A rational parametrisation of the forest was already hinted at below \eqref{eq:psitheta}, where each class in $\mathbb Q_p/(p^k\mathbb Z_p)$ was assigned a rational representative.

\begin{figure}[h]
    \centering
    \includegraphics[width=0.3\linewidth]{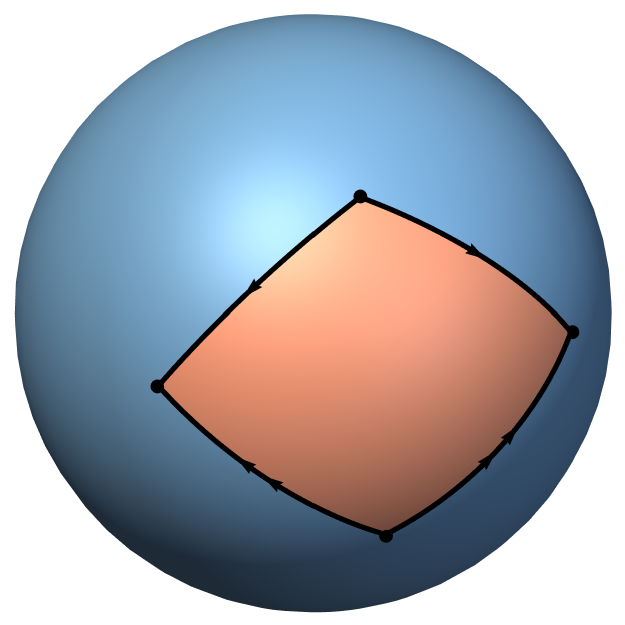}
    \caption{The fundamental domain of $G(\Z)$ on $S^2$. The black dots are orbifold points. The black lines are identified according to the arrows shown.}
    \label{fig:fs}
\end{figure}

The physical configuration space is obtained by quotienting $X'$ by the gauge group,
\be\label{eq:Xpphys}
X'_\text{phys} = \frac{X'}{G({\mathbb Q})} = \frac{S^2}{G(\Z)} \,.
\ee
This space is an orbifold, illustrated in Fig.~\ref{fig:fs}.
The physical Hilbert space is therefore given by spherical harmonics that are invariant under the binary tetrahedral group. Restricted to angular momentum $\ell/2$, these are indeed the states (\ref{eq:psip}) with the invariance (\ref{eq:uinv}). We saw some examples of such harmonics in Fig.~\ref{fig:harmonics}. The number of invariant states for a given $\ell$ is precisely the rank of the projector $P_\ell$ discussed in Appendix \ref{app:modproofs}. The image of this projector is spanned by the $\vec v_{\ell i}$ vectors that parameterised the $\Theta_{\ell i}(z)$ modular forms in (\ref{eq:thetav}). Thus we find that the physical states of the adelic forest are in correspondence with the newforms of $\Gamma_0(2)$.
This is an instance of the Jacquet–Langlands correspondence \cite{PIZER1980340}.

\subsection{The adelic forest is a homogeneous space}

The adeles are the natural language to describe $X'$ in (\ref{eq:Xpp}). See \cite{casselman} for more adelic background, with a similar flavour to below. The integers $\Z$ form a lattice in $\R$. Likewise, the rationals ${\mathbb Q}$ form a lattice in the adeles,
\be\label{eq:adele}
{\mathbb A} \equiv \R \times \prod_{p \in \P}^\prime {\mathbb Q}_p \,,
\ee
where the restricted product runs over tuples $(x_2,x_3,x_5,x_7,\cdots)$ such that all but finitely many of the $x_p$ are in $\Z_p$. This should be reminiscent of the restriction to finitely many hops from the origin that we first encountered above (\ref{eq:psip}). The real number in (\ref{eq:adele}) is called the Archimedean place or the `place at infinity', $x_\infty$, in contrast to the finite prime places labelled by $\P$. A rational $r \in {\mathbb Q}$ embeds into the adeles as $r \mapsto (r,r,r,r, \cdots)$. Note that $r \in \Z_p$ for all $p$ except those appearing as prime factors of the denominator of $r$. The quotient is then the product
\be\label{eq:quotient}
{\mathbb A}/{\mathbb Q} = [0,1) \times \prod_{p \in \P} \Z_p \,.
\ee
In brief: any $(x_\infty,x_2,x_3,x_5,x_7,\cdots) \in {\mathbb A}$ can be mapped into the region shown in (\ref{eq:quotient}) by picking $r$ to be the sum over $p$ of the fractional (negative prime powers) parts of the $x_p$, of which there are only finitely many. Then $x_p - r \in \Z_p$ for all $p$. We may then further subtract the integer $\lfloor x_\infty - r \rfloor$ to put the place at infinity in the range $[0,1)$ while preserving the $\Z_p$.

To write (\ref{eq:Xpp}) in a manifestly adelic way, recall that $S^2 = SO(3)/SO(2)$. Furthermore $SO(3) = G({\mathbb R})$, where
\be\label{eq:GR}
G({\mathbb R}) \equiv PGL(1,{\mathbb H}_{\mathbb R}) \,, \qquad {\mathbb H}_{\mathbb R} \equiv \Bigl\{
a+bi+cj+d\tfrac{1+i+j+k}{2} \;\Bigm|\;
a,b,c,d\in\mathbb R \Bigr\} \,.
\ee
This is just the quaternionic representation of rotations. Setting $T(\R) \equiv SO(2)$ as the `torus' subgroup of rotations we can write (\ref{eq:Xpp}) as
\begin{align}
X' & = \frac{G(\R)}{T(\R)} \times \frac{G({\mathbb Q})}{G({\mathbb Z})} \\
& = \frac{G({\mathbb A})}{T(\R) \times \prod_p G(\Z_p)} \,.\label{eq:secon}
\end{align}
We now explain (\ref{eq:secon}). The quantities appearing in this step are, firstly, for $p>2$,
\be\label{eq:above}
G(\Z_p) \equiv PGL(1,{\mathbb H}_{\Z_p}) = PGL(2,\Z_p) \,.
\ee
The second equality in (\ref{eq:above}) uses the $\iota_p(q)$ map in (\ref{eq:qmap}), allowing the map to take arguments in $\Z_p$. For $p=2$, $G(\Z_2) \equiv PGL(1,{\mathbb H}_{\Z_2})$ which acts on the sites via (\ref{eq:map2}). The numerator $G({\mathbb A})$ in (\ref{eq:secon}) is the set of tuples $(g_\infty,g_2,g_3,g_5,\cdots)$ with $g_\infty \in G(\R)$ and $g_p \in G({\mathbb Q}_p) \equiv PGL(1,{\mathbb H}_{{\mathbb Q}_p})$, with all but finitely many of these in $G(\Z_p)$. It is a short argument to establish (\ref{eq:secon}) from these definitions, we have put it in Appendix \ref{app:gauged}.

Remarkably, (\ref{eq:secon}) defines an adelic homogeneous space. Consider a fiducial origin for $X'$ given by the previous origin ${\bf o}$ combined with a choice of `north pole' $\vec n_\text{NP}$ on the $S^2$:
\be
x_0 \equiv \bigl(\vec n_\text{NP}, {\bf o}\bigr) \,.
\ee
The denominator of (\ref{eq:secon}) is then the stabiliser of this point, so that the configuration space
\be\label{eq:stab}
X' = 
\frac{G(\mathbb A)}
{\operatorname{stab}_{G(\mathbb A)}(x_0)} \,.
\ee

\subsection{A gauged adelic sigma model}
\label{sec:sigma}

We are now in a position to write down an `adelic sigma model' on $X'$. This model will be defined with a discrete set of $M$ Euclidean times $t = 0, 1, \cdots , M$. This may equivalently be thought of as a spatial lattice. At each time there will be an adelic forest configuration ${\bf x}_t \in X'$ and connecting each pair of times will be a link variable valued in the gauge group, $a_t \in G({\mathbb Q})$:
\be
{\bf x}_0 \; \xrightarrow{\;\; \; a_0 \;\;} \; {\bf x}_1 \; \xrightarrow{\;\;\; a_1 \;\;} \; {\bf x}_2 \; \xrightarrow{\;\; \; a_2 \;\;\,} \; \cdots \;  \xrightarrow{a_{M-1}}  \; {\bf x}_M = {\bf x}_0 \,,
\ee
where we have made a periodic identification. The sigma model partition function is given by
\be\label{eq:ZM}
Z_M(s,\tau) \equiv \frac{1}{|G({\mathbb Q})|^M}\sum_{\{a_t\,,\,{\bf x}_t\}} e^{-S_M[\{a_t\,,\,{\bf x}_t\};s,\tau]} \,.
\ee
The infinite volume of the gauge group $|G({\mathbb Q})|$ will be canceled, as usual, upon gauge fixing.
The weight in (\ref{eq:ZM}) is given by a sequence of gauged time steps
\be\label{eq:sm}
e^{-S_M[\{a_t\,,\,{\bf x}_t\};s,\tau]} \equiv \prod_{t=0}^{M-1} W_{s,\tau}({\bf x}_{t+1},a_t {\bf x}_t) \,.
\ee
Writing ${\bf x}_t \equiv (\vec n_t, \{B_{pt}\}) \in X'$, then $a_t {\bf x}_t$ in (\ref{eq:sm}) is given by the action
\be
a_t: \quad (\vec n_t, \{B_{pt}\}) \mapsto (R_{a_t} \vec n_t, \{\iota_p(a_t) B_{pt}\}) \,.
\ee
Recalling that the elements of $G({\mathbb Q})$ are primitive Hurwitz integers, these are just the actions (\ref{eq:a1}) and (\ref{eq:a2}) that we introduced previously. The only difference is that the rotation $R_{a_t}$ acts on a general vector $\vec n_t$ on $S^2$ rather than in the $(\ell+1)$-dimensional representation.

The link weights in (\ref{eq:sm}) are given by
\be\label{eq:weights}
W_{s,\tau}({\bf x}', {\bf x}) \equiv \zeta(2s) \, e^{-s d\big(\{B_p'\},\{B_p\}\big)} k_\tau\big(\vec n', \vec n\big) \,.
\ee
We will shortly define the distance $d(\{B_p'\},\{B_p\})$ between vertices on the $p$-adic part of the forest and the propagator $k_\tau(\vec n', \vec n)$ on the sphere. Crucially, these will both be invariant under automorphisms of the forest: $d(\{\iota_p(q) B_p'\},\{\iota_p(q) B_p\}) = d(\{B_p'\},\{B_p\})$ and $k_\tau(R_q \vec n', R_q\vec n) = k_\tau(\vec n', \vec n)$. This implies that the weight in (\ref{eq:ZM}) is invariant under the gauge transformations
\be\label{eq:gaugexfm}
{\bf x}_t \mapsto g_t {\bf x}_t \,, \qquad a_t \mapsto g_{t+1} a_t g_t^{-1} \,, \qquad g_t \in G({\mathbb Q}) \,.  \ee
There is some freedom in the normalisation of (\ref{eq:weights}). The factor of $\zeta(2s) = \prod_p (1-p^{-2s})^{-1}$ will ensure that each individual $p$-adic propagator is of the form we found previously in (\ref{eq:Gd}), including the denominator in that expression.

The forest distance is defined as
\be\label{eq:fd}
d\big(\{B_p'\},\{B_p\}\big) \equiv \sum_{p \in \P} \log(p) \, d_p\big(B_p',B_p\big) \,.
\ee
Here $d_p\big(B_p',B_p\big)$ counts the number of edges between the two vertices $B_p'$ and $B_p$ on the $p$-adic tree. For the case of $p=2$ this distance is either 0 or 1.
Thus the $\zeta(2s) \, e^{-s d\big(\{B_p'\},\{B_p\}\big)}$ term in the weight (\ref{eq:weights}) is just the product over all primes of the individual tree propagators (\ref{eq:Gd}).
We have seen in \S\ref{sec:pgl} that the action of $PGL(2,{\mathbb Q}_p)$ on the $p$-adic tree  preserves adjacency and hence the tree distance. Furthermore, for a primitive quaternion $q$,
\be\label{eq:dn}
d\big({\bf o}, \iota(q){\bf o}\big) = \log N(q) \,.
\ee
This follows from the fact, discussed in \S\ref{sec:forest}, that each prime factor of $q$ produces a nearest-neighbour hop in the corresponding Bruhat-Tits tree.

A rotationally invariant rotor propagator is
\be\label{eq:kprop}
k_\tau\big(\vec n', \vec n\big) \equiv \langle \vec n' | e^{- \tau L^2} | \vec n \rangle \,,
\ee
where $L^2$ is the usual $SO(3)$ Casimir. Other invariant propagators can also be used.\footnote{
In particular, the Green's function $G_m(\vec n',\vec n) \equiv \int_0^\infty d\tau\,e^{-m^2\tau}
k_\tau(\vec n',\vec n)$ is the most direct Archimedean analogue of the finite prime terms in the weight (\ref{eq:weights}). Using $G_m(\vec n',\vec n)$ as the Archimedean weight, instead of $k_\tau(\vec n',\vec n)$, simply changes the final expression in (\ref{eq:secline}) by $
e^{-\tau j(j+1)} \;\to\; \frac{1}{m^2+j(j+1)}$.} Inserting a spherical harmonic resolution of the identity
\be\label{eq:kt}
k_\tau\big(\vec n', \vec n\big) = 4 \pi \sum_{j=0}^\infty e^{- \tau j(j+1)} \sum_{m=-j}^j Y_{jm}(\vec n') Y_{jm}^*(\vec n) \,.
\ee
The spherical harmonics have the conventional normalisation $\int d\Omega|Y_{jm}(\vec n)|^2 =1$, while the integration measure in the partition function is $\sum_{\vec n}\equiv\int \frac{d\Omega}{4\pi}$.

The above expressions define the partition function (\ref{eq:ZM}). The partition function sums over maps from a chain of length $M$ into a homogeneous adelic target space. This is why we have christened such partition functions `adelic sigma models'. To evaluate the partition function we can gauge fix the redundancy (\ref{eq:gaugexfm}). Firstly, as we have discussed in \S\ref{sec:forest}, parametrise the forest variables at each time step by some $b_t \in G({\mathbb Q})$ such that $B_{pt} = \iota_p(b_t) {\bf o}$. Secondly, we are also free to rotate the rotor at each time step by setting $\vec n_t \to R_{b_t} \vec n_t$. Thirdly, we rotate the links by $a_t \to b_{t+1} a_t b_t^{-1}$. Putting all of these steps together, and using the invariance of the weights (\ref{eq:weights}) under $G({\mathbb Q})$, the summand becomes independent of the $b_t$ and we obtain
\be\label{eq:zm2}
Z_M(s,\tau) = \frac{\zeta(2s)^M}{|G(\Z)|^M}\sum_{\{a_t\,,\,\vec n_t\}} \prod_{t=0}^{M-1} e^{-s d({\bf o}, \, \iota(a_t) {\bf o})} k_\tau\big(\vec n_{t+1}, R_{a_t} \vec n_t\big)  \,.
\ee
The factor of $|G({\mathbb Q})|^M$ in (\ref{eq:ZM}) is canceled by the sum over $b_t$, leaving a factor of $|G(\Z)| = 12$ from the redundancy of the parameterisation $B_{pt} = \iota_p(b_t) {\bf o}$, due to right multiplication of $b_t$ by elements in $G(\Z)$ that fix the origin ${\bf o}$. In (\ref{eq:zm2}) we may 
associate $a_t$ to a primitive Hurwitz integer $q_t$ and then use the expression (\ref{eq:dn}) for the forest distance in terms of the norm. Further using the fact that $\sum_{\vec n''} k_\tau\big(\vec n, \vec n''\big) k_{\tau'}\big(\vec n'', \vec n') = k_{\tau + \tau'}\big(\vec n, \vec n'\big)$ we obtain
\be\label{eq:zm3}
Z_M(s,\tau) = \frac{\zeta(2s)^M}{24^M}\sum_{\{\text{$q_t$ prim}\}} e^{-s \log N(Q)} \sum_{\vec n_0}k_{M\tau}\big(\vec n_{0}, R_{Q}\vec n_0\big) \,, \qquad  Q \equiv q_{M-1} \cdots q_1 q_0  \,.
\ee
Here $12 \to 24$ because there are two primitive Hurwitz integers $\pm q$ for every $a \in G({\mathbb Q})$.

Using the expression (\ref{eq:kt}) for the spherical propagator in (\ref{eq:zm3}) we obtain
\be\label{eq:zm4}
Z_M(s,\tau) = \frac{\zeta(2s)^M}{24^M}\sum_{\{\text{$q_t$ prim}\}} \frac{1}{N(Q)^s}  \sum_{j=0}^\infty e^{-M \tau j(j+1)} \Tr \big( D^j(\hat Q) \big) \,.
\ee
Here the trace is over the $(2j+1)$-dimensional representation of $SU(2)$ and recall that the Wigner function $D^j$ generates rotations in this representation. Re-arranging the terms in (\ref{eq:zm4}),
\begin{align}\label{eq:zm5}
Z_M(s,\tau) & =  \sum_{j=0}^\infty e^{-M \tau j(j+1)} \Tr \left[ \left(\frac{\zeta(2s)}{24}\sum_\text{$q$ prim} \frac{D^j(\hat q)}{N(q)^s} \right)^M\right] \\
& = \sum_{j=0}^\infty e^{-M \tau j(j+1)} \Tr_{{\mathcal H}^{2j+1}_\text{phys}} \left[ L_{2j}(s + j)^M\right] \,. \label{eq:secline}
\end{align}
In the second line we introduced the matrix of $L$-functions defined in (\ref{eq:zeta2}). The factor of $\zeta(2s)$ is cancelled upon re-instating the nonprimitive parts of the Hurwitz integers. A general Hurwitz integer $q = n q_\text{prim}$ with $n \in \Z_+$ and hence
\be\label{eq:2s}
L_{2j}(s + j) = \frac{1}{24}\sum_{q\in\mathcal O\setminus\{0\}} \frac{D^j(\hat q)}{N(q)^s}  = \frac{1}{24} \sum_{n=1}^\infty \frac{1}{n^{2s}} \sum_\text{$q$ prim} \frac{D^j(\hat q)}{N(q)^s} = \frac{\zeta(2s)}{24} \sum_\text{$q$ prim} \frac{D^j(\hat q)}{N(q)^s}  \,.
\ee
In the second line (\ref{eq:secline}) we also restricted the trace to the physical Hilbert space ${\mathcal H}^{2j+1}_\text{phys}$. Recall from (\ref{eq:Xpphys}) that this is spanned by functions in the $(2j+1)$-dimensional representation of $SU(2)$ that are invariant under $G(\Z)$. As we explain in Appendix \ref{app:modproofs}, this restriction comes for free because the sum over $q \in\mathcal O$ in the definition of the $L$-function includes a projection given by averaging over the units.

\subsection{Rotor chain and thermodynamic limit phase transitions}
\label{sec:rotor}

Equation (\ref{eq:secline}) is the transfer matrix representation of the partition function for a rotor chain of length $M$, with the rotor projected to a physical subspace invariant under $G(\Z)$.  We can write
\be
Z_M(s,\tau) = \Tr_{{\mathcal H}_\text{phys}} \left[ U(s,\tau)^M\right] \,,
\ee
where the transfer matrix
\be\label{eq:Uop}
U(s,\tau) \equiv \bigoplus_{j=0}^\infty \left( e^{- \tau j(j+1)} L_{2j}(s + j) \right) \,.
\ee
The eigenvalues of this transfer matrix are the $L_{\ell i}(s)$ functions in (\ref{eq:euler}). This follows from the diagonalisation of the corresponding modular forms in (\ref{eq:thetav}). Thus we have
\be\label{eq:canon}
Z_M(s,\tau) = \sum_\ell e^{- M \tau \ell (\ell+2)/4} \sum_{i_\ell} L_{\ell i_\ell}(s + \ell/2)^M \,.
\ee
Here we reverted back to the $\ell = 2j$ notation. Recall that $\ell$ is even.

\begin{figure}[h]
    \centering
    \includegraphics[width=0.7\linewidth]{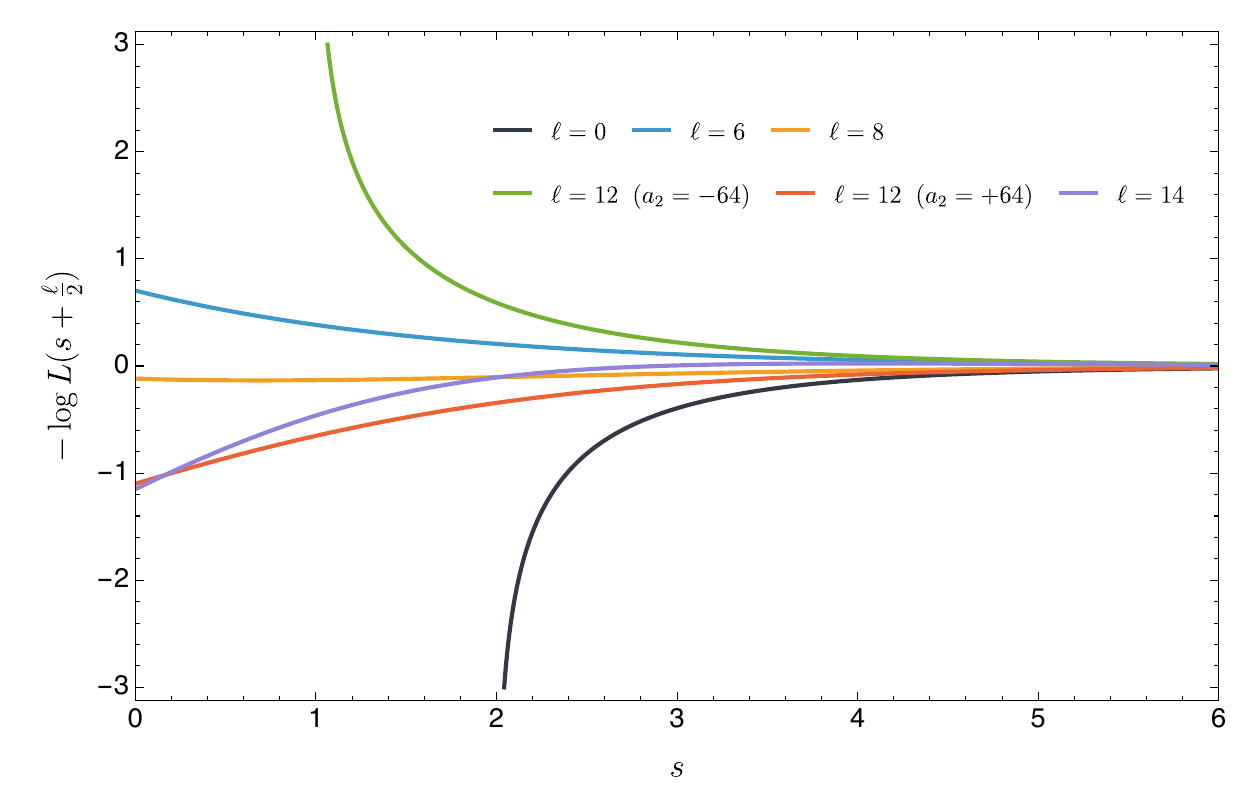}
    \caption{Free energy density (\ref{eq:free}) of the gauged adelic sigma model in the thermodynamic limit and in the charge-$\ell$ sector. The $L$-functions plotted correspond to the modular forms shown in Fig.~\ref{fig:modular}. The $\ell = 0$ zeta function has a pole at $s=2$, visible in (\ref{eq:zetaH-euler}). The `odd' $\ell=12$ $L$-function has a zero at $s=1$, which is a consequence of the reflection law (\ref{eq:ref2}). The remaining functions can be extended down to $s=0$. The `even' $\ell = 12$ function always dominates over the odd case.}
    \label{fig:free}
\end{figure}

Eq.~(\ref{eq:canon}) is a grand canonical partition function. To extract the fixed-$\ell$ partition function we perform a transform to obtain
\be\label{eq:z5}
Z_M(s,\ell) \equiv \frac{1}{2\pi} \int_0^{2\pi} e^{i \theta \ell(\ell+2)/4} Z_M(s,\tfrac{i \theta}{M})d\theta = \sum_{i_\ell} L_{\ell i_\ell}(s + \ell/2)^M \,,
\ee
where we give $\theta$ a small negative imaginary part for convergence. The free energy density in the thermodynamic limit $M \to \infty$ is then
\be\label{eq:free}
f(s,\ell) \equiv \lim_{M \to \infty} \frac{F_M(s,\ell)}{M} \equiv \lim_{M \to \infty} \frac{-\log Z_M(s,\ell)}{M} = - \log L_{\ell i^\star_\ell}(s + \ell/2) \,.
\ee
Here $i_\ell^\star$ is the dominant $L$-function in (\ref{eq:z5}), with the largest magnitude. In general there will be exchanges of dominance as a function of $s$, leading to phase transitions. The definition of the $L$-functions as a sum over Hurwitz integers only converges absolutely for $s>2$, but the functions can be analytically continued to lower $s$.
Upon continuation the $L$-functions may not remain positive: the $\ell=0$ zeta function is negative for $0<s<2$, while the `odd' $L$-functions change sign at $s=1$. There will still be a dominant contribution to (\ref{eq:z5}) but the free energy may no longer be real.
In Fig.~\ref{fig:free} we have plotted the free energies corresponding to the modular forms in Fig.~\ref{fig:modular}, over the range where $f(s,\ell)$ real. There are
no phase transitions in this case.

\begin{figure}[h!]
    \centering
    \includegraphics[width=0.7\linewidth]{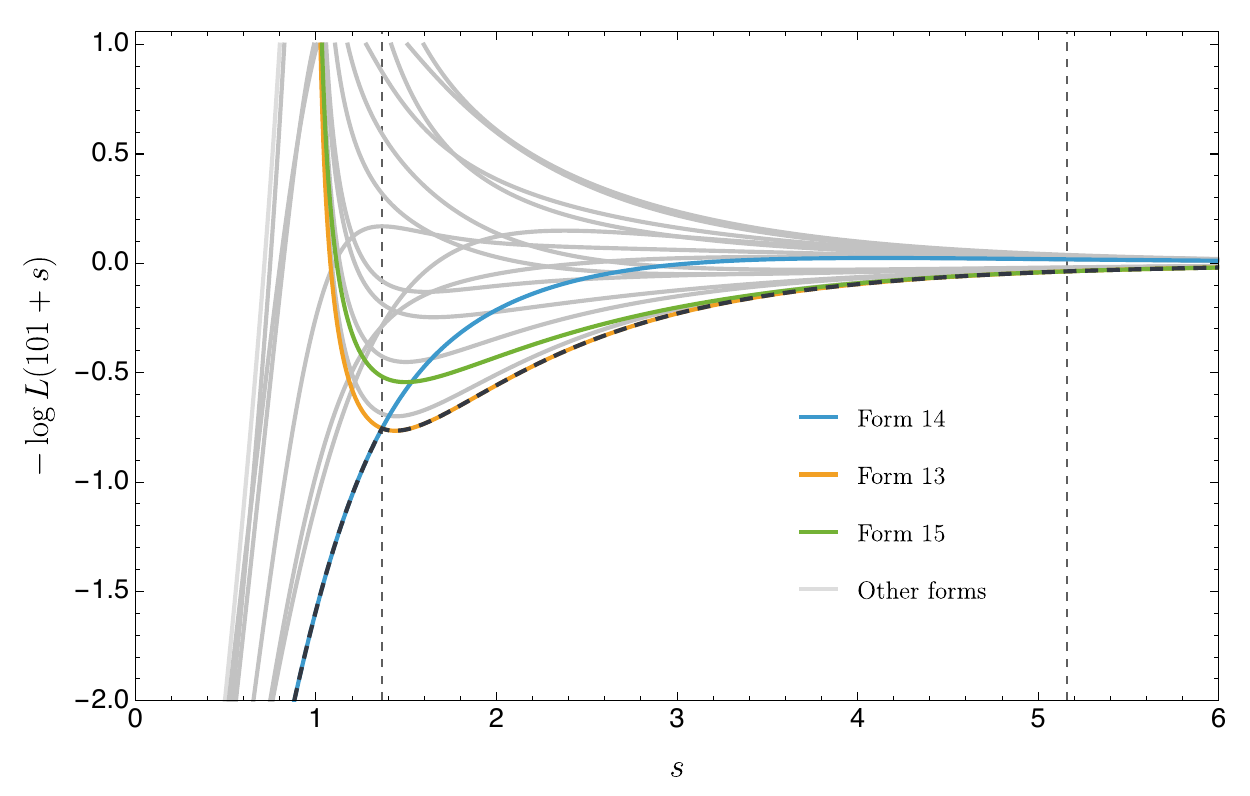}
    \caption{Free energy density (\ref{eq:free}) in the thermodynamic limit for 
    all 16 $L$-functions with $\ell=202$. The dominant $L$-function is highlighted with a dashed black line. The two first-order phase transitions are at $s_1\approx 1.37$ and $s_2\approx5.16$, shown as dotted lines. From the reflection symmetry (\ref{eq:ref2}) there will also be transitions at $2-s_1$ and $2-s_2$. The $L$-functions are labelled in order of increasing $\lambda_3$. Forms 13 and 15 are odd, while form 14 is even.}
    \label{fig:j=101}
\end{figure}

Fig.~\ref{fig:j=101} shows an example with two phase transitions, the 16 $L$-functions with $\ell = 202$. 
The phases are distinguished by the expectation value $\langle \ocal_3 \rangle = \lambda_3$, where the gauge-invariant operator
\be\label{eq:o3}
\ocal_3 \equiv \sum_{d_3(C,B_{3 t+1}) = 1} \frac{3^{-s d_3(C,\iota_3(a_t) B_{3 t})}}{3^{-s d_3(B_{3 t+1},\iota_3(a_t) B_{3 t})}} \,.
\ee
Here $C$ runs over the 4 neighbours  of $B_{3 t+1}$ on the 3-adic tree. With $\ocal_3$ inserted, the partition function is evaluated as above. In (\ref{eq:zm4}) one has $\text{Tr}\, D^{\ell/2}(Q) \to \text{Tr}\, \left[B^\ell_3 D^{\ell/2}(Q)\right]$ where $B_3^\ell$ is the Hecke matrix defined in Appendix \ref{app:modproofs}, whose eigenvalue on each of the $L$-functions is indeed $\lambda_3$.

It is also interesting to consider the grand canonical partition function (\ref{eq:canon}) in the thermodynamic, large-$M$ limit. The dominant contribution maximises $e^{-\tau\ell(\ell+2)/4}\left|L_{\ell i_\ell}(s+\ell/2)\right|$ over both $\ell$ and $i_\ell$. In Appendix \ref{app:gauged} we show that the $\ell = 0$ zeta function dominates for $s > s_\star \approx 1.8685$. Continuation to smaller $s$ produces a rich phase diagram in the $(s,\tau)$ plane.

\subsection{Baby universes, wormholes and averaging}
\label{sec:baby}

This section describes a different interpretation of the partition function $Z_M(s,\ell)$. We will consider the operator $U(s,\tau)$ in (\ref{eq:Uop}) as creating a baby universe, cf.~\cite{MarolfMaxfield2020,Betzios:2022oef,DiUbaldo:2023qli}. Thus $M$ is the number of universes, or boundaries. From this perspective, we argue that the adelic theory gives a tractable model for quantum gravitational effects such as wormholes and microstate averaging.

Within this interpretation the so-called $\alpha$-states are the basis $|\ell,i_\ell\rangle$ of the physical Hilbert space ${\mathcal H}_\text{phys} = L^2(X'_\text{phys})$, recall that $X'_\text{phys}$ was defined in (\ref{eq:Xpphys}). These states are the spherical harmonics we plotted in Fig.~\ref{fig:harmonics}. They are simultaneous eigenstates of the matrix Hecke operators defined in Appendix \ref{app:modproofs}, and in particular
\be
U(s,\tau) |\ell,i_\ell\rangle = e^{- \tau \ell(\ell+2)/4} L_{\ell i_\ell}(s + \ell/2) |\ell,i_\ell\rangle \,.
\ee
Restrict to a (nonempty) sector with a fixed value of $\ell$.
The `no-boundary' state in this sector can be taken to be
\be\label{eq:no boundary}
| \varnothing \rangle_\ell \equiv \frac{1}{\sqrt{d_\ell}} \sum_{i_\ell} |\ell,i_\ell\rangle \,.
\ee
Here $d_\ell$ is the number of modular forms at a given $\ell$. In this section we will be interested in the large $\ell$ limit, wherein\footnote{The number of spherical harmonics invariant under $A_4$ is given by the trace of the projector onto the invariant subspace. Hence
$d_\ell = \tr P_\ell$, where $P_\ell \equiv \frac{1}{12}\sum_{g\in A_4}D^{\frac{\ell}{2}}(g)$. In this way $d_\ell$ is given by a sum over characters of $SO(3)$ that can be evaluated. At large $\ell$ the identity character dominates, giving (\ref{eq:dl}).}
\be\label{eq:dl}
d_\ell = \frac{\ell}{12} + \ocal(1) \,.
\ee
The partition function (\ref{eq:z5}) is the $M$-boundary amplitude
\be
\frac{Z_M(s,\ell)}{d_\ell} = {}_\ell\langle \varnothing | U(s,0)^M | \varnothing \rangle_\ell \,.
\ee
This multi-boundary amplitude does not factorise when $d_\ell > 1$ which is interpreted, in this context, as due to wormholes.
In contrast, in an $\a$-state the boundaries do factorise,
\be
\langle \ell,i_\ell | U(s,0)^M |\ell,i_\ell\rangle = \langle \ell,i_\ell | U(s,0) |\ell,i_\ell\rangle^M = L_{\ell i_\ell}(s + \ell/2)^M \,.
\ee

\begin{figure}[h!]
    \centering
    \includegraphics[width=\linewidth]{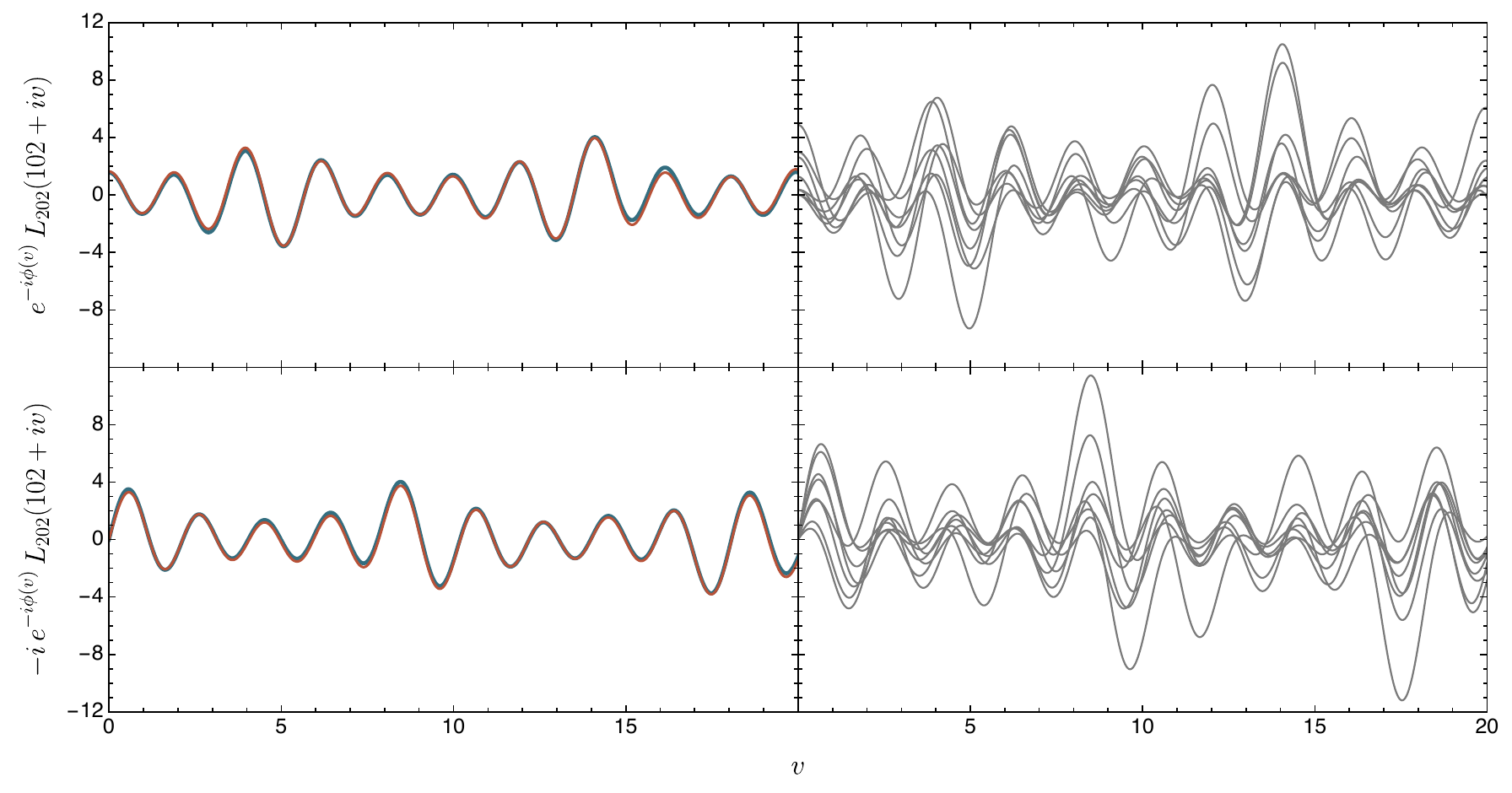}
    \caption{Right plots: 16 individual $L$-functions with $\ell=202$, along the critical axis $1+\ell/2+iv$. Top 8 are even and bottom 8 are odd. Left plots: average of these functions. Dark blue is the exact $\frac{Z_{1\vep}(1 + i v,\ell)}{d_{\vep \ell}}$ while dark orange is the large $\ell$ approximation (\ref{eq:ellapprox}). The phase of the $L$-function is determined from the functional equation (\ref{eq:ref2}) and is removed from the plot.}
    \label{fig:averag}
\end{figure}

The most interesting regime to consider (for reasons we explain below) is the critical line $s = 1 + i v$, containing the nontrivial zeros of the $L$-functions. We focus on the critical line for the remainder of this section. The emergent large $\ell$ structure will also be clearest if we separate out the contribution from $L$-functions with parity $\vep = \pm 1$ in the functional equation (\ref{eq:ref2}). At large $\ell$ there are the same number of each parity, i.e.~$d_{\vep\ell} \approx \frac{\ell}{24}$. We will label each set by $i_\ell^\vep$.
Adapting the CFKRS moment conjecture \cite{CFKRS2005} to our partition functions gives the large $\ell$ expression for the single-boundary amplitude,
\be\label{eq:ellapprox}
\frac{Z_{1\vep}(1 + i v,\ell)}{d_{\vep \ell}} = \frac{1}{d_{\vep \ell}} \sum_{i^\vep_\ell} L_{\ell i^\vep_\ell}(1 + \ell/2 + iv) \approx A_{\vep\ell}(iv) + \vep e^{2i\phi_\ell(v)} A_{\vep\ell}(-iv) \,.
\ee
The approximation (\ref{eq:ellapprox}) is expected to hold at large $\ell$ and $v \lesssim \ell$.
We have set
\be
e^{2i\phi_\ell(v)} \equiv (\sqrt{2} \pi)^{2iv} \frac{\Gamma(\ell/2+1-iv)}{\Gamma(\ell/2+1+iv)}  \,, \qquad A_{\vep\ell}(iv) \equiv \left(1 + \frac{(-1)^{\ell/2} \vep}{2^{1+iv}}\right) \zeta(2 + 2 iv) \,.
\ee
Rather than review where these expressions come from, in Fig.~\ref{fig:averag} we show that 
the large $\ell$ expression (\ref{eq:ellapprox}) gives an excellent approximation to the full result. We see that the individual $L$-functions each have distinct chaotic sets of nontrivial zeros along the critical axis. The partition function, or one-boundary amplitude, is the average over these and also has its own zeros.

An especially universal limit of (\ref{eq:ellapprox}) is to take $\ell \to \infty$ and $v \to 0$ with $v T_\ell$ fixed, where
\be
T_\ell \equiv 2\log\frac{\ell+1}{2\sqrt{2}\pi} \,.
\ee
In this limit (\ref{eq:ellapprox}) becomes, setting $N \equiv \lfloor T_\ell \rfloor$,
\be
\frac{Z_{1\varepsilon}(1+iv,\ell)}
{d_{\varepsilon\ell}}
\approx A_{\varepsilon\ell}(0) \left(1+\varepsilon e^{-i N v}\right) =
A_{\varepsilon\ell}(0) \big\langle\det(1-e^{-iv}R)\big\rangle_\varepsilon \,, \label{eq:one}
\ee
where the final average is over matrices $R \in O(N)$ with
$\det R = (-1)^N\vep$. The appearance of random matrices here is the key message of \cite{Keating2000, Conrey2003, CFKRS2005}, and resonates strongly with the random matrix understanding of wormholes in JT gravity \cite{Saad:2019lba, Stanford:2019vob}. Indeed, in this universal limit the variance, describing two-boundary wormholes, is captured by the same random matrices
\begin{align}
\frac{Z^\text{conn}_{2\vep}(1 + i v,\ell)}{d_{\vep\ell}} & \equiv \frac{1}{d_{\vep\ell}} \sum_{i^\vep_\ell} |L_{\ell i_\ell^\vep}(1 + iv + \ell/2)|^2 - \frac{1}{d_{\vep\ell}^2} \Big|\sum_{i^\vep_\ell} L_{\ell i_\ell^\vep}(1 + iv + \ell/2)\Big|^2 \\
& \approx \frac{6}{\pi^2} A_{\vep \ell}(0)^2 N \left(1 + \vep \frac{\sin(Nv)}{Nv}\right) \label{eq:enh} \\
& = \frac{6}{\pi^2} A_{\vep \ell}(0)^2 \lim_{\substack{N \gg 1 \\ v \to 0}} \left(\left\langle\left|\det(1-e^{-iv}R)\right|^2\right\rangle_\varepsilon - \left|\left\langle\det(1-e^{-iv}R)\right\rangle_\varepsilon\right|^2 \right) \,. \label{eq:var}
\end{align}
The absolute values here `reverse the orientation', which is natural for two-boundary wormholes but inessential. In the final limit $Nv$ is held fixed, with $N\equiv \lfloor T_\ell \rfloor$ again the size of the orthogonal matrices. The large $\ell$ limit is therefore a large $N$ matrix limit, at least on the critical axis.

In the above formulae the characteristic polynomial $\det(1-e^{-iv}R)$ models the $L$-functions along the critical axis, with the random matrix ensemble reproducing the sum over the invariant spherical harmonics $i_\ell$. The polynomial obeys $\det(1-e^{-iv}R) = \vep e^{- i N v} \det(1-e^{-iv}R)^*$, which is analogous to the functional equation (\ref{eq:ref2}). 
In a quantum gravitational context, determinants are typically associated to D-brane insertions. One can rewrite, cf.~\cite{Saad:2019lba},
\be\label{eq:long}
\det(1-e^{-iv}R) = 
\exp{-\sum_{n=1}^\infty
\frac{e^{-inv}}{n}\text{tr}(R^n)}\,.
\ee
From this perspective, the determinant operator creates
many boundary insertions $\text{tr}(R^n)$. It is natural to think of $n$ here as the `length' of the boundary.

Comparing (\ref{eq:one}) and (\ref{eq:enh}) we see that the variance is enhanced by a factor of $N$ relative to the mean. It follows that connected contributions strongly dominate over disconnected ones. This is related to the proliferation of long boundaries in (\ref{eq:long}). Interestingly, this effect is suppressed by moving slightly away from the critical axis. If we set, with $0 < \mu \ll 1$,
\be
s = 1 + i v + \mu \quad \Rightarrow \quad e^{-in v} \to e^{- i n v - n \mu} \,.
\ee
We see that $\mu$ penalises long boundaries in (\ref{eq:long}). The variance of $\det(1-e^{-iv}R)$ over its mean squared can be seen to become of order $1/\mu$ once $\mu \gtrsim 1/N$. Thus the region of enhanced fluctuations is a strip of width $1/N$ about the critical axis. Away from the critical axis the fluctuations are of order one, neither enhanced nor suppressed by large $\ell$. This is distinct from semiclassical theories of gravity where wormholes are typically suppressed. However, it would be very interesting to understand if the long boundaries emerging close to the critical axis can be interpreted as emergent continuum geometries.

It would also be very interesting to relate the observations above, emerging within our adelic sigma models, to recent discussions connecting Hecke symmetries and Maa\ss{} forms to wormholes in three-dimensional quantum gravity, including \cite{DiUbaldo:2023qli, Haehl:2023mhf, Haehl:2023xys, Boruch:2025ilr, Boruch:2026otf}.

\section{Riemann zeta function revisited}
\label{sec:zetaR}

\subsection{The gauged adelic sigma model}
\label{sec:sigma2}

We are now ready to return to the Riemann zeta function that we started with in (\ref{eq:Rzeta}). This function can also be realised as the partition function of a gauged adelic sigma model. The construction in this case is much simpler, as the underlying adelic group does not involve quaternions.
Instead we start with the so-called idele group $GL(1,{\mathbb A})$. This is the set of tuples $(g_\infty,g_2,g_3,g_5,\cdots)$ where now $g_\infty \in GL(1,\R)$ and $g_p \in GL(1,{\mathbb Q}_p)$, with all but finitely many of these in $GL(1,\Z_p)$. Recall that $GL(1,X)$ are the invertible elements of $X$, as we see in more detail momentarily.

\begin{figure}[h]
    \centering
    \includegraphics[width=0.8\linewidth]{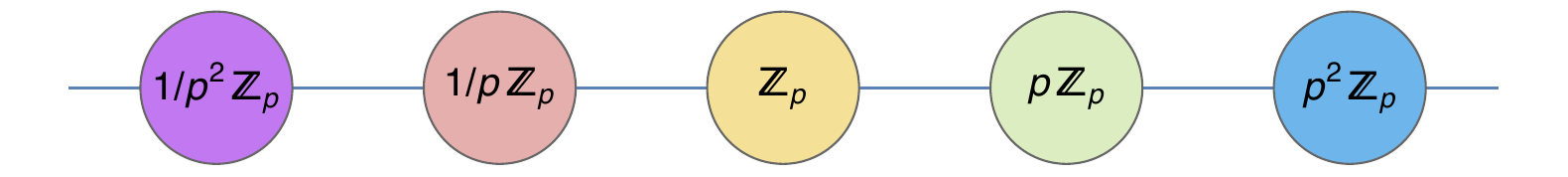}
    \caption{The configuration space $Y'$ at any finite place is a line of balls. This can be contrasted with the richer tree configuration space $X'$ previously shown in Fig.~\ref{fig:BT}. The difference is due to the noncommuting nature of the quaternions, which is absent here.}
    \label{fig:line}
\end{figure}

The adelic configuration space, in analogy to (\ref{eq:Xp}), (\ref{eq:Xpp}), (\ref{eq:secon}) and (\ref{eq:stab}) is now
\begin{align}
Y' & \equiv \R_{>0} \times \prod_p' \frac{GL(1,\mathbb{Q}_p)}{GL(1,\Z_p)} =  \R_{>0} \times \frac{GL(1,\mathbb{Q})}{GL(1,\Z)} \label{eq:l1} \\
& = \frac{GL(1,\mathbb{A})}{\{\pm 1\}\times \prod_p GL(1,\Z_p)} = \frac{GL(1,\mathbb{A})}{\text{stab}_{GL(1,\mathbb{A})}(y_0)} \,. \label{eq:l2}
\end{align}
Let us explain these steps. The configuration space at each finite prime, in the first expression in (\ref{eq:l1}), is $GL(1,\mathbb{Q}_p)/GL(1,\Z_p) \cong \Z$. This is because the
elements $x \in GL(1,\mathbb{Q}_p)$ are the nonzero $p$-adics which can be written uniquely as $x = p^n u$, with
$u \in GL(1,\Z_p)$ having $|u|_p = 1$ and $n \in \Z$. We can represent this $\Z$ as the line of balls shown in Fig.~\ref{fig:line}.
To understand the second expression in (\ref{eq:l1}), we can consider the simultaneous action of $a \in GL(1,\mathbb{Q})$
on all of the lines: $p^{k_p} \Z_p \mapsto p^{k_p + v_p(a)} \Z_p$. Recall that the valuation $v_p(a)$ is the number of factors of $p$ in $a$. For example, $a=p$ gives a one-step hop along the $p$th chain and does nothing to the other chains. 
The only such actions that are trivial on all lines are $a \in \{\pm 1\} = GL(1,\Z)$.

The second line (\ref{eq:l2}) then follows from $GL(1,\R) = \R\setminus\{0\}$ and $\R_{>0} = (\R\setminus\{0\})/\{\pm 1\}$. Finally, consider any point $y_0=(e^u,\{k_p\}) \in Y'$. Thus $u \in \R$ and each $k_p \in \Z$ labels a ball in the corresponding line. The action of $(a_\infty,\{a_p\}) \in GL(1,\mathbb{A})$ is now
\be\label{eq:AAact}
(e^{u},\{k_p\}) \mapsto (e^{u + \log|a_\infty|}, \{k_p+v_p(a_p)\}) \,.
\ee
The stabiliser of $y_0$ is then $\{\pm 1\}\times \prod_p GL(1,\Z_p)$, so that the final expression in (\ref{eq:l2}) is obtained.

We will now write down a gauged sigma model on the homogeneous adelic space (\ref{eq:l2}), exactly as we did previously in \S\ref{sec:sigma}. The gauge group will be $GL(1,{\mathbb Q})$, again in complete analogy to the previous \S\ref{sec:global}. The action is the one inherited by diagonal embedding into $GL(1,\mathbb{A})$, with action (\ref{eq:AAact}). Since $\{\pm1\}$ acts trivially, the effective gauge group is $\mathbb Q_{>0}$ and the physical configuration space is
\be
Y'_\text{phys} = \frac{Y'}{GL(1,\mathbb{Q})} = \R_{>0} \,.
\ee

The partition function is defined, just like (\ref{eq:ZM}) and (\ref{eq:sm}) above, as
\be\label{eq:Zst}
Z_M(s,\tau)
\equiv
\frac{1}{|GL(1,{\mathbb{Q}})|^M} \sum_{\{a_t, {{\mathbf x}}_t\}}
\prod_{t=0}^{M-1}
W_{s,\tau}(\mathbf x_{t+1},a_t\mathbf x_t) \,.
\ee
Here $\mathbf x_t \equiv (e^{u_t},\{k_{pt}\})$ and $a_t \in GL(1,{\mathbb Q})$ acts, diagonally embedded, as in (\ref{eq:AAact}). The link weights are defined as in (\ref{eq:weights}) previously,
\be\label{eq:wst}
W_{s,\tau}(\mathbf x', \mathbf x) \equiv  \zeta(2s) e^{-s d\big(\{k_p'\},\{k_p\}\big)} h_\tau(u',u) \,.
\ee
The distance on the finite places is entirely analogous to (\ref{eq:fd}) previously,
\be\label{eq:dd}
d\big(\{k_p'\},\{k_p\}\big) \equiv \sum_p \log p \, |k_p' - k_p| \,.
\ee
The Archimedean part is a propagator, entirely analogous to (\ref{eq:kprop}),
\be\label{eq:hh}
h_\tau(u',u) \equiv \langle u'|e^{-\tau p_u^2}|u\rangle
= \frac{1}{\sqrt{4\pi\tau}}
e^{-(u'-u)^2/(4\tau)} \,.
\ee
The partition function (\ref{eq:Zst}) therefore describes an adelic gauging of a particle hopping at every prime place. We will comment further below on the factor of $\zeta(2s)$ in (\ref{eq:wst}).

The evaluation of (\ref{eq:Zst}) proceeds by gauge fixing, as in \S\ref{sec:sigma}. To do this, we parameterise the configurations ${\mathbf x}_t$ using a gauge transformation of the origin $\{\mathbf{0}\}$ of the chains. Set $b_t \equiv \prod_p p^{k_{pt}}$ and then write
\be\label{eq:xb}
{\mathbf x}_t = b_t \cdot \left(e^{u_t - \sum_p k_{pt}\log p} , \{\mathbf{0}\}\right) \,.
\ee
We may now use the gauge invariance of the distances (\ref{eq:dd}) and (\ref{eq:hh}) to absorb $b_t$ into the gauge elements $a_t$ by letting $a_t \mapsto b_{t+1} a_t b_t^{-1}$. Consequently, the transformation $b_t$ drops out of the summand and the sum over $b_t$ simply cancels the (infinite) group volume in (\ref{eq:Zst}). Furthermore shifting $u_t' \equiv u_t - \sum_p k_{pt} \log p$ we
obtain
\be\label{eq:zmm}
Z_M(s,\tau)
= \sum_{\{a_t, u_t'\}}
\prod_{t=0}^{M-1}
\zeta(2s)\, e^{-s d\big(\{\mathbf{0}\},\{v_p(a_{t}) \}\big)} h_\tau(u'_{t+1},u'_t + \log |a_t|) \,.
\ee
The positive rationals $a_t = n_t/m_t$ for some $n_t, m_t \in \Z_{>0}$ with $\gcd(m_t,n_t)=1$. This last coprime condition means that at most one of \(v_p(n_t)\) and \(v_p(m_t)\) is nonzero. From the definition of the distance (\ref{eq:dd}) it follows that $d\big(\{\mathbf{0}\},\{v_p(a_{t}) \}\big) = \log (m_t n_t)$ and hence
\begin{align}
Z_M(s,\tau)
& = \text{vol}(\R)  \,\zeta(2s)^M \sum_{\substack{\{n_t,m_t > 0\} \\ \text{coprime } \forall t}} \frac{h_{M\tau}(0, \sum_t \log \frac{n_t}{m_t})}{\prod_t (m_t n_t)^s} \,. \label{eq:QQ}
\end{align}
Here we also used the composition property of the Archimedean term (\ref{eq:hh}). The factor of $\text{vol}(\R)$ appears from the integral over $u'_0$. This factor is due to a translational zero mode in the noncompact target space, and is familiar from conventional settings such as the partition function of a free particle on a line or a noncompact boson CFT.

The factor of $\zeta(2s)$ in (\ref{eq:QQ}) now precisely lifts the coprime condition. This is similar to (\ref{eq:2s}) above. In this case set $n_t \to r_t n_t$ and $m_t \to r_t m_t$ in (\ref{eq:QQ}). The sum over the common factor $r_t$ gives $\zeta(2s)$. Therefore, the partition function per unit target space volume,
\begin{align}
z_M(s,\tau) \equiv \frac{Z_M(s,\tau)}{\text{vol}(\R)} 
& =  \sum_{\{n_t, m_t > 0\}} \frac{h_{M\tau}(0, \sum_t \log \frac{n_t}{m_t})}{\prod_t (m_t n_t)^s}
\label{eq:sums} \\
& = \frac{1}{2 \pi} \int_{\R} e^{- M \tau v^2} |\zeta(s + i v)|^{2M} dv \,. \label{eq:finint}
\end{align}
This expression is analogous to (\ref{eq:zm4}). The second line is analogous to (\ref{eq:secline}) and follows from Fourier transforming the Gaussian in (\ref{eq:hh}), where we assume $s$ to be real. As written, however, the step from (\ref{eq:sums}) to (\ref{eq:finint}) is only valid for $s>1$. To analytically continue the integral (\ref{eq:finint}) to $s<1$, the contour must be deformed to avoid the singularity at $v=0$ when $s=1$. This leads to an additional residue contribution. To obtain (\ref{eq:finint}) at all $s$, with no additional term, we must analytically continue the theory before imposing the periodicity constraint. We explain how to do this in Appendix \ref{ap:zeta} and argue that it is the more physical prescription. We proceed to use (\ref{eq:finint}) for all $s$.

The appearance of $|\zeta|^{2M}$ rather than just $\zeta^M$ in (\ref{eq:finint}) is due to the presence of both forwards and backwards hopping. The particle jumps forward by $n_t$ and backwards by $m_t$. The net displacement is $\log \frac{n_t}{m_t}$ but the cost is $1/(m_t n_t)^s$. The factor of $\zeta(2s)$ in (\ref{eq:wst}) then weighs the different paths leading to the same displacement. A modified version of (\ref{eq:wst}) replaces $\zeta(2s) \to \delta_{(k_p' \geq k_p \, \forall p)}$, enforcing that hopping can only occur in one direction along the chains. That is, the model becomes directed or, loosely speaking, `chiral'. Repeating the above steps in the chiral model leads to a single factor of $\zeta^M$ in (\ref{eq:finint}) instead of the absolute value.

\subsection{Thermodynamic limit of the zeta moments}

The Gaussian-weighted zeta moments (\ref{eq:finint}) are fundamental number-theoretic objects. They average the moments of the zeta function up to a height $T \equiv \frac{1}{\sqrt{M \tau}}$. There is much that can be said here. In particular, if $M$ is held fixed and $\tau \to 0$ with $s=\frac{1}{2}$ there are beautiful connections to random matrices \cite{Keating2000, CFKRS2005}, similar to those discussed in \S\ref{sec:baby}. We will focus instead on a question that is motivated by the chain perspective: the thermodynamic limit $M \to \infty$ at fixed $s$ and $\tau$. In this limit the integral (\ref{eq:finint}) is given by minimising the free energy density
\be\label{eq:fmin}
f(s,\tau) \equiv \lim_{M \to \infty} \frac{- \log z_M(s,\tau)}{M} = \min_v \Big(\tau v^2 - 2 \log |\zeta(s + i v)| \Big) \,.
\ee
The factor of $i$ inside the zeta function in (\ref{eq:fmin}) allows the critical axis to be accessed while keeping $s$ real, by continuing to $s=\frac{1}{2}$.

The sums in (\ref{eq:sums}) converge for real $s > 1$. In this regime the Dirichlet series sum for the zeta function converges absolutely and hence by the triangle inequality $|\zeta(s+i v)| \leq \zeta(s)$. It follows that both terms in (\ref{eq:fmin}) are minimised at $v=0$. This is the unique minimum of the first term and therefore
\be
f(s,\tau) = -2 \log \zeta(s) \,, \qquad (s > 1) \,.
\ee
This equals the free energy of the primon gas and is well-known to have a Hagedorn phase transition as $s\downarrow 1$ \cite{julia1990statistical}. In the present model the divergence is caused by the exponential growth of the number of possible hops with their adelic distance.

\begin{figure}[h]
    \centering
    \includegraphics[width=0.85\linewidth]{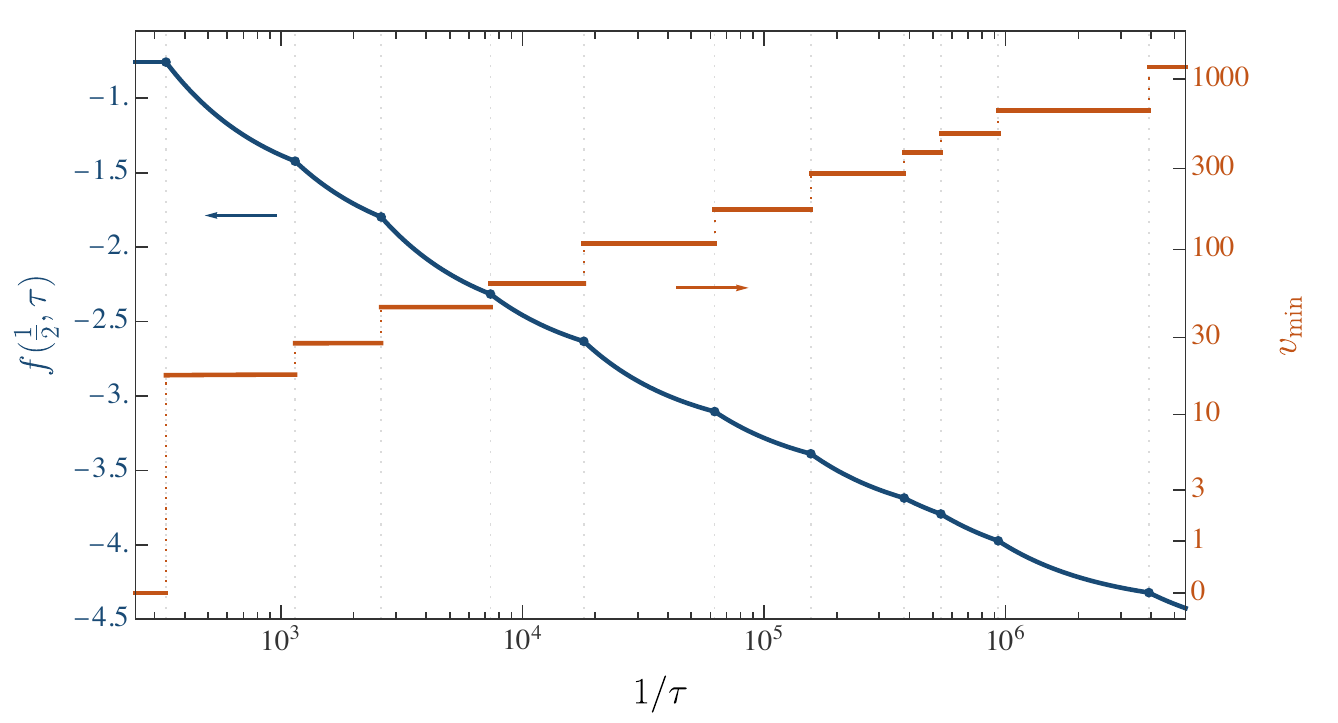}
    \caption{Free energy and minimal value of $v$ as determined by (\ref{eq:fmin}), with $s=\frac{1}{2}$ and as a function of decreasing $\tau$. The minimum moves increasingly away from $v=0$ through a sequence of first order phase transitions.}
    \label{fig:jumps}
\end{figure}

It is more interesting to continue the partition function to $s=\frac{1}{2}$. The minimisation in (\ref{eq:fmin}) now explores the zeta function along the critical line. The potential energy $-2 \log |\zeta(\frac{1}{2}+iv)|$ diverges to $+\infty$ at the Riemann zeros and has minima in between. The depths of the minima are complicated, controlling the extremal values of the zeta function along the critical axis. These rich minima lead to a freezing transition \cite{PhysRevLett.108.170601}, but here we are discussing the ground state. Simple arguments show that $|\zeta(\frac{1}{2}+iv)|$ cannot grow faster than polynomially at large $|v|$. This is sufficient to conclude that for any $\tau>0$ the quadratic first term in (\ref{eq:fmin}) eventually wins. We find numerically that for $\tau > \tau_\text{c} \approx 2.9887 \times 10^{-3}$ the minimum in (\ref{eq:fmin}) is at $v=0$. Lowering $\tau$ below that value leads to an infinite sequence of first order phase transitions, with $v$ jumping higher at each one and diverging as $\tau \to 0$. The first few transitions are illustrated in Fig.~\ref{fig:jumps}.

The order parameter $v$ for the transitions visible in Fig.~\ref{fig:jumps} has a clear physical meaning within the adelic sigma model. Start with the partition function as written in (\ref{eq:zmm}). In that formula, note that $u' \equiv u - \sum_p k_p \log p$ is a gauge-invariant coordinate on the configuration space of the model. We will now explain that $v$ is a momentum conjugate to $u'$. To do this, we can relax the periodicity requirement that $u'_0 = u'_{M}$. Thus we obtain a propagator $K_M(u'_{M}-u'_0; s,\tau)$, instead of a partition function. The steps going from (\ref{eq:zmm}) to (\ref{eq:finint}) can be repeated, but the $u'_t$ do not all cancel and one obtains
\be\label{eq:km}
k_M(\Delta u'; s,\tau) \equiv \frac{K_M(\Delta u'; s,\tau)}{\text{vol}(\R)}
= \frac{1}{2 \pi} \int_{\R} e^{i v \Delta u'}e^{- M \tau v^2} |\zeta(s + i v)|^{2M} dv \,.
\ee
Note that in (\ref{eq:sums}) the only difference is that the first argument of $h_{M\tau}$ becomes $u'_M - u'_0$ rather than $0$. This leads to the extra $e^{i v \Delta u'}$ term in (\ref{eq:km}) upon taking the Fourier transform of $h_{M\tau}$. The expression (\ref{eq:km}) shows that $v$ is a momentum conjugate to the target space coordinate $u'$.

At large $M$ the correlation function (\ref{eq:km}) gets contributions from the minima $v = \pm v_\text{min}$ of the momentum in (\ref{eq:fmin}), leading to
\be\label{eq:osc}
k_M(\Delta u'; s,\tau) = k_M(0; s, \tau) \, \cos\left( v_\text{min} \Delta u'\right) \,.
\ee
The two degenerate ground states carry opposite momenta and therefore generate a cosine target-space oscillation for the ground state propagator. The original model has a reflection symmetry $(e^{u},\{k_{p}\}) \to (e^{-u},\{-k_{p}\})$. This symmetry acts as $u' \to - u'$ on the gauge-invariant variable. The conjugate momentum therefore also changes sign, and this $v \to - v$ action exchanges the two ground states. A value $v_\text{min} \neq 0$ therefore gives a state with spontaneously broken reflection symmetry, as an infinitesimally small bias will push the system towards one ground state or the other. The first transition in Fig.~\ref{fig:jumps} is therefore a symmetry breaking transition.

\section{Discussion}
\label{sec:disc}

We have shown how moments of the Riemann zeta function and of families of modular $L$-functions arise as the partition function of a gauged adelic sigma model. In the quaternionic model, gauging reduces the dynamics of a particle on an infinite collection of trees to that of a single quantum rotor. The spin of the rotor determines the family of modular forms, and competition between their $L$-functions can give rise to phase transitions in the thermodynamic limit. Away from the thermodynamic limit the random matrix properties of the partition function are reminiscent of models for quantum gravity. We will end the paper with a list of questions arising from our work, some are open-ended and some more concrete:

\paragraph{Is there an adelic AdS/CFT?} Bruhat-Tits trees are the geometric foundation of the $p$-adic AdS/CFT correspondence, e.g.~\cite{Gubser:2016guj, Gubser:2017pyx, Heydeman:2016ldy, Hung:2019zsk}. Our sigma model lives on an adelic forest containing all such trees. It may be interesting to find a boundary reformulation of the sigma model, amounting to an `adelic AdS/CFT' correspondence. The following analogy may be relevant to formulating such a correspondence. In \S\ref{sec:sigma}  the rational gauge symmetry allowed us to entirely gauge-fix the location on the forest. This is reminiscent of how diffeomorphisms can fix the coordinates of a particle in space. The conventional $p$-adic AdS/CFT setting does not involve a diffeomorphism-like symmetry in an essential way (although see \cite{Chen:2021qah}). Conceivably our rational gauging is the missing ingredient.

\paragraph{A dual for BKL chaos?} Our initial motivation was to formulate a dual description for spacetime undergoing BKL chaos close to a spacelike singularity \cite{Belinskii01071970, Damour:2002et, Kleinschmidt:2009hv}. Maa{\ss} forms give the natural basis for the semiclassical wavefunction of the universe in BKL regimes. These forms have associated $L$-functions that are similar, but less well-understood than, the $L$-functions associated to classical modular forms considered in the present paper. The adelic sigma models go beyond our previous primon gas constructions \cite{Hartnoll:2025hly, DeClerck:2025mem}, by making all of the emergent symmetries of the problem manifest in the dual partition function. We will present an adelic sigma model for Maa{\ss} forms in forthcoming work \cite{us}.

\paragraph{Octonionic modularity?} The BKL chaos of microscopically complete theories of quantum gravity, such as string theory or M theory, involves a modular group over the integer octonions, known as octavians \cite{Damour:2002et, Kleinschmidt:2009hv, Damour:2000hv, Feingold_2009, Kleinschmidt:2009cv}. A further motivation for exploring quaternion arithmetic in the present work was as a stepping stone towards constructing a physical system with manifest octavian symmetries.

\paragraph{From adeles to QFT?} The adelic restriction on the ungauged target space in (\ref{eq:Xp}) strongly mirrors the need to choose a quantum sector in QFT in order to construct a separable Hilbert space for infinitely many degrees of freedom \cite{Witten:2021jzq}. From this perspective, our adelic symmetry group (prior to gauging) is the subgroup of the unrestricted product of local symmetry groups that can be implemented unitarily in the separable Hilbert space. It would be very interesting to understand if this analogy with QFT allows a reformulation of the sigma model exhibiting an emergent notion of spatial locality. Potentially related connections between adeles and quantum field theory have been explored in \cite{bost1995hecke, Connes:2004es}.

\paragraph{Arithmetic models for black holes?} In \S\ref{sec:baby} we noted that a partition function given by a sum over $L$-functions models aspects of quantum gravity. The individual $L$-functions are Mellin transforms of modular forms. There is some similarity here with recent approaches to three dimensional quantum gravity, and black holes in particular, based on chaotic two-dimensional CFTs, e.g.~\cite{Benjamin:2021ygh, Haehl:2023xys, DiUbaldo:2023qli, Boruch:2026otf, Perlmutter:2025ngj, Perlmutter:2026trb}.
Those papers include discussions of Hecke symmetries and $L$-functions. It is possible that adelic sigma models provide an intermediate structure for modelling black holes, bridging the complexities of irrational CFTs and the minimalist ingredients of JT gravity. The strongest connection to random matrix theory emerged upon analytic continuation of the sigma model to the critical line --- potentially suggesting a re-arrangement of the underlying degrees of freedom, outside the domain of convergence of the defining sum over Hurwitz integers.

\paragraph{Beyond the partition function?}  We have focused on the partition functions themselves, only mentioning in passing the computation of other observables such as the Hecke eigenvalue (\ref{eq:o3}) and the propagator (\ref{eq:km}). There is likely a rich set of arithmetic observables, such as $L$-functions twisted by Dirichlet characters, to be obtained by inserting operators into the partition function. Furthermore, our partition functions evaluated to uncompleted $L$-functions. The more natural adelic objects are instead the completed $L$-functions (\ref{eq:mellin}). There, the $L$-function is multiplied by an Archimedean gamma function factor. It is likely possible to obtain such factors with a suitable choice of the Archimedean propagator in the link weight (\ref{eq:weights}).

\paragraph{$p$-adic symmetries in condensed matter?}
Bethe lattices are widely employed as solvable models for condensed matter phenomena. Some illustrative examples of the use of Bethe lattices in this context are \cite{Baxter1982, ChungFreericks1998, MezardParisi2001, localisation}. It would be fascinating to understand if there is a number-theoretic perspective on any of these problems, see e.g.~\cite{Okunishi:2023syy}.

\section*{Acknowledgements}

It is a pleasure to thank Marine De Clerck for collaboration on a closely related forthcoming project and for helpful comments. This work has been partially supported by STFC consolidated grant ST/T000694/1. SAH is partially supported by Simons Investigator award \#620869. MY is supported by a Gates Scholarship (\#OPP1144). We have benefited from the OpenAI ChatGPT for Academic Researchers program. The paper has been written {\it ab initio} by humans, with very helpful input from Codex agents.

\appendix

\section{Hurwitz integer proofs}
\label{app:proofs}

The proofs below aim to be relatively succinct and low-tech derivations of well-known facts.

\paragraph{The Lipschitz order is not Euclidean:} Consider the Lipschitz integers $q_1 = 1 + i + j + k$ and $q_2 = 2$. These have $N(q_1) = N(q_2) = 4$. We would like to write $q_1 = s q_2 + r$ with the norm of the remainder $N(r) < N(q_2)$.
Re-arranging and taking the norm, this requires $N(q_2) > N(r) = N(q_2)N(\frac{q_1}{q_2}-s)$ and hence that $N(\frac{q_1}{q_2}-s) < 1$. However $s$ is a Lipschitz integer while $\frac{q_1}{q_2} = \frac{1+i+j+k}{2}$ is precisely at the centre of a hypercube of Lipschitz integers. It follows that the norm $N(\frac{q_1}{q_2}-s) \geq 1$, in contradiction with the Euclidean property. The solution to this difficulty is to add the point $\frac{q_1}{q_2}$ to the order. This results in a denser lattice, which is the Hurwitz order introduced in (\ref{eq:HurwitzOrder}).

\paragraph{The Euclidean property and ideals:} The noncommutative ring $\mathcal O$ of Hurwitz integers is (left and right) Euclidean with respect to the quaternion norm (\ref{eq:norm}). This can be shown to be a consequence of the fact, very much related to our discussion above, that for any quaternion $x$ there is a sufficiently nearby Hurwitz integer $s$, with $N(x-s) < 1$. The Euclidean property implies that the division algorithm holds on both sides and hence that a set of Hurwitz integers have  a greatest common divisor. This property will be essential later for prime factorisation and can be rephrased as the statement that every left or right ideal of $\mathcal O$ is principal. Recall that an ideal is a subset of Hurwitz integers that is closed under addition and by multiplication by any Hurwitz integer. A principal ideal is generated by a single element --- this element will be the greatest common divisor of any larger set of generators. All left ideals are therefore of the form $\ocal q$, for some $q \in \ocal$ and all right ideals are of the form $q \ocal$. These ideals are sub-lattices formed by rotating and scaling up the full Hurwitz lattice.

\paragraph{Proof of (\ref{eq:irred}):} The `$\Leftarrow$' direction in (\ref{eq:irred}) follows immediately from the fact that $N$ is multiplicative. The `$\Rightarrow$' direction will follow from a very useful isomorphism that holds for all odd rational primes $p$ (the case $p=2$ must be treated separately):
\be\label{eq:iso}
\mathcal O/p\mathcal O \cong M_2(\mathbb F_p) \,,
\ee
which we now explain in more detail. Here ${\mathbb F}_p$ are the ordinary integers modulo $p$. The isomorphism (\ref{eq:iso}) will also allow us to establish additional important facts about Hurwitz primes. For example, it plays a key role in the proof of Theorem \ref{th:count} below.

There are $p^4$ elements in $M_2(\mathbb F_p)$ and, given that $\ocal$ is a $\Z$-lattice with 4 generators, there are also $p^4$ equivalence classes in $\mathcal O/p\mathcal O$. An explicit map $\Psi$ between these sets of $p^4$ elements can be constructed by setting
\begin{equation}\label{eq:Psi}
\Psi(1)=\begin{pmatrix}1&0\\0&1\end{pmatrix},\quad
\Psi(i)=\begin{pmatrix}0&1\\-1&0\end{pmatrix},\quad
\Psi(j)=\begin{pmatrix}\b&\a\\\a&-\b\end{pmatrix},
\quad \Psi(k)=\begin{pmatrix}\a&-\b\\-\b&-\a\end{pmatrix} \,,
\end{equation}
where we must choose $\a,\b \in {\mathbb F}_p$ such that
\be\label{eq:quadratic}
\a^2+\b^2 = -1 \pmod p \,.
\ee
This last equation has a solution for any odd prime $p$ (in fact any element of ${\mathbb F}_p$ is a sum of two squares), and ensures the matrices in (\ref{eq:Psi}) obey the quaternion algebra.\footnote{In the previous map $\Phi$ of quaternions to matrices in (\ref{eq:matrix}) we were forced to complexify $\R \to \C$ because (\ref{eq:quadratic}) does not have solutions over $\R$. The map $\Phi$ is then obtained from $\Psi$ in (\ref{eq:Psi}) with the choice $\a=i$ and $\b=0$, and permuting the matrix identification of the quaternion generators $i,j,k$. The fact that (\ref{eq:quadratic}) does have solutions over ${\mathbb F}_p$, without complexifying, leads to an isomorphism in (\ref{eq:iso}) rather than an embedding.}
Linearly extending the map $\Psi$ to any Hurwitz integer $q$ gives the isomorphism (\ref{eq:iso}). The determinant again gives the norm, $\det \Psi(q) = N(q)\mod p$. Crucially, the Hurwitz integers that include a factor of $\frac{1}{2}$ can be incorporated into this linear extension because the inverse of $2$ exists in arithmetic modulo $p$, for $p$ an odd prime, and is given by $\frac{p+1}{2}$.

We may use (\ref{eq:iso}) to establish the `$\Rightarrow$' direction in (\ref{eq:irred}) as follows. Firstly we show that the isomorphism (\ref{eq:iso}) implies that any odd rational prime $p$ `splits' in the Hurwitz integers. 
It is clear that there exist pairs of nonzero matrices in $M_2(\mathbb F_p)$ that can be multiplied to give zero. This means that there exist Hurwitz integers $q_1,q_2$ that are nonzero modulo $p$ but whose product is zero modulo $p$. It follows that $q_1 q_2 = p q_3$ for some other Hurwitz integer $q_3$. The Euclidean algorithm gives the greatest common right divisor of $q_1$ and $p$ to be some $q_5$. Thus we may write $p = q_4 q_5$ and $q_1 = q_6 q_5$. A standard B\'ezout identity argument, using the  fact that $q_1,q_2$ are not divisible by $p$, then shows that neither of $q_4, q_5$ are units. Taking the norm, $p^2 = N(q_4) N(q_5)$. As both norms on the right hand side of this equation are greater than 1 and because $p$ is a rational prime, it must be that $N(q_4) = N(q_5) = p$. Therefore, by definition of the norm, $p = q_4 \bar q_4$ and the prime $p$ `splits'. The `$\Leftarrow$' direction in (\ref{eq:irred}) implies that
$q_4$ and $\bar q_4$ are irreducible.

To complete the `$\Rightarrow$' argument, let $q$ be irreducible. Let $p$ be a rational prime factor of the norm $N(q)$. Now, $q$ also divides $N(q)$ in the Hurwitz integers. A standard B\'ezout identity argument, also using the result of the previous paragraph that $p = q_4 \bar q_4$, shows that the greatest common right divisor of $q$ and $p$ must be $q$ (up to a unit), and that $p = q' q$ where $q'$ is not a unit. Therefore $p^2 = N(q')N(q)$. As neither $q'$ nor $q$ are units, it must be that $N(q) = p$. \qed

\paragraph{Proof of Theorem \ref{th:count}:}
Let $q$ be irreducible with $p = N(q) = \det \Psi(q)$. Thus $\det \Psi(q) = 0$ in ${\mathbb F}_p$. But $\Psi(q) \neq 0$ in $M_2({\mathbb F}_p)$ because $q$ itself is irreducible and hence not a multiple of $p$. It follows that $\Psi(q)$ has rank 1. We would like to count such matrices and thereby the irreducible $q$. The number of irreducible $q$ up to left units is precisely the number of left ideals $\ocal q$. These ideals all contain $p = \bar q q$ and are therefore in correspondence with left ideals in the quotient ring $\ocal/p\ocal$. By the isomorphism (\ref{eq:iso}) we are thus led to count the left ideals in $M_2({\mathbb F}_p)$ that are generated by a rank 1 matrix. These are labelled by the possible kernels of a rank 1 matrix, because left multiplication preserves the kernel. There are $p+1$ distinct possible kernels, corresponding to the elements of the projective space ${\mathbb P}({\mathbb F}_p)$. \qed

The above proof also works for right multiplication by units, now using the image rather than the kernel of the matrices in $M_2({\mathbb F}_p)$.  Accounting for the 24 units, the upshot is that for odd $p$ there are $24(p+1)$ irreducible Hurwitz integers with norm $p$. These can either be written uniquely as $u q$, with $u$ a unit and $q$ one of the $p+1$ distinct primes constructed in the following paragraph, or as $q' u'$ with $u'$ a unit and $q'$ one of the $p+1$ distinct primes from the right multiplication version of the theorem.

\paragraph{Construction of Hurwitz primes:} The Hurwitz primes corresponding to a given $p$ can be found algorithmically following the construction in the above proof of (\ref{th:count}). One must find a matrix with the required kernel element and invert the $\Psi$ isomorphism. This gives a Hurwitz integer that is in the ideal generated by the Hurwitz prime. To find the generator, one can use the Euclidean algorithm to obtain a greatest common (right) divisor of the integer and $p$.

\paragraph{Proof of Theorem \ref{thm:factor}:} Let $p_1$ be a divisor of $N(q)$. Let $\hat q_1$ be the greatest common left divisor of $q$ and $p_1$ in the Hurwitz integers. Then (i) $q = \hat q_1 q'$ and (ii) $p_1 = \hat q_1 q''$, for some $q'$ and $q''$. Taking the norm of (ii) gives $p_1^2 = N(\hat q_1) N(q'')$. Because $p_1$ is prime, $N(\hat q_1)$ must equal $1$, $p_1$ or $p_1^2$. If $N(\hat q_1) = p_1$ then we have achieved the first step in the factorisation (\ref{eq:Hfactor}), setting $q_1 = \hat q_1$, and the argument can be iterated to factorise $q'$. If $N(\hat q_1) = p_1^2$ then $N(q'')=1$ and hence $q''$ is a unit. Thus, from (ii), $\hat q_1$ has $p_1$ as a factor. Hence, from (i), $q$ has $p_1$ as a factor. We can split $p_1 = q_1 \bar q_1$ and use $q_1$ as the first irreducible factor in (\ref{eq:Hfactor}). Finally, the case $N(\hat q_1) = 1$ is impossible. This can be argued with a standard B\'ezout formula.\qed

\paragraph{Unit migration and metacommutation:} Suppose that we have, with $N(q_i) = N(q_i')$, 
\be\label{eq:prim}
q_\text{prim} = q_1 q_2 \cdots q_n = q'_1 q'_2 \cdots q'_n \,.
\ee
Unit migration is the statement that there exists a set of units $\{u_i\}$ that relate the two distinct factorisations in (\ref{eq:prim}) as
\be\label{eq:migration}
q_i' = u_i q_i u^{-1}_{i+1} \,. 
\ee
To deal with the end cases, set $u_1 = u_{n+1} = 1$. We can now prove this fact.

We saw in the proof of Theorem \ref{thm:factor} above that the factor $q_i$ is either the greatest common left divisor of $q$ and $p_i$, or $q$ has $p_i$ as a factor. Greatest common left divisors in $\ocal$ are unique up to right multiplication by units, while the splitting of an odd rational prime in $\ocal$ is not unique. We discussed the non-uniqueness of splitting (recombination) in the main text. To obtain (\ref{eq:migration}) for the primitive part of the prime decomposition, note that in computing the first greatest common left divisor $q_1$ the only freedom we have is to let $q_1 \to q_1' =q_1 u^{-1}_2$. We then have that $q_\text{prim} = q_1 \tilde q = q_1' u_2 \tilde q$. Iterating the process, the first factor of $u_2 \tilde q$ is now $u_2 q_2$. The only freedom we have here is to let $u_2 q_2 \to q_2' = u_2 q_2 u_3^{-1}$, etc. \qed

The uniqueness of the primitive factorisation for a given ordering implies that two Hurwitz primes $q_1$ and $q_2$ with distinct norm can be uniquely re-ordered: there is a unique way, up to unit migration, to write
$q_1 q_2 = q_2' q_1'$ with $N(q_1) = N(q_1') \neq N(q_2') = N(q_2)$. The process of re-ordering two primes in this way is called metacommutation.

\section{Modular form proofs}
\label{app:modproofs}

\paragraph{Proof of (\ref{eq:tpmod}):} We may verify
\begin{align}
T_p \Theta(z) & = p \sum_{q\in\O}e^{2\pi i z p N(q)} + \sum_{\begin{substack}{q \in \ocal \\ p|N(q)}\end{substack}} e^{2 \pi i z \frac{N(q)}{p}} \label{eq:step1}\\
& = p \sum_{q\in p\O}e^{2\pi i z \frac{N(q)}{p}} + \sum_{\begin{substack}{q \in \ocal \\ p|N(q)}\end{substack}} e^{2 \pi i z \frac{N(q)}{p}} \\
& = (p+1) \sum_{q\in p\O}e^{2\pi i z \frac{N(q)}{p}} + \sum_{\begin{substack}{q \in \ocal \\ p|N(q), q \notin p \ocal}\end{substack}} e^{2 \pi i z \frac{N(q)}{p}} \\
& = \sum_{k=1}^{p+1} \sum_{q' \in \ocal} e^{2 \pi i z \frac{N(q_k q')}{p}} = (p+1) \Theta(z) \,. \label{eq:step4}
\end{align}
In the first line the sum over $b$ in (\ref{eq:heckeA}) is recognised as a filter that sums to zero unless $p$ divides $N(q)$. In the fourth line the $q_k$ are (a choice of) the $p+1$ distinct Hurwitz primes with norm $p$. To get the third line from the fourth, recall that $p= q_k \bar q_k$ for any of the $q_k$. If $q$ has a factor of $p$ in it, then it can be written as $q_k q'$ for all $p+1$ of the $q_k$, giving the first term in the third line. The second term in the third line sums over integers $q = q_k q'$ but where $q'$ does not contain a factor of $\bar q_k$ that can recombine with $q_k$ to produce $p$. Such terms arise once and only once from the sum in the fourth line. The final step follows from $N(q_k) = p$.\qed

\paragraph{Newforms and unit averaging:} The matrix of theta functions includes a projection given by an average over units,
\be
\Theta_\ell(z) = \Theta_\ell(z) P_\ell = P_\ell \Theta_\ell(z) \,, \qquad P_\ell \equiv \frac{1}{24} \sum_{u \in \mathcal O^\times} D^{\ell/2}(u) \,.\label{eq:proj}
\ee
This identity, along with the fact that $P_\ell^2=P_\ell$, can be shown using the fact that $O^\times$ is a group. The number of independent modular forms is given by the rank of $P_\ell$, which is equal to its trace and can therefore be calculated using group characters. The first few nonzero forms arise at $\ell=6,8$ (where there is one), at $\ell=12$ (where there are two), and so on. See Fig.~\ref{fig:modular}. It turns out that these harmonically weighted quaternionic theta functions are all of the cusp forms of $\Gamma_0(2)$ that are not inherited from $SL(2,\Z)$, i.e. the newforms. This is an example of the Jacquet-Langlands correspondence, see e.g.~\cite{PIZER1980340}.

\paragraph{Proof of (\ref{eq:tptwist}):} The steps (\ref{eq:step1}) to (\ref{eq:step4}) apply exactly as before, so that
\be\label{eq:hecketwisted}
T_p \left[\Theta_{\ell}(z)\right]_{m_L m_R} = \frac{1}{p^{\,\ell/2}} \sum_{k=1}^{p+1} \sum_{q' \in \ocal} f^\ell_{m_L m_R}(q_k q') e^{2 \pi i z \frac{N(q_k q')}{p}} = \sum_{m_I} \Big[B^\ell_p\Big]_{m_L m_I} \left[\Theta_{\ell}(z)\right]_{m_I m_R} \,.
\ee
In the final step we used the fact that the Wigner $D$-functions are a representation of the group, so that $f^\ell_{m_L m_R}(q q') = \sum_{m_I} f^\ell_{m_L m_I}(q) f^\ell_{m_I m_R}(q')$. The Hecke eigenvalue matrix is
\be\label{eq:brandt}
B^\ell_p \equiv \sum_{k=1}^{p+1} D^{\ell/2}(\hat q_k) P_\ell = \frac{1}{24} \sum_{N(q) = p} D^{\ell/2}(\hat q) \,.
\ee
Note that we included the unit averaging matrix (\ref{eq:proj}) here. This arises from the sum over $q'$ in (\ref{eq:hecketwisted}) and ensures that the matrix $B^\ell_p$ is independent of the choice of prime representatives. Eq.~(\ref{eq:brandt}) defines a rather interesting matrix,  obtained by averaging the Wigner $D$-function over the quaternion primes of a fixed norm $p$.

For a given $\ell$, the $B^\ell_p$ matrices are hermitian and commute amongst each other.\footnote{Hermitian because $\sum_{N(q)=p} D^{{\ell/2}}(\hat q)^\dagger = \sum_{N(q)=p} D^{{\ell/2}}(\hat {\bar q}) = \sum_{N(q)=p} D^{{\ell/2}}(\hat q)$, as the set of Hurwitz primes with a given norm is mapped onto itself by conjugation. Commuting because  $\sum_{N(q)=p, N(q')=r} D^{{\ell/2}}(\hat q \hat q') = \sum_{N(q)=p, N(q')=r}  D^{{\ell/2}}(\hat q'\hat q)$, by the uniqueness of the Hurwitz prime decomposition with a given ordering.} This means that they can be simultaneously diagonalised on some unit vectors $\vec v_{\ell i}$, where the number of different values of $i$ is given by the rank of the projector $P_\ell$, such that
\be\label{eq:bpeigenvalues}
\vec v^{\, \dagger}_{\ell i} \cdot B^\ell_p  = \lambda_{p\, \ell i} \, \vec v^{\, \dagger}_{\ell i} \,,
\ee
with real eigenvalues $\lambda_{p \, \ell i}$. From (\ref{eq:hecketwisted}), the component $\Theta_{\ell i}(z) \equiv \vec v^{\, \dagger}_{\ell i} \cdot \Theta_\ell(z) \cdot \vec v_{\ell i}$ obeys
\be
T_p \Theta_{\ell i}(z) = \lambda_{p\, \ell i} \, \Theta_{\ell i}(z)\,.
\ee
That is, if $\Theta_{\ell i}(z)$ is nonzero it defines a scalar Hecke eigenform with Hecke eigenvalues $\lambda_{p \, \ell i}$. In the main text we note the multiplicity one property, that there is only one independent function $\Theta_{\ell i}(z)$ for each nontrivial $\lambda_{p\, \ell i}$. We give some explicit examples of these $B^\ell_p$ matrices below.

For $p=2$ the operator $U_2$ is the same as in \S\ref{sec:modularA}, again with an extra normalisation of $1/2^{\frac{\ell}{2}}$. The eigenvalue matrix is now found to be $[B_2^\ell]_{m_L m_R} = e^{i \frac{\pi}{2} m_R} \delta_{m_L m_R}$. Therefore
\be
\lambda_{2 \, \ell i} = e^{i \frac{\pi}{2} m_R} = \pm 1 \,.
\ee
Because $[B_2^\ell,B_p^\ell] = 0$, the remaining $B_p^\ell$ matrices will be block diagonal on the sectors with $m_R = 0 \pmod 4$ and $m_R = 2 \pmod 4$.
\qed

\paragraph{Equidistribution of Hurwitz primes:} Recall that the Hecke eigenvalues are the eigenvalues of the matrix (\ref{eq:brandt}). The absolute value of each component of this Hermitian matrix is bounded by the eigenvalue with largest magnitude. Thus the Ramanujan–Petersson-Deligne bound (\ref{eq:raman}) implies
\be\label{eq:equidistribution-by-deligne}
 \frac{1}{(p+1)} \left|\frac{1}{24} \sum_{N(q)=p} D_{m_L m_R}^{\ell/2}(\hat q)\right| \leq \frac{2 \sqrt{p}}{(p+1)} \to 0 \,, \qquad \text{as $p \to \infty$} \,.
\ee
That is, all of the non-uniform spherical harmonics on $S^3$ average to zero when summed over the quaternion primes of norm $p \to \infty$. This implies that these primes are becoming equidistributed on the sphere. \qed

\paragraph{Examples of Hecke matrices, vectors and spherical harmonics:} For the $\ell=6$ form in (\ref{eq:theta6}), take the basis $
\{|3,m\rangle\}_{m=-3}^3$. Using the definition (\ref{eq:brandt}) and the explicit Hurwitz primes, the $B^6_p$ matrices are found to be all proportional to a single matrix, $B^6_p = \lambda_{p \, 6} \, \vec v_{6} \vec v^\dagger_{6}$, with the eigenvector
\be\label{eq:v6}
\vec v_{6} = \frac{1}{\sqrt{2}} \left(|3,2\rangle - |3,-2\rangle \right) \,.
\ee
The Hecke eigenvalues $\lambda_{p\,6}$ were given in the first row of Table \ref{tab:newform}. Similarly, for the $\ell = 8$ form we find $B^8_p = \lambda_{p \, 8} \, \vec v_{8} \vec v^\dagger_{8}$, with the eigenvector
\be\label{eq:v8}
\vec v_{8} = \sqrt{\frac5{24}}\Bigl(|4,4\rangle+|4,-4\rangle\Bigr)
+\sqrt{\frac7{12}}\,|4,0\rangle \,.
\ee

The eigenvectors in (\ref{eq:v6}) and (\ref{eq:v8}) define states in the spin-$\ell/2$ representation of $SU(2)$. As $\ell/2$ is integer, these states can be represented as  spherical harmonics on $S^2$ given by
\be\label{eq:alphastate}
H_{\ell i}(\vec n) \equiv \sum_m \big[v_{\ell i}\big]_m Y_{\ell/2,m}(\vec n) \,.
\ee
One finds
\be
H_{6}(\vec n) = i \sqrt{\frac{105}{4 \pi}} n_x n_y n_z \,, \qquad
H_{8}(\vec n) = \frac{1}{8} \sqrt{\frac{21}{\pi}} \left(5(n_x^4 + n_y^4 + n_z^4) - 3 \right) \,.
\ee
These harmonics, and others, are plotted in Fig.~\ref{fig:harmonics}.

\section{Bruhat-Tits tree proofs}
\label{app:BT}

\paragraph{Derivation of (\ref{eq:Gd}):}  By definition, the Green's function obeys
\be
[E_p(s) - T_p] G_p(s) = p^s \mathbb{1} \,.
\ee
Sandwiching with $\langle x|$ and $|y\rangle$ gives
\be\label{eq:gg}
E_p(s) \langle x| G_p(s)|y\rangle - \sum_{<z,x>} \langle z| G_p(s)|y\rangle = p^s \delta_{xy} \,.
\ee
Due to the tree symmetry, the Green's function can only depend on the tree distance between two points. Let
\be
g_n \equiv \langle x| G_p(s)|y\rangle \,, \qquad n = d(x,y) \,.
\ee
Take $x \neq y$ in (\ref{eq:gg}). In the sum over $z$, one of the points is closer to $y$ than $x$ and the remaining $p$ are further away. Therefore, for $n \geq 1$,
\be
E_p(s) g_n - g_{n-1} - p g_{n+1} = 0 \,.
\ee
When $x=y$ all $p+1$ points are further away, so that
\be
E_p(s) g_0 - (p+1) g_1 = p^s \,.
\ee
The solution to these last two equations is
\be\label{eq:gsol}
g_n = \frac{p^{-s n}}{1 - p^{-2s}} \,.
\ee
There was a choice of boundary condition here. The solution (\ref{eq:gsol}) is the one that is normalisable for $\text{Re}\, s > \frac{1}{2}$. The principal series should then be obtained by taking $\text{Re}\,s \to \frac{1}{2}$ from above.\qed

\paragraph{Derivation of (\ref{eq:actions}):} To establish the action
of $PGL(2,{\mathbb Q}_p)$ on the tree, we may associate each node of the tree to a left coset in $PGL(2,{\mathbb Q}_p)/PGL(2,\Z_p)$ by
\be\label{eq:pair}
|z + p^k \Z_p \rangle \quad \Leftrightarrow \quad
\left(
\begin{array}{cc}
p^k & z \\
0 & 1
\end{array}
\right) K \,,
\ee
with $K = PGL(2,\Z_p)$. The correspondence (\ref{eq:pair}) is possible because of the Iwasawa decomposition, in which a matrix in $PGL(2,{\mathbb Q}_p)$ is written as a matrix in $B({\mathbb Q}_p)$ times a matrix in $PGL(2,\Z_p)$.\footnote{Write $\left(\begin{array}{cc} a & b \\ c & d\end{array} \right) = \left(\begin{array}{cc} a - bc/d & b \\ 0 & d\end{array} \right) \left(\begin{array}{cc} 1 & 0 \\ c/d & 1\end{array} \right)$. Permuting columns if necessary, assume $|d|_p \geq |c|_p$ and hence $c/d \in \Z_p$. The first matrix is then in $B(\mathbb{Q}_p)$ and the second in $GL(2,\Z_p)$. In $PGL(2,\mathbb{Q}_p)$ we can divide the full matrix by $d$. Finally, writing $(ad-bc)/d^2 = p^k u$ for some unit $u$ we can split off a factor of $\left(\begin{array}{cc} u & 0 \\ 0 & 1\end{array} \right)$ into $GL(2,\Z_p)$ and thereby obtain the form (\ref{eq:pair}).} This allows the nodes, labelled by $B({\mathbb Q}_p)/B(\Z_p)$, to be uplifted to cosets in $PGL(2,{\mathbb Q}_p)$. The group elements in (\ref{eq:three}) act on these cosets by left multiplication. It is then immediate that the Borel subgroup elements
\begin{align}
T_y |z + p^k \Z_p \rangle & = |z + y + p^k \Z_p \rangle \,, \label{eq:TT} \\
D_\a |z + p^k \Z_p \rangle & = |\a z + p^{k+n} \Z_p \rangle \,. \label{eq:ps}
\end{align}
In the second equation here $n$ is defined by $|\a|_p = p^{-n}$.

The action of the inversion $S$, which is not in $B({\mathbb Q}_p)$, is a little more complicated. Consider first the case where 
$z \neq 0$ in ${\mathbb Q}_p/(p^k \Z_p)$. That is to say, $z$ has the $p$-adic representation $z = b_m p^m + \cdots$ with $b_m \neq 0$ and $m < k$. Such balls do not contain the origin. In this case
\be
S |z + p^k \Z_p \rangle = |-1/z + p^{k-2m} \Z_p \rangle \,. \label{eq:case1}
\ee
One way to obtain this result is to explicitly show, with simple algebra, that $S$ maps the first ball in (\ref{eq:case1}) into the second one. Now suppose that the ball contains the origin, so that $z=0$. These balls form the `central trunk' of the tree and they are inverted as
\be
S |p^k \Z_p \rangle  = |p^{-k} \Z_p \rangle \,. \label{eq:case2}
\ee
This can be seen by letting $S = \left(
\begin{smallmatrix}
0 & -1 \\
1 & 0
\end{smallmatrix}
\right)$ act on (\ref{eq:pair}), with $z=0$, multiplying on the right by $S^{-1} \in K$ and then rescaling the entire matrix by $p^{-k}$ (this rescaling does nothing in $PGL$). Note that the action (\ref{eq:case2}) leaves the central $|\Z_p \rangle$ node invariant. The full stabiliser of this node is thus $PGL(2,\Z_p) \subset PGL(2,{\mathbb Q}_p)$.\qed

\paragraph{Preservation of adjacency:} According to (\ref{eq:map}), two balls are adjacent if one ball is a maximal proper sub-ball of the other. Translations (\ref{eq:TT}) and dilatations (\ref{eq:ps}) are immediately seen to preserve this relation. Now consider the inversions. There are three cases. If two adjacent balls both contain zero, then they are $p^{k}\Z_p$ and $p^{k+1}\Z_p$. Their images are then $p^{-k}\Z_p$ and $p^{-k-1}\Z_p$, which are again adjacent. If one ball contains zero and the other does not, then they are $p^k \Z_p$ and $j p^k + p^{k+1} \Z_p$. The images are then $p^{-k}\Z_p$ and $\frac{-1}{j}p^{-k} + p^{1-k}\Z_p$, which are adjacent. Finally, if neither adjacent ball contains zero then they can be written with the same centre, i.e.~$z + p^k \Z_p$ and $z + p^{k+1}\Z_p$. Their images are then $\frac{-1}{z} + p^{k-2m}\Z_p$ and $\frac{-1}{z} + p^{k+1-2m}\Z_p$, which are again adjacent.\qed

\begin{figure}[h]
    \centering
    \includegraphics[width=\linewidth]{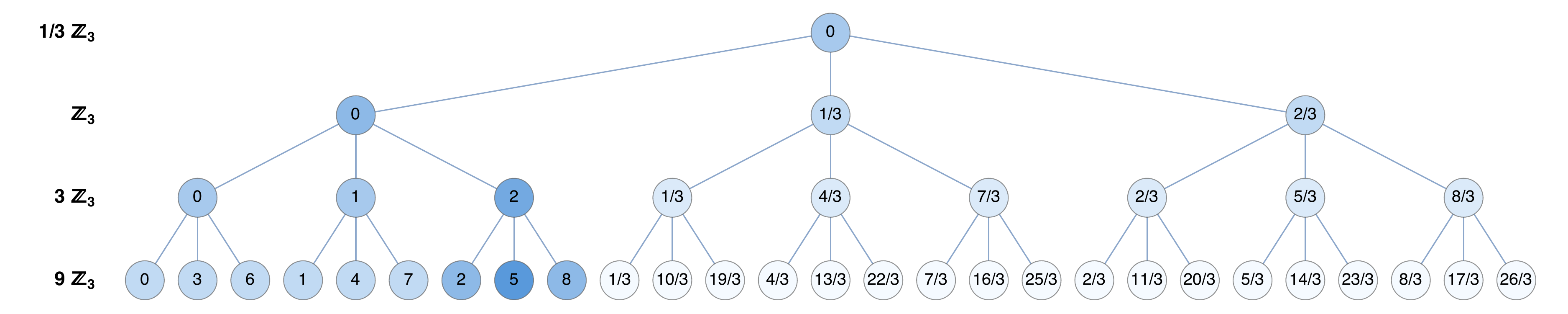}
    \caption{The state $|\psi(\s,y)\rangle$, plotted with $y = \frac{1}{2}$ and (for illustration) $\s=\frac{1}{2} + i \frac{1}{3}$. Darker shading represents larger $|\psi|^2$ at the node, on a logarithmic scale. The Bruhat-Tits tree has been represented as in Fig.~\ref{fig:BT2}.}
    \label{fig:wave2}
\end{figure}

\paragraph{States in the principal series representations:} A basis of scattering states for the representation can be built from (\ref{eq:plane}) by
using the $T_y$ generators in (\ref{eq:three}), setting
\be\label{eq:sy}
|\psi(\s,y)\rangle \equiv T_y S |\psi(\s) \rangle \,.
\ee
Explicitly, these states are given by
\be
\left\langle z+p^k\Z_p\middle|\psi(\s,y)\right\rangle
= \left\{ \begin{array}{cc}
p^{k\s}&y\in z+p^k \Z_p\\
\displaystyle \frac{p^{-k\s}}{|z-y|_p^{2\s}}&y\notin z+p^k \Z_p
\end{array} \,. \right.
\ee
These states should be visualised as plane waves that grow towards the boundary point $y \in {\mathbb Q}_p$. Indeed, in \S3.2 of \cite{Gubser:2016guj} this same function appears as the un-normalised bulk-to-boundary kernel. The growth occurs along a `trunk' of the tree given by a sequence of balls all containing $y$.
The wave grows by $p^\s$ for each step towards the boundary point and decreases by $p^{-\s}$ for each step away from the trunk. For example, we gave the $3$-adic representation of $\frac{1}{2}$ in (\ref{eq:half}). From this representation we can see that $\frac{1}{2}$ is contained in the following balls in Fig.~\ref{fig:BT2}: $5 + 9 \Z_3$, $2 + 3 \Z_3$, $\Z_3$ and $\frac{1}{3} \Z_3$. These balls are part of the trunk in this case, as we illustrate in Fig.~\ref{fig:wave2}.
The original state $|\psi(\s) \rangle$ in the main text corresponds to $y=\infty$, which, we recall, is at the top of the tree in the representation of Fig.~\ref{fig:BT2}. That is why the wavefunction in that state decreases uniformly towards the lower boundary.

The precise sense in which the states (\ref{eq:sy}) give a delta-function normalisable basis for the Hilbert space can be seen from the `Fourier-Helgason' completeness relation \cite{Yves}, which we will write in two steps. Firstly, within a representation labelled by $t$,
\be\label{eq:onet}
\mathbb{1}_t = \frac{p}{p+1} \int_{\mathbb{Q}_p} dy |\psi(\half + i t,y)\rangle \langle \psi(\half + i t,y)| \,.
\ee
The resolution of the identity of the full tree Hilbert space is then
\be
\mathbb{1} = \intoplus
 \mu_p(t) \mathbb{1}_t \, dt \,.
\ee
The measure here is the Kesten-McKay distribution \cite{MCKAY1981203}, governing the density of states,
\be\label{eq:KM}
\mu_p(t) \equiv   \frac{(p+1)\log p}{\pi} \frac{\sin^2(t\log p)}
{p+p^{-1}-2\cos(2t\log p)} \,,
\ee
and $t$ is integrated between $\pm\frac{\pi}{\log p}$.
The $\pm t$ representations are equivalent, hence it would also be consistent to restrict the integral in (\ref{eq:onet}) to $0\leq t$ and double the measure (\ref{eq:KM}). The density of states (\ref{eq:KM}) is a distribution over Hecke eigenvalues at a fixed $p$. It is logically distinct from the Sato-Tate distribution in which the modular form is fixed and the prime $p$ is varied.

The action of $PGL(2,{\mathbb Q}_p)$ on the (\ref{eq:sy}) states is very transparent. With $g(y) = \frac{a y + b}{c y + d}$, and $U(g)$ being the corresponding action from (\ref{eq:actions}), one has
\be\label{eq:Ug}
U(g)|\psi(\s,y)\rangle
= |g'(y)|_p^\s
|\psi(\s,gy)\rangle.
\ee
Note that $g'(y) = \frac{ad - bc}{(cy+d)^2}$, and that (\ref{eq:Ug}) is easily checked for the $T_y, D_\a$ and $S$ transformations. It follows from (\ref{eq:Ug}) that under a change of variables $y \mapsto g(y)$ the outer product transforms as
$|\psi(\s,y)\rangle\langle\psi(\s,y)| \mapsto |\psi(\s,y)\rangle\langle\psi(\s,y)| |g'(y)|_p^{2\text{Re}\s}$, while the $p$-adic measure $dy \mapsto |g'(y)|_p dy$. The projector $\int_{\mathbb{Q}_p} dy|\psi(\s,y)\rangle\langle\psi(\s,y)|$ is therefore invariant under $PGL(2,{\mathbb Q}_p)$ if $\text{Re} \, \sigma = \frac{1}{2}$, as we have assumed in (\ref{eq:onet}).

\paragraph{Proof of (\ref{eq:estate}):} Given the state (\ref{eq:psitheta}) and the tree Hecke action (\ref{eq:tp2}), we have:
\begin{align}
T_p |\psi^{\ell}_{iz_o}\rangle & = \sum_k \sum_{z}  p^{-k (\ell/2+1)} \Theta_{\ell i}\left(\frac{z_o+\hat z_k}{p^k} \right) \left[ |z + p^{k-1} \Z_p \rangle + \sum_{m=0}^{p-1}  |z + m p^k + p^{k+1} \Z_p \rangle \right] \nonumber \\
& = \sum_k \sum_{z} p^{-k (\ell/2+1)} \left[\frac{1}{p^{\ell/2+1}}\sum_{m=0}^{p-1}\Theta_{\ell i}\left(\frac{z_o+ \widehat{(z + m p^k)}_{k+1}}{p^{k+1}} \right) + p^{\ell/2+1} \Theta_{\ell i}\left(\frac{z_o+
\hat z_{k-1}}{p^{k-1}} \right) \right]  |z + p^{k} \Z_p \rangle \nonumber \\
& = \sum_k \sum_{z} p^{-k (\ell/2+1)} \left[\frac{1}{p^{\ell/2+1}}\sum_{m=0}^{p-1}\Theta_{\ell i}\left(\frac{z_o+ \hat z_k + m p^k}{p^{k+1}} \right) + p^{\ell/2+1} \Theta_{\ell i}\left(\frac{z_o+
\hat z_k}{p^{k-1}} \right) \right]  |z + p^{k} \Z_p \rangle \nonumber \\
&= \lambda_{p\, \ell i} |\psi^{\ell}_{iz_o}\rangle \,. 
\end{align}
The final step here uses (\ref{eq:heckeB}). The second step involves shifting the sum over $k$ by one, together with the fact that a sum over $z \in {\mathbb Q}_p/(p^k \Z_p)$ is equivalent to a sum over $z + m p^{k-1}$ with $z \in {\mathbb Q}_p/(p^{k-1} \Z_p)$ and $m = 0, 1, \ldots, p-1$. In the third step we used the translation symmetry
$\Theta_{\ell i}(z_o+m)= \Theta_{\ell i}(z_o)$ for the second term. For the first term one must separate out the $p^k$ part of the hatted quantity and then re-arrange the $m$ sum. \qed

\section{Gauged rotor proofs and plots}
\label{app:gauged}

\paragraph{Proof of (\ref{eq:matrices}):} For $q$ a Hurwitz prime of norm $p$, let
\be\label{eq:abcd}
\iota_p(q) = \begin{pmatrix}\a&\b\\\g& \d\end{pmatrix} \,.
\ee
From the discussion below (\ref{eq:wild}) we know that $\a,\b,\g,\d$ are in $\Z_p$ and that $\a \d - \b \g = p$.
Firstly, suppose that $\g,\d\in p\mathbb Z_p$. In this case we can write 
\be
\iota_p(q)=
\begin{pmatrix}1&0\\0&p\end{pmatrix}
\begin{pmatrix}\a&\b\\\g/p&\d/p\end{pmatrix}.
\ee
The second factor has integral entries and determinant $(\a\d-\b\g)/p=1$. Otherwise, the bottom row of (\ref{eq:abcd}) is nonzero mod $p$. Since $\det \iota_p(q) = 0 \pmod p$, the top row is a multiple of the bottom row over $\mathbb F_p$. We therefore have
a unique \(m\in\{0,\ldots,p-1\}\) such that
\be
\a = m\gamma \pmod p\,,\qquad \text{and} \qquad \b= m \d \pmod p \,.
\ee
It follows that in the factorisation
\be
\iota_p(q) =
\begin{pmatrix}p&m\\0&1\end{pmatrix}
\begin{pmatrix}
(\a-m\gamma)/p&(\b-m\delta)/p\\
\g&\d
\end{pmatrix} \,,
\ee
the second matrix has entries in $\mathbb Z_p$, and determinant one.\qed

\paragraph{Action of norm $p$ prime on the $p'$-adic tree:} Let $q$ be a Hurwitz prime of norm $p$. Consider another prime $p' \neq p$. We know that $\det \iota_{p'}(q) = p$, which is a unit in $\Z_{p'}$. Furthermore, all of the entries of $\iota_{p'}(q)$ are in $\Z_{p'}$. It follows that $\iota_{p'}(q) \in PGL(2,\Z_{p'})$. This statement is also true when $q=1+i$, the norm 2 prime. \qed

\paragraph{Working for Fig.~\ref{fig:treehops}:} The solution to (\ref{eq:wild}) for $p=3$ can be taken to be
\be\label{eq:rt3}
t_3=1 \,, \qquad r_3 =\sum_{n=0}^{\infty}\binom{1/2}{n}(-3)^n \,.
\ee
All arithmetic here is $3$-adic, i.e.~$\frac{1}{2}$ is as in (\ref{eq:half}). Note that $r_3^2=-2$ and $r_3 = 1 \pmod 3$. Using these facts together with $(1-r_3)(1+r_3)=3$, we have the valuations (overall powers of 3)
\be
v_3(1+r_3)=0,\qquad v_3(1-r_3)=1 \,.
\ee
These last two identities are all the information we need about $r_3$ for the steps below. In particular, they determine the action of $S$ in (\ref{eq:actions}).
In Table \ref{tab:hurwitz-hops} we obtain the hopping from $|\Z_3\rangle$ for each of the norm-3 primes.
\begin{table}[h]
\centering
\renewcommand{\arraystretch}{2.5}
\begin{tabular}{cccc}
\hline
Prime & M\"obius transformation & Generator sequence & Result \\
\hline

$1+i+j$ &
$\displaystyle\frac{(1+r_3)z+2}{1-r_3}$ &
$T_{\frac{2}{1-r_3}}
 D_{\frac{1+r_3}{1-r_3}}
 \lvert\mathbb{Z}_3\rangle$ &
$\lvert\frac{1}{3}\mathbb{Z}_3\rangle$
\\

$1+i-j$ &
$\displaystyle\frac{(1-r_3)z}{1+r_3-2z}$ &
$T_{\frac{r_3-1}{2}}
 D_{\frac{3}{4}}
 S T_{-\frac{1+r_3}{2}}
 \lvert\mathbb{Z}_3\rangle$ &
$\lvert3\mathbb{Z}_3\rangle$
\\

$1+i+k$ &
$\displaystyle-\frac{2z+1-r_3}{(1+r_3)z}$ &
$T_{-\frac{2}{1+r_3}}
 D_{\frac{3}{(1+r_3)^2}}
 S\lvert\mathbb{Z}_3\rangle$ &
$\lvert2+3\mathbb{Z}_3\rangle$
\\

$i+j+k$ &
$\displaystyle-\frac{(1+r_3)z+2-r_3}{r_3z+1+r_3}$ &
$T_{-\frac{1+r_3}{r_3}}
 D_{-\frac{3}{2}}
 S T_{\frac{1+r_3}{r_3}}
 \lvert\mathbb{Z}_3\rangle$ &
$\lvert1+3\mathbb{Z}_3\rangle$
\\
\hline

\end{tabular}
\caption{Norm-$3$ primes, the corresponding M\"obius transformations using (\ref{eq:qmap}) and (\ref{eq:rt3}), the action on the lattice in terms of the generators (\ref{eq:actions}), and the result of acting with these generators on $|\Z_3\rangle$.}
\label{tab:hurwitz-hops}
\end{table}

For the final step in the first row, note that both $\frac{1+r_3}{1-r_3}$ and $\frac2{1-r_3}$ have valuation $-1$. For the final step in the second row, note also that $v_3(3/4)=1$ so that the steps are
\be
   |\mathbb Z_3\rangle
   \xrightarrow{T}|\mathbb Z_3\rangle
   \xrightarrow{S}|\mathbb Z_3\rangle
   \xrightarrow{D}|3\mathbb Z_3\rangle
   \xrightarrow{T}|3\mathbb Z_3\rangle \,.
\ee
For the final step in the third row note that $-\frac2{1+r}=2\pmod3$ and hence we have
\be
   |\mathbb Z_3\rangle
   \xrightarrow{S}|\mathbb Z_3\rangle
   \xrightarrow{D}|3\mathbb Z_3\rangle
   \xrightarrow{T}|2+3\mathbb Z_3\rangle \,.
\ee
For the final step in the fourth row note that $
-\frac{1+r_3}{r_3}= 1\pmod3$ and hence
\be
|\mathbb Z_3\rangle
\xrightarrow{T}
|\mathbb Z_3\rangle
\xrightarrow{S}
|\mathbb Z_3\rangle
\xrightarrow{D}
|3\mathbb Z_3\rangle
\xrightarrow{T}
|1+3\mathbb Z_3\rangle \,.
\ee

\paragraph{Proof of (\ref{eq:secon}):} Separate out the Archimedean and finite places, writing $G({\mathbb A}) = G(\R) \times G({\mathbb A}_f$). Any element $a_f \in G({\mathbb A}_f)$ can be written as $a_f = (\gamma c_2, \gamma c_3, \gamma c_5, \cdots)$ with $\gamma \in G(\mathbb Q)$ and $c_p \in G({\mathbb Z}_p)$. This is precisely the parameterisation of the forest we used in \S\ref{sec:forest}. Only finitely many of these $\gamma$ actions take the $c_p$'s outside of $G({\mathbb Z}_p)$, similarly to our discussion below (\ref{eq:adele}). There is a redundancy in this parameterisation of $G({\mathbb A}_f)$, that we also discussed in \S\ref{sec:forest}. Let $k \in G(\Z)$. Recall that these are the Hurwitz units $u$, modulo sign. Let $k_p = \iota_p(u)$, with $u$ the unit corresponding to $k$. Then sending $\gamma \to \gamma k$ and $c_p \to k_p^{-1} c_p$ leaves $a_f$ invariant. Thus we have $G({\mathbb A}_f) = [G({\mathbb Q}) \prod_p G({\mathbb Z}_p)]/G(\Z)$, with $G(\Z)$ acting as described above, and (\ref{eq:secon}) follows.\qed

\begin{figure}[ht]
    \centering
    \includegraphics[width=0.8\linewidth]{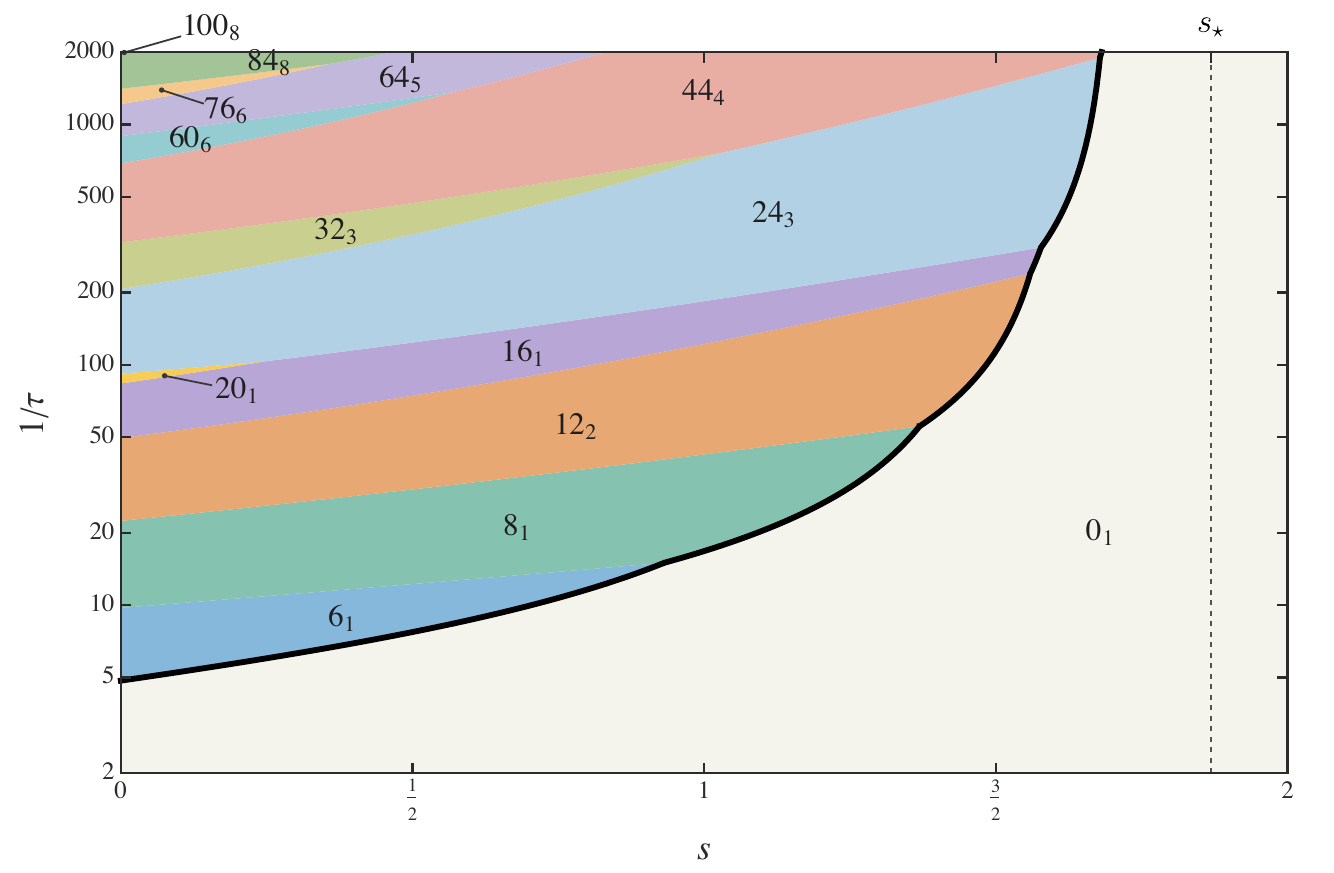}
    \caption{The dominant contribution to the grand canonical partition function in the thermodynamic limit, as a function of $s$ and $\tau$. The $1/\tau$ axis is logarithmic. The forms are labelled by $\ell_{i_\ell}$ with the $i_\ell$ labelled by increasing $\lambda_3$ values.}
    \label{fig:grand}
\end{figure}

\paragraph{Grand canonical phase diagram:} We first obtain the range of $s$ over which $\ell =0$ dominates the partition function (\ref{eq:canon}) in the large $M$ limit. The Euler product for the cusp forms converges absolutely for $\frac{3}{2}<s$ and we may therefore bound each term individually. From (\ref{eq:AA}) for $p>2$ we can bound
\be\label{eq:Lbound}
L_{\ell i}^{(p)}(s + \ell/2) = \frac{1}{1 - 2 \, p^{1/2-s} \cos \theta_{p\, \ell i}   + p^{1-2 s}} \leq \frac{1}{(1 - p^{1/2-s})^2} \,.
\ee
Similarly $L_{\ell i}^{(2)}(s + \ell/2) = \frac{1}{1 \mp 2^{-s}} \leq \frac{1}{1-2^{-s}}$. Taking the product
\be
L_{\ell i}(s + \ell/2) \leq \frac{(1 - 2^{1/2-s})^2}{1 - 2^{-s}} \zeta(s - \tfrac{1}{2})^2 \,.
\ee
Now using the expression for the zeta function in (\ref{eq:zetaH-euler}) one verifies that
\be
L_{\ell i}(s + \ell/2) \leq |\zeta_\ocal(s)| \qquad \text{for} \qquad s > s_\star \approx 1.8685 \,.
\ee
This bound ensures that $\ell = 0$ dominates the partition function over $s> s_\star$. In Fig.~\ref{fig:grand}
we show the dominant $L$-function in the $\tau,s$ plane. Increasing $\tau$ favours the $\ell = 0$ term in the partition function sum (\ref{eq:canon}). As $\tau \to 0$ all of the $L$-functions are equally weighted.
In this regime the largest fluctuations will tend to saturate the bound (\ref{eq:Lbound}), and indeed in Fig.~\ref{fig:grand} we see that the boundary of the $\ell = 0$ phase tends towards $s=s_\star$ as $\tau \to 0$ (as can also be proven).

\section{Continuing the zeta function model}
\label{ap:zeta}

This appendix gives a derivation of (\ref{eq:finint}) that holds when $s<1$. We have explained in (\ref{eq:km}) how to relax the periodicity requirement. Fourier transforming the propagator (\ref{eq:km}) gives
\be\label{eq:fprop}
\widetilde k_M(v;s,\tau)
=\left[e^{-\tau v^2}\zeta(s+iv)\zeta(s-iv)\right]^M = \left[\widetilde k_1(v;s,\tau)\right]^M\,.
\ee
We now define the model at general $s$ by analytically continuing the momentum-space propagator (\ref{eq:fprop}) at fixed $v$ and then Fourier transforming back. Setting $\Delta u'=0$, this gives (\ref{eq:finint}).

A physical reason to prefer this particular prescription is that it leads to a propagator that decays at large target space separation. Consider the important example of $s=\frac{1}{2}$.
At $s=\frac{1}{2}$ the momentum-space propagator (\ref{eq:fprop}) is analytic in the strip $|\text{Im}\, v|<\frac12$, and decays as $v \to \pm \infty$ within this strip. It follows that the propagator $k_M(\Delta u';\frac{1}{2},\tau)$ will decay as $e^{- \frac{1}{2}|\Delta u'|}$ at large separation, up to a polynomial prefactor. In contrast, the residue correction obtained by analytically continuing the integral in (\ref{eq:finint}) has terms that grow exponentially at large separation.

\providecommand{\href}[2]{#2}\begingroup\raggedright\endgroup

\end{document}